\documentclass{llncs-techreport}
\ifdefined\pdfminorversion\pdfminorversion=7\relax\fi

\usepackage{silence}
\PassOptionsToPackage{hyphens}{url}
\usepackage[T1]{fontenc}
\usepackage[english]{babel}
\usepackage{amsmath,amssymb}
\usepackage{mathtools}
\usepackage{lmodern}
\usepackage{mleftright}
\mleftright
\usepackage{xcolor}
\definecolor{blue}{HTML}{4169E3}
\usepackage{graphicx}
\usepackage{wrapfig}
\usepackage{needspace}
\makeatletter
\newlength{\wrapclearance}
\newcommand{\finishwrap}{\par
  \ifnum\c@WF@wrappedlines>1
    \begingroup
      \wrapclearance=\baselineskip
      \multiply\wrapclearance by \c@WF@wrappedlines
      \advance\wrapclearance by -\baselineskip
      \vspace*{\wrapclearance}\endgroup
  \fi
  \WFclear
}
\makeatother

\usepackage{caption}
\allowdisplaybreaks[1]
\usepackage{booktabs}
\usepackage{array,tabularx,multirow}
\usepackage{tikz}
\usetikzlibrary{arrows.meta,positioning,calc,fit,backgrounds,shapes.geometric}
\definecolor{inkblue}{HTML}{184771}
\definecolor{tealmark}{HTML}{00776F}
\definecolor{warmmark}{HTML}{A3441A}
\usepackage[section]{placeins}
\usepackage[activate={true,nocompatibility},final,protrusion=true,expansion=true]{microtype}
\microtypesetup{tracking=true,stretch=20,shrink=20,step=1}
\makeatletter\@secpenalty=-250\makeatother
\AtBeginDocument{\setlength{\parskip}{0pt}\setlength{\parindent}{1.1em}\setlength{\abovedisplayskip}{7pt plus 2pt minus 2pt}\setlength{\belowdisplayskip}{7pt plus 2pt minus 2pt}\setlength{\abovedisplayshortskip}{3pt plus 1pt}\setlength{\belowdisplayshortskip}{5pt plus 1pt minus 2pt}}
\makeatletter
\renewcommand\subsection{\@startsection{subsection}{2}{\z@}{-12pt plus -3pt minus -2pt}{5pt plus 1pt minus 1pt}{\normalfont\normalsize\bfseries\boldmath}}
\renewcommand\paragraph{\@startsection{paragraph}{4}{\z@}{-7pt plus -2pt minus -1pt}{-0.5em}{\normalfont\normalsize\itshape}}
\makeatother
\usepackage[breaklinks,colorlinks=true,linkcolor=black,citecolor=black,urlcolor=blue]{hyperref}
\usepackage[capitalize,noabbrev]{cleveref}

\hypersetup{
  bookmarksdepth=2,
  bookmarksnumbered=true,
  pdftitle={Control Safety-driven Fast Neural Architecture Search},
  pdfsubject={Technical report. A tutorial on feedback, sensitivity analysis, and neural architecture search},
  pdfauthor={Tingan Zhu, Mier Li, Prateek Ganguli, and Samarjit Chakraborty}
}
\begin{document}
\title{Control Safety-driven Fast Neural Architecture Search\thanks{A preliminary and shorter version of this paper was accepted to the 30th Design, Automation, and Test in Europe (DATE) 2027 conference.}}
\author{Tingan Zhu$^*$ \and Mier Li$^*$ \and Prateek Ganguli$^*$ \and Samarjit Chakraborty$^{*\dagger}$}
\authorrunning{T. Zhu et al.}
\institute{$^*$The University of North Carolina at Chapel Hill, USA\\
$^\dagger$TUM Institute for Advanced Study, Germany\\
\email{\{tingan,pganguli,samarjit\}@cs.unc.edu, mierli@unc.edu}}
\maketitle
\pagestyle{plain}
\thispagestyle{plain}

\begin{abstract}
A racing car estimates its distance to the left wall, the width of the track and its heading from one laser scan. If the three neural networks that produce these estimates must share a fixed memory budget, which one should be largest? The controller may be particularly sensitive to a heading error, yet the accuracy of a proposed heading network will be known only after training. We explain how Spectral-Perturbation Neural Architecture Search (SP-NAS) uses this observation to narrow the search for perception networks in a cyber-physical system. We derive a local sensitivity measure from the feedback dynamics and use it to rank the quantities to be estimated. When assigning target sizes, we use parameter count as a proxy for the prediction accuracy we expect after sufficient training. We show when this heuristic agrees with minimizing a weighted prediction error and why the two can give different allocations. Within the resulting size limits, we train candidate networks briefly and rank them by how closely the simulated vehicle follows the centerline. We then retrain the selected architectures with a longer schedule. Across five budgets and six held-out F1TENTH circuits, the mean cross-track root mean square error fell by $13.6\%$ to $25.1\%$ relative to a joint search constrained only by the total budget and by $13.1\%$ to $29.5\%$ relative to hand-designed networks. Worked examples explain how the timing, bias and correlation of perception errors affect the choice of an allocation.
\end{abstract}

\section{Introduction}\label{sec:intro}

Imagine a small autonomous car on the centerline of a straight section of track. The track is two meters wide, so the left wall is a meter away. Suppose that two neural networks processing a laser scan report a wall distance of 1.05\,m and a width of 2.10\,m. Both estimates are wrong, yet the steering controller correctly infers that the car is centered. It computes half the width minus the distance to the left wall. Now keep the wall estimate but change the estimated width to 1.90\,m. The controller infers a lateral displacement of $-0.10$\,m, although each individual estimation error has precisely the same magnitude as before.

A third estimate tells the controller which way the car is pointing. A centered vehicle pointing toward the wall needs a correction, even if its position is known exactly. At a speed of $2$\,m/s a heading error of $0.05$ radians corresponds, for small angles, to a lateral velocity error of roughly $0.10$\,m/s. The consequence of such an error depends on how long it persists and how soon the next correction takes effect. A design decision about perception therefore calls for an account of the feedback loop. It also calls for an account of what the networks can learn. A task can matter greatly to steering and still gain little from a larger network.

These interactions determine what we need to design. The car is an example of a cyber-physical system (CPS). Software extracts estimates from sensor observations, a controller turns the estimates into commands, and the physical system moves in response. The next observation depends on that motion. In the F1TENTH case study~\cite{okelly2019f1tenth}, three deep neural networks (DNNs) process each scan of a light detection and ranging (LiDAR) sensor. Together, the three networks form the \emph{perception stack}. A pure pursuit controller~\cite{coulter1992implementation} uses their estimates to steer. We keep the controller fixed and choose the architecture of each DNN. An architecture specifies, among other things, how many layers the network has and how many signals each layer computes. Training assigns numerical values to its adjustable parameters.

There are two reasons to study individual estimators. First, we can vary the part of the scan that contributes to a feature and the extent to which we preserve spatial detail separately for each task. Second, in a modular implementation we can replace a network or assign it to a partition of a processor independently of the others~\cite{bakita2023hardware,jain2019fractional,xu2024gpu}. This flexibility costs computation when the same features are useful to several tasks. A shared feature extractor with three output heads is an important alternative~\cite{caruana1997multitask}. The choice of three separate networks defines the design problem studied here. The experiments leave open which organization works best under a common hardware constraint.

Let $p_i(\alpha_i)$ count the trainable parameters in architecture $\alpha_i$ for task $i$. With $k$ tasks and budget $C$, we seek a tuple $\alpha=(\alpha_1,\ldots,\alpha_k)$ satisfying
\begin{equation}
                  \sum_{i=1}^k p_i(\alpha_i)\le C.
                  \label{eq:cap}
\end{equation}
We measure the quality of the tuple by how closely the controlled vehicle follows the track centerline after the networks have been trained. A budget of 100,000 parameters would occupy 400,000 bytes for the weights alone in a uniform 32-bit representation. A complete implementation must also store intermediate results and deliver the command in time. We use the parameter count as a design constraint that can be checked before training. Its relationship to device memory, execution time and contention requires separate analysis.

\subsection{Why divide the budget before searching?}

Suppose each of three tasks has only 100 candidate architectures. There are already a million triples before imposing~\eqref{eq:cap}. Some of the cost of evaluating them can be shared. For example, a trained heading network can be reused in many triples. The trajectories of those triples still have to be assessed because the other two networks change how the car moves. Even a catalog of the prediction errors of all 300 networks would omit the interaction in the opening example.

Neural architecture search (NAS) automates the choice of network structure~\cite{elsken2019nas}. A trajectory-driven search can train networks, put them in a simulator, and use the resulting trajectories to decide what to try next~\cite{cortright2026nas}. When training and simulation limit how many trials we can afford, it is useful to ask which decisions could be made more cheaply. Earlier work on sizing perception networks used models of the physical system to decide where to spend capacity among a small number of alternatives~\cite{xu2024gpu,zhu2025safety-driven}. In Spectral-Perturbation Neural Architecture Search (SP-NAS), we use a model of the feedback loop to rank the estimates by sensitivity. We assign target sizes before searching over topologies, giving priority to the estimates that have the greatest influence on the controller. How well the vehicle drives with the resulting networks is a separate question that we answer in simulation.

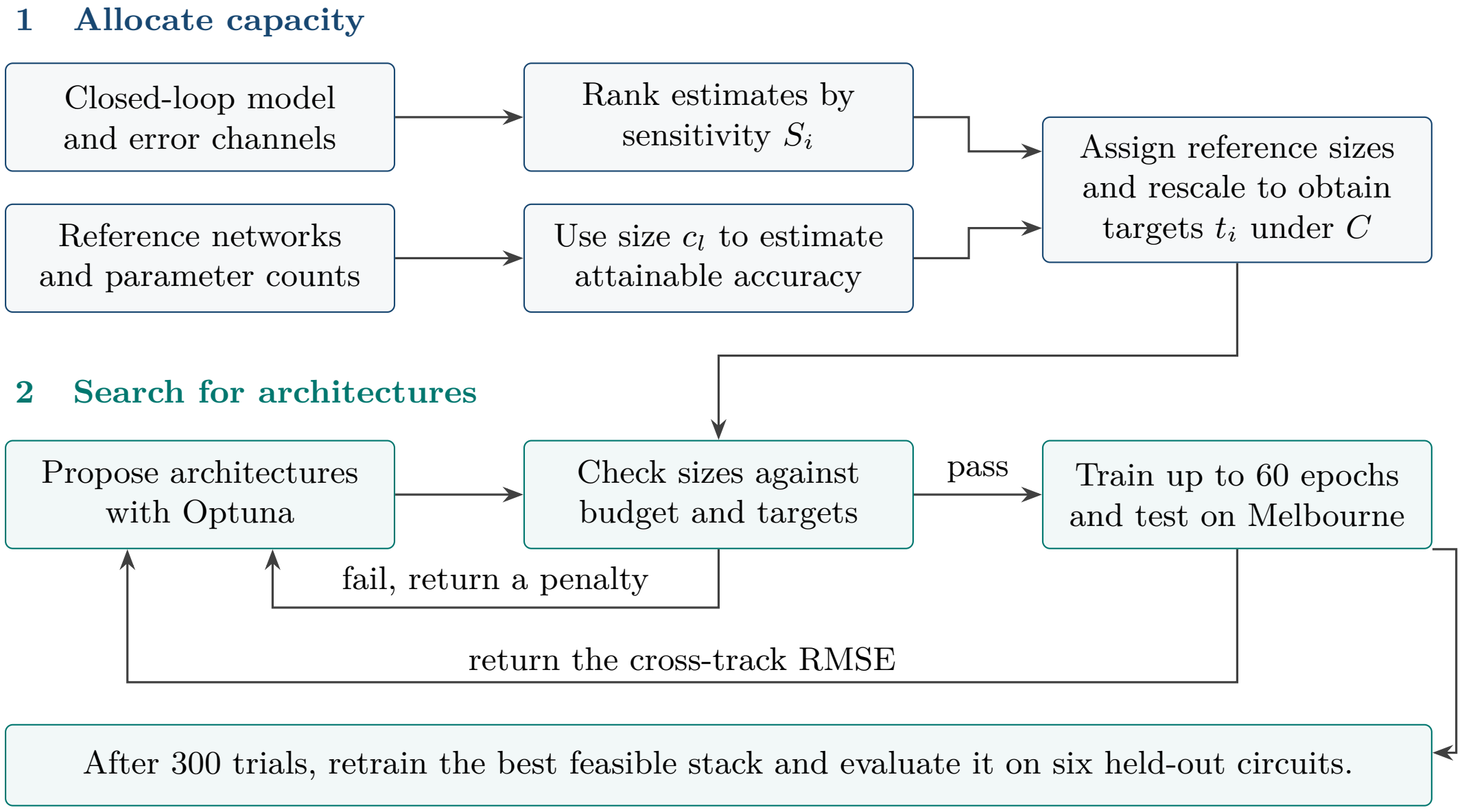
\begin{figure}[tb]
\centering
\begin{tikzpicture}[x=1cm,y=1cm,>=Stealth,font=\small,
 a/.style={draw=inkblue,fill=inkblue!4,rounded corners=2pt,minimum height=1.04cm,
 minimum width=3.75cm,align=center,inner sep=3pt},
 b/.style={a,draw=tealmark,fill=tealmark!5},
 arr/.style={->,semithick,draw=black!75}]
\node[anchor=west,inkblue,font=\small\bfseries] at (-1.9,1.62) {1\quad Allocate capacity};
\node[a] (s) at (0,.7) {Closed-loop model\\and error channels};
\node[a] (r) at (0,-.66) {Reference networks\\and parameter counts};
\node[a] (sc) at (5,.7) {Rank estimates by\\sensitivity $S_i$};
\node[a] (rc) at (5,-.66) {Use size $c_l$ to estimate\\attainable accuracy};
\node[a,minimum height=1.4cm] (alloc) at (10,0) {Assign reference sizes\\and rescale to obtain\\targets $t_i$ under $C$};
\draw[arr] (s)--(sc); \draw[arr] (r)--(rc);
\draw[arr] (sc.east)--++(.53,0) |- ([yshift=3.7mm]alloc.west);
\draw[arr] (rc.east)--++(.53,0) |- ([yshift=-3.7mm]alloc.west);
\node[anchor=west,tealmark,font=\small\bfseries] at (-1.9,-1.94) {2\quad Search for architectures};
\node[b] (ask) at (0,-2.94) {Propose architectures\\with Optuna};
\node[b] (test) at (5,-2.94) {Check sizes against\\budget and targets};
\node[b] (run) at (10,-2.94) {Train up to 60 epochs\\and test on Melbourne};
\draw[arr] (alloc.south) -- (10,-1.6) -| (test.north);
\draw[arr] (ask)--(test); \draw[arr] (test)--node[above,font=\footnotesize] {pass} (run);
\draw[arr] (test.south) -- (5,-4.03) -| node[pos=.25,above,font=\footnotesize] {fail, return a penalty} ([xshift=7mm]ask.south);
\draw[arr] (run.south) -- (10,-4.75) -| node[pos=.25,above,font=\footnotesize] {return the cross-track RMSE} ([xshift=-7mm]ask.south);
\node[b,minimum width=13.75cm,minimum height=0.78cm] (final) at (5,-5.55)
 {After 300 trials, retrain the best feasible stack and evaluate it on six held-out circuits.};
\draw[arr] (run.south east) -- ++(.23,0) |- ([yshift=1.2mm]final.east);
\end{tikzpicture}
\caption{SP-NAS assigns target sizes before training any proposed stack. In the search loop, Optuna learns from a penalty for an infeasible proposal or from a simulated trajectory after limited training. We retrain the selected architectures before evaluating them on new circuits.}
\label{fig:flow}
\end{figure}

In the first stage of Fig.~\ref{fig:flow}, we face a circular problem. To allocate capacity we would like to know how much more accurate each estimator would become with a larger network. Answering that question for every possible architecture would require much of the training we hope to avoid. Our experience with networks trained until their training loss levels off suggests a useful approximation. Within a family of networks for a given task, larger models tend to achieve better prediction accuracy when given sufficient training. We therefore use the number of trainable parameters as a proxy for the accuracy a candidate might ultimately attain.

Consider two available sizes and two estimates of unequal sensitivity. We give the larger size to the more sensitive estimate when we expect the extra parameters to yield comparable improvements on both tasks. The qualification matters. A measured error for a particular reference network describes one architecture trained under a particular protocol. It can be a poor predictor of the performance of a different architecture with the same parameter count. Section~\ref{sec:allocation} develops both interpretations of the allocation problem and illustrates their consequences.

In the second stage, many different layer configurations can fit the same target. We give each feasible proposal a limited training budget, install its three estimators in the simulated feedback loop and measure the root mean square error (RMSE) of the vehicle's lateral position relative to the centerline. This tracking error guides the next proposal. After selection, we retrain the chosen architectures using the full training protocol and evaluate them on circuits withheld from the search.

\subsection{Scope and organization}

This paper extends our recent work~\cite{zhu2027spnas} with a tutorial exposition of the feedback model, the sensitivity calculation and the architecture search. We derive the mathematics from first principles and work through the choices for a three-network perception stack. The vehicle measurements come from that study. The additional calculations show how changes in the model, the allocation rule or the error statistics can alter a design decision.

The remainder of the paper is organized as follows. Sections~\ref{sec:feedback} and~\ref{sec:learning} introduce the feedback loop and explain how the perception networks learn to estimate the quantities needed by the controller. Section~\ref{sec:propagation} shows how prediction errors propagate through the loop and affect tracking. We apply this analysis to the pure pursuit controller in Section~\ref{sec:vehicle} and derive the spectral sensitivity scores used to rank the estimates in Section~\ref{sec:spectral}. In Section~\ref{sec:allocation} we explain how we use this ranking to divide the parameter budget among the networks. Section~\ref{sec:search} describes how we search for architectures near the resulting target sizes, and Section~\ref{sec:eval} presents the results of the F1TENTH racing study. Section~\ref{sec:extensions} examines how bias, correlation and delay in the estimates can affect the choice of allocation. We discuss related work in Section~\ref{sec:related} and conclude in Section~\ref{sec:conclusion}.

To connect the feedback equations to the learning problem, we use the following notation throughout the paper. The observation $s$ is a scan, $z$ is the vector of quantities the controller needs, and $x$ is the state of the physical system. A component's prediction error is $\delta_i=\hat z_i-z_i$. The car's signed lateral error is $e$. We write $\rho$ for an RMSE computed from predictions and $R$ for one computed from the trajectory. The score $S_i$ gives the relative sensitivity for estimate $i$. The target $t_i$ is a share of the total parameter allowance $C$ expressed as a count, and $p_i$ is the actual count of the proposed network.

\section{From a Sensor Reading to a Closed Loop}\label{sec:feedback}

Suppose the heading network reports that the car is pointing to the left when it is actually traveling straight. The controller may steer to the right. The next scan will then show the road from a different position and angle. To decide how much of the parameter budget to devote to heading, we need to trace this sequence from the first erroneous estimate to the later positions of the car.

We begin by describing how a command changes the motion of the vehicle. We can then ask how estimates of that motion influence the next command.

The \emph{plant} is the physical system being controlled. Its state $x(t)\in\mathbb R^n$ collects enough information to determine its subsequent motion given its inputs and environment. Position alone generally fails this test. Two cars at the same location with different speeds travel different distances in the next second. We model the rate of change of the state by an ordinary differential equation~\cite{astrom2008feedback},
\begin{equation}
  \dot x(t)= f(x(t),u(t)),\qquad x(0)=x_0,\qquad u(t)\in\mathbb R^{n_u}.
  \label{eq:plant}
\end{equation}
Here $\dot x$ denotes the time derivative, and $u$ is the command applied at the actuator. A reference signal or time can enter $f$ as an additional argument. We assume that the motion is uniquely defined over the horizon of interest. For example, on each interval of constant input, continuity of $f$ and local Lipschitz continuity in $x$ ensure a unique local solution. We can continue it while it stays in a compact subset of the domain where these conditions hold.

The LiDAR sensor records a vector $s$ of ranges. The perception networks turn this scan into estimates of the quantities the controller needs. Their true values $z=h(x,w)\in\mathbb R^k$ depend on the vehicle state and the environment $w$. For instance, track width can be a component of $z$ even though it has no differential equation in the vehicle model. We write
\begin{equation}
 \hat z=z+\delta,\qquad \delta_i=\hat z_i-z_i,\qquad u=g(\hat z).
 \label{eq:measurement}
\end{equation}
A hat denotes an estimate, and the feedback law $g$ converts the estimates into a command. Substituting $u=g(\hat z)$ into~\eqref{eq:plant} closes the loop. The residuals $\delta_i$ can have nonzero means and can be correlated because the networks read the same scan. Earlier commands also influence which scan the networks receive.

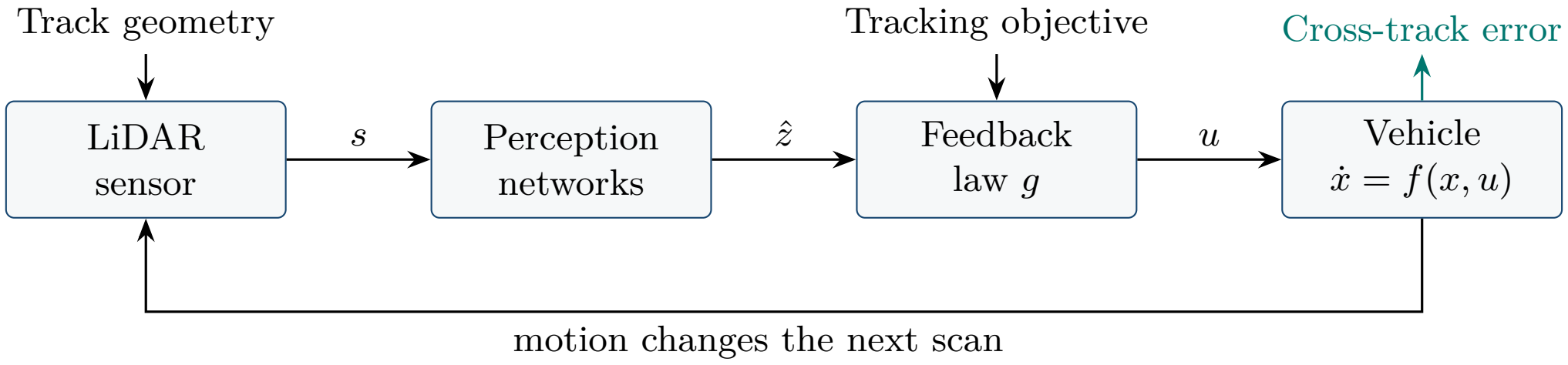
\begin{figure}[tb]
\centering
\begin{tikzpicture}[>=Stealth, x=1cm,y=1cm,font=\small,
 module/.style={draw=inkblue,fill=inkblue!4,align=center,rounded corners=2pt,
 minimum height=10mm,minimum width=24mm},link/.style={->,semithick}]
 \node[module] (sense) at (0,0) {LiDAR\\sensor};
 \node[module] (learn) at (3.65,0) {Perception\\networks};
 \node[module] (control) at (7.3,0) {Feedback\\law $g$};
 \node[module] (car) at (10.95,0) {Vehicle\\$\dot x=f(x,u)$};
 \draw[link] (sense)--node[above] {$s$} (learn);
 \draw[link] (learn)--node[above] {$\hat z$} (control);
 \draw[link] (control)--node[above] {$u$} (car);
 \draw[link] (car.south)--++(0,-.8) -| node[pos=.26,below] {motion changes the next scan} (sense.south);
 \node[above=4mm of sense] (w) {Track geometry};
 \draw[link] (w)--(sense);
 \node[above=4mm of control] (r) {Tracking objective};
 \draw[link] (r)--(control);
 \node[above=4mm of car,tealmark] (err) {Cross-track error};
 \draw[link,tealmark] (car)--(err);
\end{tikzpicture}
\caption{Perception and feedback. The simulator can use the true position to evaluate tracking even when the controller sees only estimates. A change in one network can affect the scans that all three networks subsequently process.}
\label{fig:feedback}
\end{figure}

Figure~\ref{fig:feedback} also distinguishes the information used to steer from the information used to evaluate steering. For a fixed initial condition, let $\bar x(t)$ denote the trajectory using the true $z$ and $x(t)$ the trajectory using $\hat z$. Let $x_r(t)$ be a desired motion. Whenever all three states are expressed in the same coordinates, the tracking error splits as
\[
 x(t)-x_r(t)=\underbrace{\bar x(t)-x_r(t)}_{\text{nominal tracking error}}
           +\underbrace{x(t)-\bar x(t)}_{\text{effect of imperfect perception}}.
\]
Even the nominal car may cut a corner. A timing change or a different initial condition can also change the first term. We use the same environment, initial state, controller and timing convention when isolating the effect of perception. For a path specified only as a curve there may be no prescribed $x_r(t)$. Section~\ref{sec:propagation} then measures error by distance to the curve.

\subsection{How prediction errors change the closed-loop dynamics}

If we change just one estimate, the car may begin to turn even when it is perfectly centered. The same change could also affect how strongly the controller steers a displaced car back toward the centerline. A local linear model lets us distinguish these effects.

The Jacobian $D_x f$ is the matrix whose entry $(a,b)$ is the partial derivative of component $a$ of $f$ with respect to state coordinate $b$. Multiplying this matrix by a small state displacement gives the linear part of the change in $f$. For now let the controller update continuously. Introduce a vector of error parameters $\varepsilon$ and a smooth observation model $\hat z(x,\varepsilon)$ with $\hat z(x,0)=h(x,w)$. Holding $w$ fixed, put
\[
 F(x,\varepsilon)=f\big(x,g(\hat z(x,\varepsilon))\big).
\]
We use $\varepsilon$ for a parameter in an error model and $\delta$ for the realized residual in~\eqref{eq:measurement}. For an offset $\hat z_i=z_i+\varepsilon_i$ the two coincide. A gain error $\hat z_i=(1+\varepsilon_i)z_i$ instead gives $\delta_i=\varepsilon_i z_i$.

Suppose $F(x^\star,0)=0$. Such a state is an equilibrium. For example, a car traveling straight at the desired speed appears stationary in coordinates that move with the reference. Define $A(\varepsilon)=D_xF(x^\star,\varepsilon)$ and $A=A(0)$. With all derivatives evaluated at the nominal operating point, the chain rule gives
\begin{align}
 A&=D_x F=f_x+f_u g_{\hat z} h_x, \label{eq:chain}\\
 d_i&=\partial_{\varepsilon_i} F
      =f_u g_{\hat z}\,\partial_{\varepsilon_i}\hat z,
 & B_i&=\left.\frac{\partial}{\partial\varepsilon_i}
                 D_x F(x^\star,\varepsilon)\right|_{\varepsilon=0}.
 \label{eq:both}
\end{align}
The subscripts on $f,g,h$ denote partial derivatives. Reading $f_u g_{\hat z} h_x$ from right to left traces a state displacement through the observation, the command and the resulting state derivative. The dimensions are $(n\times n_u)(n_u\times k)(k\times n)$, so this product can be added to $f_x$. The column $d_i$ describes how the error changes the state derivative at the operating point. The matrix $B_i$ describes how it changes the response to a displacement from that point.

To see both effects without dropping one in a Taylor expansion, first fix $\varepsilon$ and expand in $q=x-x^\star$. Then expand the constant and linear coefficients in $\varepsilon$. With bounded derivatives through order three nearby,
\begin{align}
 \dot q&=F(x^\star,\varepsilon)+A(\varepsilon)q+O(\|q\|^2),\nonumber\\
 F(x^\star,\varepsilon)&=\sum_i d_i\varepsilon_i+O(\|\varepsilon\|^2),&
 A(\varepsilon)&=A+\sum_i B_i\varepsilon_i+O(\|\varepsilon\|^2).
 \label{eq:two-expansions}
\end{align}
Here $O(\|q\|^2)$ denotes a term bounded in norm by a constant times $\|q\|^2$ near zero. The product $\varepsilon_i B_i q$ is first order in the parameter at fixed $q$ and second order in a joint expansion in $(q,\varepsilon)$. A first-order joint expansion keeps $d_i\varepsilon_i$ and drops that product. A perturbation analysis of the Jacobian deliberately retains the coefficient $B_i$. The distinction explains why the two calculations can rank sensors differently.

We can see each effect in isolation by asking a controller to hold one coordinate at zero. Take $\dot x=u$ and $u=-a\hat x$, where $a>0$. If $\hat x=x+\varepsilon$, then $\dot x=-ax-a\varepsilon$, so $d=-a$ and $B=0$. From $x(0)=0$ a constant bias yields $x(t)=-\varepsilon(1-e^{-at})$. The state moves away from the desired value even though the Jacobian has stayed fixed.

Now suppose the sensor scales the measurement, so $\hat x=(1+\varepsilon)x$. Then $\dot x=-a(1+\varepsilon)x$ and at the origin $d=0$, $B=-a$. The solution $x(t)=x(0)e^{-a(1+\varepsilon)t}$ stays at zero whenever $x(0)=0$. From a nonzero starting point, the gain changes the decay rate for $\varepsilon>-1$. At $\varepsilon=-1$ the state stays fixed, and for $\varepsilon<-1$ its magnitude grows. Both models have the same nominal Jacobian $-a$. To interpret the sensitivity of that Jacobian, we must also specify how an estimation error enters the controller.

\subsection{The state transition over one sampling interval}

The scalar examples use an exponential to describe how a displacement evolves in time. The same idea tells us how much of a steering error remains when the next scan arrives. For the linear system $\dot q=Aq+b(t)$, define the matrix exponential by
\[
 e^{At}=I+At+\frac{A^2t^2}{2!}+\cdots
       =\sum_{j=0}^{\infty}\frac{A^j t^j}{j!}.
\]
The series converges absolutely since its terms in any induced matrix norm are bounded by the corresponding scalar series for $\exp(\|A\||t|)$. Differentiating gives $Ae^{At}=e^{At}A$. Thus the derivative of $e^{-At}q(t)$ equals $e^{-At}b(t)$. Integration followed by multiplication by $e^{At}$ yields
\begin{equation}
 q(t)=e^{At}q(0)+\int_0^t e^{A(t-\tau)}b(\tau)\,d\tau .
 \label{eq:variation}
\end{equation}
The factor $e^{A(t-\tau)}$ propagates a disturbance applied at $\tau$ over the remaining time $t-\tau$. For the affine approximation in~\eqref{eq:two-expansions} at fixed $\varepsilon$, substitute $A(\varepsilon)$ for $A$ and $F(x^\star,\varepsilon)$ for $b(t)$ in~\eqref{eq:variation}. Comparing exponentials alone would omit the entire contribution of the constant bias in the first scalar example.

A digital controller can hold its command fixed while the vehicle continues to move. Consider an open-loop linearized plant $\dot q=A_cq+B_c u$ in deviation coordinates. A zero-order hold keeps $u_j$ fixed over $[j\Delta,(j+1)\Delta)$ for a sample period $\Delta>0$. Writing $q_j=q(j\Delta)$ and changing variables in~\eqref{eq:variation} gives
\begin{equation}
 q_{j+1}=Pq_j+Qu_j,\qquad
 P=e^{A_c\Delta},\qquad Q=\int_0^\Delta e^{A_c r}B_c\,dr .
 \label{eq:zoh}
\end{equation}
This formula requires no inverse of $A_c$. One computational shortcut is to exponentiate the block matrix with block rows $[A_c\ B_c]$ and $[0\ 0]$ for time $\Delta$. The upper blocks of the result are $P$ and $Q$ by the power series, since the input has derivative zero.

If the input is computed from the current measurement using $u_j=K(H_z q_j+\delta_j)$, where $H_z$ linearizes the measured quantities and the feedback sign is in $K$, then
\begin{equation}
 q_{j+1}=Mq_j+G\delta_j,\qquad
 M=P+QKH_z,\qquad G=QK .
 \label{eq:sampled}
\end{equation}
Closing the loop after sampling generally differs from sampling a continuously updated controller, whose transition would be $e^{(A_c+B_c K H_z)\Delta}$. The distinction is visible even for the scalar integrator with gain $-a$. Its sampled multiplier is $1-a\Delta$, whereas continuous correction gives $e^{-a\Delta}$. The former has magnitude less than one only for $0<a\Delta<2$. In this example a slowly updated controller can destabilize a plant that the continuous law stabilizes.

\subsection{A tracking calculation with position and velocity}\label{sec:integrator}

To see why an error in one scan can matter several updates later, consider a point moving along a line. Its state is $x=[p\ v]^\top$, where $p$ is position and $v$ is velocity. With a constant acceleration command $u_j$, velocity changes by $\Delta u_j$ and position by $\Delta v_j+\Delta^2 u_j/2$. Thus integrating $\dot p=v$ and $\dot v=u$ during one hold gives
\[
  P=\begin{bmatrix}1&\Delta\\0&1\end{bmatrix},
  \qquad Q=\begin{bmatrix}\Delta^2/2\\ \Delta\end{bmatrix}.
\]
If a desired motion satisfies $x_{r,j+1}=P x_{r,j}+Q u_{r,j}$, choose $u_j=u_{r,j}+K(\hat x_j-x_{r,j})$. Subtraction shows that $q_j=x_j-x_{r,j}$ satisfies~\eqref{eq:sampled} with $H_z=I$. For $\Delta=0.1$\,s, position in meters, velocity in m/s and numerical gain $K=[-2\ \ -3]$, we obtain
\begin{equation}
 M=\begin{bmatrix}0.99&0.085\\-0.20&0.70\end{bmatrix},
 \qquad
 G=\begin{bmatrix}-0.010&-0.015\\-0.20&-0.30\end{bmatrix}.
 \label{eq:integrator-numbers}
\end{equation}
Start at rest on the reference, with $q_0=0$. An overestimate of position by $0.10$\,m and an exact velocity reading produce an acceleration correction of $-0.20$\,m/s$^2$. Multiplying the first column of $G$ by $0.10$ gives $q_1=(-0.001,-0.02)^\top$ in meters and meters per second. After one period the position is only $1$\,mm behind the reference, but the velocity is already $0.02$\,m/s too low. If the next measurement is exact, the position component of $Mq_1$ is $0.99(-0.001)+0.085(-0.02)=-0.00269$\,m. Thus a single bad reading can have a larger effect two samples later than it had after the first sample.

For $\delta_j=0$ we have $q_j=M^jq_0$. An eigenvector of $M$ with eigenvalue $\lambda$ evolves by the factor $\lambda^j$. Decay from every initial condition requires all eigenvalues to have modulus less than one. This is also sufficient, since powers of a Jordan block of size $m$ have entries of the form $\binom{j}{l}\lambda^{j-l}$ for $0\le l<m$, which decay for $|\lambda|<1$ (a zero-eigenvalue block eventually vanishes). Here the characteristic polynomial is $\lambda^2-1.69\lambda+0.71$, with roots about $0.908$ and $0.782$. The example is stable, yet its position error initially grows after the measurement error has disappeared. Stability is a statement about the long run. The finite trajectory still matters to a vehicle approaching a boundary.

\section{Learning the Perception Maps}\label{sec:learning}

Each entry in a LiDAR scan gives a range along one ray. A nearby return
on the left may tell us how far the car is from the wall. To estimate its
heading, we might examine how the ranges vary across several adjacent rays.
These tasks draw on the same scan, yet they may benefit from different
networks. To decide how to divide a parameter budget, we need to understand
what a network can learn from the scan and how its design determines its
size. We can calculate the size before training. Predicting the accuracy
that the trained network will achieve is considerably harder.

\subsection{From a labeled scan to a prediction error}

Let \(s\in\mathbb R^{n_s}\) denote a scan, with the rays ordered by bearing. Its
label \(z=h(x,w)\) gives the quantities of interest at the instant of
acquisition, as determined by the vehicle state \(x\) and environment \(w\).
For example, a simulator that knows the vehicle pose and the track geometry
can in principle supply labels for all three targets. At deployment a
network must infer its target from the scan alone. The architecture
\(\alpha_i\) specifies the operations and their interconnections, and the
vector \(\omega_i\) contains the numerical coefficients that training can
change. The resulting prediction and signed residual are
\begin{equation}
 \hat z_i=f_{\alpha_i,\omega_i}(s),\qquad
 \delta_i=\hat z_i-z_i,\qquad
 p_i(\alpha_i)=\dim(\omega_i).
 \label{eq:learn-map}
\end{equation}
A residual of \(0.02\) for a distance in meters means an overestimate of
\(2\,\mathrm{cm}\). For a heading expressed in radians the same number
means about \(1.15^\circ\). Throughout this discussion a heading error is
represented in a local angular coordinate. If headings run across the
\(-\pi,\pi\) cut, the signed principal difference
\(\operatorname{atan2}(\sin\delta_i,\cos\delta_i)\) avoids counting
a small discrepancy across the cut as nearly a full revolution.

A network that overestimates the wall distance on one scan and underestimates
it by the same amount on the next has zero mean error over the pair. Either
prediction could still lead to an incorrect steering command. Squaring the
residuals prevents this cancellation and gives larger errors more weight.
For a set \(D\) of labeled examples, define
\begin{equation}
 \widehat J_i(\omega_i\mid\alpha_i,D)
 =\frac{1}{2|D|}\sum_{(s,z)\in D}
   \big(f_{\alpha_i,\omega_i}(s)-z_i\big)^2,
 \qquad \rho_i(D)=\sqrt{2\widehat J_i(\omega_i\mid\alpha_i,D)} .
 \label{eq:learn-erm}
\end{equation}
This is a convenient regression loss for explaining training. The factor
\(1/2\) cancels the factor of two when differentiating a square. The root
mean square error (RMSE) \(\rho_i\) restores the units of the target and
ranks predictors in the same order as the loss on a common set. We use
\(\rho_i\) to describe a prediction and \(R\) to describe a trajectory.

Before allocating extra parameters to an estimator, it helps to ask what
limits the accuracy of a prediction made from the scan alone.
Consider random scans and labels \((S,Z)\) with finite second moments.
For a fixed scan \(s\), let \(\mu_i(s)=\mathbb E[Z_i\mid S=s]\) be the
conditional mean label. At any candidate prediction \(a\),
\begin{align}
 \mathbb E[(a-Z_i)^2\mid S=s]
 &=\big(a-\mu_i(s)\big)^2+
     \mathbb E[(Z_i-\mu_i(s))^2\mid S=s].
 \label{eq:learn-conditional}
\end{align}
To see this, insert and subtract \(\mu_i(s)\) inside the square. The
cross term vanishes because the mean deviation from the conditional mean
is zero. Thus the best unconstrained squared-error prediction is the
conditional mean~\cite{goodfellow2016deep}. The remaining conditional
variance measures ambiguity given the available input. If an occlusion
makes two equally likely track widths of \(3\) and \(4\,\mathrm m\)
indistinguishable, predicting \(3.5\,\mathrm m\) still incurs a conditional
RMSE of \(0.5\,\mathrm m\). Adding filters cannot resolve this ambiguity.
A second view might.

Even when a scan determines the label unambiguously, two networks with
the same architecture can give different predictions. To separate this
variability from the ambiguity in the scan, fix the architecture and
imagine repeating the training procedure. Each time, draw a training set,
initialize the coefficients at random and shuffle the training examples.
Denote the resulting random prediction at \(s\) by \(F_i(s)\), and write
\(\bar F_i(s)=\mathbb E_{\rm train}[F_i(s)]\) for its average over such
training runs. Assume the test pair \((S,Z)\) is independent of the training
procedure. Applying \eqref{eq:learn-conditional} to each trained predictor
and expanding around \(\bar F_i(s)\) gives
\begin{align}
 \mathbb E[(F_i(s)-Z_i)^2\mid S=s]
 &=
 \underbrace{(\bar F_i(s)-\mu_i(s))^2}_{\text{squared bias}}
 +\underbrace{\mathbb E_{\rm train}[(F_i(s)-\bar F_i(s))^2]}_{\text{training variance}}
 \notag\\
 &\quad +\underbrace{\mathbb E[(Z_i-\mu_i(s))^2\mid S=s]}_{\text{ambiguity given the scan}} .
 \label{eq:learn-bias}
\end{align}
The expectation on the left averages over training and the test label.
With too few features the network may systematically miss a geometric
relationship, increasing the first term. With limited data a more flexible
network may fit peculiarities of the sampled laps, increasing the second.
The two effects explain why a larger network can improve the fit to
the training data yet predict less accurately on new scans. Repeating
training on one fixed dataset with new random seeds measures only the
variation conditional on those data. Changing the test circuit while
keeping the trained weights fixed answers a different question about
transfer to new track geometries.

\subsection{How a one-dimensional convolutional network reads the scan}

Suppose a change in range reveals an opening in the wall. As the car
turns, that change moves across the scan. It would be wasteful to learn a
separate detector for every possible location. To see how a convolutional
layer shares one detector across locations, first consider a dense layer.
It maps an input vector \(a\) to \(Wa+b\). Each row of \(W\)
defines one weighted sum and the corresponding entry of \(b\) adds an
offset. With \(n_{\rm in}\) inputs and \(n_{\rm out}\) outputs the
layer has \((n_{\rm in}+1)n_{\rm out}\) parameters. A convolutional
layer exploits the ordering of rays. A short filter slides along the
scan, reusing the same coefficients at every location. A filter with
coefficients \((-1,0,1)\), for example, responds to a change in range
across its three rays and gives zero on a constant sequence when its bias is zero.

Write \(a_{c,j}\) for the input in channel \(c\) at position \(j\).
The original scan has a single channel. Successive layers can supply
several features at each position. For input length \(n\), \(c_{\rm in}\)
input channels and \(c_{\rm out}\) filters of length \(q\), suppose
the window advances one position at a time (unit stride) and stays
entirely within the sequence (no padding). The weighted sum before
applying a nonlinear function, called the pre-activation, is then
\begin{equation}
 u_{d,j}=b_d+\sum_{c=1}^{c_{\rm in}}\sum_{l=0}^{q-1}
        W_{d,c,l} a_{c,j+l},\qquad 1\le j\le n-q+1 .
 \label{eq:learn-conv}
\end{equation}
Here \(d\) indexes the output channel. This is the cross-correlation convention commonly called convolution in
deep learning~\cite{goodfellow2016deep}. The last filter window ends at
position \(n\). A filter needs \(q c_{\rm in}\) coefficients and one
bias regardless of how far it slides. The parameter count and the number
of multiply--accumulate operations (MACs) in its layer are therefore
\begin{equation}
 p_{\rm conv}=(q c_{\rm in}+1)c_{\rm out},\qquad
 M_{\rm conv}=(n-q+1)q c_{\rm in} c_{\rm out}.
 \label{eq:learn-mac}
\end{equation}
We count one MAC per input--weight product accumulated into an output,
omitting separate bias additions. A dense layer similarly uses
\(n_{\rm in} n_{\rm out}\) MACs. These counts describe direct evaluation.

We might now stack several layers to combine simple features into a more
complex indication of track geometry. With weighted sums and biases alone,
the entire stack would still implement a single affine map. For example,
composing two affine layers gives
\(W_2(W_1a+b_1)+b_2=(W_2W_1)a+(W_2b_1+b_2)\).
Applying a nonlinear function to each pre-activation lets a layer respond
differently to positive and negative features. The rectified linear unit
(ReLU) and exponential linear unit (ELU, with unit scale here) are
\[
 \phi_{\rm ReLU}(u)=\max(0,u),\qquad
 \phi_{\rm ELU}(u)=
 \begin{cases}
 u & u\ge 0,\\
 \exp(u)-1 & u<0 .
 \end{cases}
\]
When several neighboring rays indicate the same feature, the next layer
may only need to know how strongly it was detected in that part of the scan.
A maximum pooling layer retains the largest activation in each window.
For window length and stride both equal to \(b\) and with incomplete
trailing windows discarded, output \(j\) in channel \(d\) is
\[
 a^{\rm next}_{d,j}=\max_{1\le l\le b}
   \phi(u_{d,b(j-1)+l}),\qquad
 1\le j\le \left\lfloor\frac{n-q+1}{b}\right\rfloor .
\]
This reduces the length of the sequence at the cost of losing information
about exactly where a feature occurred. Both the activation and this pooling
operation have zero trainable parameters.

Pooling also changes the range of angles a later filter can examine.
We can trace this effect back to the original rays without knowing any
of the learned weights. Suppose that successive features are spaced
\(j_0\) original rays apart
and each can depend on a span of \(r_0\) rays. Initially \(j_0=r_0=1\).
A filter of length \(q\) extends this span by \((q-1)j_0\), and pooling
adds \((b-1)j_0\). Thus one block gives
\begin{equation}
 r_1=r_0+(q+b-2)j_0,\qquad j_1=bj_0 .
 \label{eq:learn-rf}
\end{equation}
This span is the theoretical \emph{receptive field} of a pooled feature.
A given scan may activate only a few of the paths within it. For three
length-three convolutions with pooling strides \(2,4,4\), the pairs
\((r,j)\) progress from \((1,1)\) to \((4,2)\), \((14,8)\) and
\((54,32)\). The final dense layer can combine features from many such
windows. Hence a receptive field of \(54\) at the last convolutional block
does not limit the final heading estimate to a single group of \(54\) rays.

\subsection{Counting a complete stack before training}\label{sec:learning-cost}

Consider the SP-NAS stack selected at \(C=100{,}000\). We can check its
size using only the layer descriptions. Use the conventions of
\eqref{eq:learn-conv}--\eqref{eq:learn-mac} with \(q=3\), a bias for
each filter and dense output, and nonoverlapping pooling. After the last
block, \emph{flattening} lays out all positions and channels in one vector
without changing their number. A hidden dense layer followed by a scalar
linear output produces the estimate.

For left-wall distance the input has \(1{,}080\) positions. Four filters
produce \(1{,}078\) positions each, which pooling in pairs reduces to
\(539\). There are \(4\cdot539=2{,}156\) inputs to the hidden layer
of width \(16\). For track width one filter and pooling in groups of four
give \(\lfloor 1{,}078/4\rfloor=269\) inputs to a layer of width \(128\).
The respective counts are
\begin{align*}
 p_{\rm wall}  &=4(3+1)+(2{,}156+1)16+(16+1)=34{,}545,\\
 p_{\rm width} &=(3+1)+(269+1)128+(128+1)=34{,}693 .
\end{align*}
The two estimators use almost the same number of parameters, although
they distribute them quite differently between features and hidden units.

For heading the three blocks use \(8,8,32\) filters and the pooling strides
in the receptive field example. Following the lengths through convolution
and pooling gives
\[
 1{,}080\to1{,}078\to539\to537\to134\to132\to33.
\]
Thus the dense input has \(33\cdot32=1{,}056\) entries. Counting the
biases once per filter and once per dense output gives
\begin{align*}
 p_{\rm heading}
 &=8(3+1)+8(3\cdot8+1)+32(3\cdot8+1)\\
 &\quad +(1{,}056+1)16+(16+1)=17{,}961 .
\end{align*}
For the same network the direct MAC count is
\begin{align*}
 M_{\rm heading}
 &=1{,}078\cdot3\cdot8+537\cdot3\cdot8\cdot8+
   132\cdot3\cdot8\cdot32\\
 &\quad +1{,}056\cdot16+16=247{,}264.
\end{align*}
\begin{table}[tbp]
 \centering
 \caption{Counts derived from the selected \(100\)k stack. Parameter counts
 include biases. MACs cover direct convolutional and dense operations for
 one scan, excluding activations, pooling, and data movement.}
 \label{tab:learning-cost}
 \small
 \setlength{\tabcolsep}{10pt}
 \renewcommand{\arraystretch}{1.1}
 \begin{tabular}{@{}lrrrr@{}}
 \toprule
 & \multicolumn{3}{c}{Trainable parameters} & \\
 \cmidrule(lr){2-4}
 Estimate & Convolutional & Dense & Total & MACs per scan \\
 \midrule
 Left-wall distance & 16       & 34{,}529 & 34{,}545 & 47{,}448\\
 Track width        & 4        & 34{,}689 & 34{,}693 & 37{,}794\\
 Heading            & 1{,}032  & 16{,}929 & 17{,}961 & 247{,}264\\
 \midrule
 Complete stack     & 1{,}052  & 86{,}147 & 87{,}199 & 332{,}506\\
 \bottomrule
 \end{tabular}
\end{table}

The smallest network by parameter count requires the most arithmetic
(Table~\ref{tab:learning-cost}). Heading uses about
\(21\%\) of the trainable parameters in this stack but accounts for about
\(74\%\) of the MACs. Sliding a small set of filters across many locations
explains the difference. At four bytes per scalar, storing the parameters
alone requires \(348{,}796\) bytes. A device must also handle intermediate
features, temporary storage and possibly other tasks. Execution time depends
on how efficiently the device performs these operations. The table allows
a direct check of the size constraint without implying a latency measurement.

\subsection{How training changes the coefficients}

The counts in Table~\ref{tab:learning-cost} tell us how many coefficients
we can adjust. Starting from the output, we work backward to calculate how
a small change in each coefficient would affect the loss.
For one example and a scalar output the loss is \(L=(\hat z_i-z_i)^2/2\), so
\(\partial L/\partial\hat z_i=\delta_i\). For a dense layer with input
\(a\), pre-activation \(u=Wa+b\), output \(h=\phi(u)\) and incoming
derivative \(g=\nabla_h L\), the chain rule gives
\begin{equation}
 d=g\odot\phi'(u),\quad
 \nabla_W L=d a^\top,\quad \nabla_b L=d,\quad \nabla_a L=W^\top d .
 \label{eq:learn-back}
\end{equation}
Here \(\odot\) multiplies corresponding entries. For ReLU we have
\(\phi'(u)=1\) for \(u>0\) and \(0\) for \(u<0\). At the corner
\(u=0\), one convention is to propagate a zero derivative. In particular
\(\partial u_j/\partial W_{jl}=a_l\), which explains the outer product.
The last expression supplies the incoming derivative for the preceding
layer. Applying the same rule in reverse order through the network is
backpropagation. With maximum pooling the selected maximum receives the
derivative. At a tie a consistent choice of one maximizer suffices to specify
a backward computation. Because a convolutional filter reuses each weight
at several positions, the chain rule sums the contributions from all of them,
\[
 \frac{\partial L}{\partial W_{d,c,l}}=
 \sum_j\frac{\partial L}{\partial u_{d,j}}\,a_{c,j+l} .
\]

A gradient points in the direction of steepest local increase in Euclidean
coordinates. At a differentiable point with nonzero gradient, moving a
sufficiently small distance in the opposite direction reduces the loss.
Indeed, a first-order expansion at the current coefficients gives
\[
 L(\omega-\eta\nabla L(\omega))
 =L(\omega)-\eta\|\nabla L(\omega)\|_2^2+o(\eta),
\]
where the remainder divided by \(\eta\) tends to zero as
\(\eta\downarrow0\). A step long enough to switch a pooling winner can
change the local derivative.

As a small numerical example, filter the sequence \((1,2,4,3)\) with
\((-1,0,1)\) and zero bias. The two outputs are \(3\) and \(1\).
Applying a ReLU and taking the maximum gives \(3\). If this is the
prediction and the label is \(2\), the output derivative is \(1\).
Only the first window wins the maximum, so the weight gradient is
\((1,2,4)\). Holding the bias fixed, a gradient step of size \(0.01\)
subtracts \(0.01(1,2,4)\) from the weights. The first output falls to
\(3-0.01(1^2+2^2+4^2)=2.79\), the second to \(0.78\), and the loss
falls from \(0.5\) to about \(0.312\). The very same update changes
both windows because both use the same filter.

The example illustrates the effect of a single scan. Across a lap,
gradients from different scans may point in quite different directions.
A minibatch update averages gradients over a small set of examples. One
pass through the training set is an epoch. Adam~\cite{kingma2015adam},
used in the final training of the racing estimators, keeps two running
averages for the minibatch gradient \(g_t\) at iteration \(t\). With
\(m_0=v_0=0\), decay factors \(0\le\beta_1,\beta_2<1\), learning
rate \(\eta_t>0\), and \(\epsilon_{\rm opt}>0\), its basic update is
\begin{align}
 m_t &= \beta_1m_{t-1}+(1-\beta_1)g_t,&
 v_t &= \beta_2v_{t-1}+(1-\beta_2)g_t\odot g_t,\notag\\
 \hat m_t&=m_t/(1-\beta_1^t),&
 \hat v_t&=v_t/(1-\beta_2^t),\notag\\
 \omega_t&=\omega_{t-1}-
 \eta_t\frac{\hat m_t}{\sqrt{\hat v_t}+\epsilon_{\rm opt}}.&&
 \label{eq:learn-adam}
\end{align}
The square root and division act coordinate by coordinate. The factors
\(1-\beta^t\) are the sums of the weights assigned to the first \(t\)
observations in the respective moving averages. Dividing by them corrects
for initialization at zero under stationary gradient moments. The numerator
smooths the direction of the update. The denominator scales it according to
recent gradient magnitudes.

The flexibility of a large network also allows it to fit details specific
to the training laps. One way to limit overfitting is to discourage large
weights by adding the quadratic penalty \(\lambda\|\omega\|_2^2/2\),
with \(\lambda>0\), to the loss \(J\). For plain gradient descent,
the resulting update has the form
\[
 \omega-\eta(\nabla J(\omega)+\lambda\omega)
 =(1-\eta\lambda)\omega-\eta\nabla J(\omega).
\]
For \(0<\eta\lambda<1\), each step shrinks the old weights before adding
the correction from the data. With Adam, including \(\lambda\omega\)
in \(g_t\) also changes the moving averages, so a decoupled decay applied
directly to the weights generally gives a different update. A separate
operation called gradient clipping can limit the effect of a minibatch
with unusually large gradients. For example, replacing \(g\) by
\(g/\max(1,\|g\|_2/\tau)\) limits its norm to \(\tau>0\) and preserves
its direction when it is nonzero.

As training proceeds, the loss on the training examples may level off.
This plateau tells us that further updates under the current schedule
are making little progress on those examples. To assess whether the
network is still improving on unseen examples, we monitor a validation
set withheld from gradient computation. Its loss can guide learning-rate
reductions and early stopping.

For sequential data, the choice of what to hold out matters. Two scans
acquired milliseconds apart may be almost identical. Splitting
individual scans at random could put one in training
and the other in validation. Holding out whole laps or episodes tests
generalization to new runs more directly. Even such a validation set
influences the selected model once we use it to choose an epoch or
architecture. A separate evaluation set is needed to assess the result
after selection.

\subsection{From individual predictions to a steering decision}

Even a precise estimate of each network's RMSE leaves open how their
errors combine in the controller. On the straight section of track in
Section~\ref{sec:intro}, the error in the inferred lateral position is
\(\delta_{\rm width}/2-\delta_{\rm wall}\). The two residuals can be
correlated because both networks use the same scan. For
expectation over a common set of scans,
\begin{equation}
 \mathbb E\!\left[\left(\tfrac12\delta_{\rm width}-
       \delta_{\rm wall}\right)^2\right]
 =\rho_{\rm wall}^2+\tfrac14\rho_{\rm width}^2-
     \mathbb E[\delta_{\rm wall}\delta_{\rm width}] .
 \label{eq:learn-joint}
\end{equation}
The last term includes any product of biases as well as the covariance.
Let the error magnitudes be \(5\,\mathrm{cm}\) for the wall and
\(10\,\mathrm{cm}\) for the width on every scan, as in our opening
example. Equal signs make the offset error vanish. Opposite signs
make its magnitude \(10\,\mathrm{cm}\).
The two component RMSEs are identical in the two cases. A weighted sum
of them cannot distinguish these outcomes.

There is a further complication when moving from recorded scans to a
vehicle in motion. A prediction can influence which scan the vehicle
will encounter next. Suppose a candidate overestimates the width at the entrance to a bend.
The resulting steering command may take the car closer to a wall, where
the next scan differs from the one recorded during a lap on the centerline. This
dependence of future inputs on current predictions is familiar from
sequential learning~\cite{ross2011reduction}. To express it mathematically,
let \(P_0\) be a fixed distribution of labeled scans and
\(P_{\alpha,t}\) the distribution at step \(t\) under a particular trained
stack, given a distribution of starting conditions and disturbances.
For the same residual function \(\delta_i\), the two quantities
\[
 \mathbb E_{P_0}[\delta_i^2]\qquad\text{and}\qquad
 \frac{1}{H}\sum_{t=0}^{H-1}\mathbb E_{P_{\alpha,t}}[\delta_i^2]
\]
can differ even with infinitely many samples. The second quantity also
leaves out how the controller reacts to the errors over time. This is
why a candidate is ultimately evaluated by driving with its own estimates.

So far, the three estimates have interacted through steering. They could
also interact during training if the estimators shared some of their
coefficients. A common feature map \(F_0\) followed by task-specific output maps
\(F_i\) could produce \(\hat z_i=F_i(F_0(s))\). Such multi-task learning
can exploit shared structure~\cite{caruana1997multitask}. The count would
be \(p_0+\sum_i p_i^{\rm head}\), with the common part counted once.
Training with a joint loss \(\sum_i \lambda_i\widehat J_i\) sends
\(\sum_i \lambda_i\nabla_{\omega_0}\widehat J_i\) to the shared
coefficients. If two gradients point in opposite directions, making
progress on one task can hurt another. Both the scale of each loss and the
point at which the heads separate then matter.

Separate networks allow different pooling schedules from the first layer,
independent retraining and independent assignment to accelerator partitions.
They also duplicate some computation. SP-NAS studies the design problem
under this modularity choice. A comparison at equal cost with a shared
network would require searching the shared layers and the heads together.
In particular, changing the shared layers could change all three accuracy
curves at once.

The first stage of SP-NAS divides the budget before we know how accurate
each candidate will be after training. In our experiments, larger networks generally
gave more accurate predictions when trained long enough for the training
loss to level off. This observation motivates using parameter count as a
proxy for the accuracy we expect after sufficient training. It gives us a
reason to reserve more capacity for an estimate that strongly affects
steering. Equation~\eqref{eq:learn-bias} explains why this expectation
can fail for a particular pair of architectures.

The second stage compares the resulting designs in closed loop. Write the trained coefficients
as \(\omega_i=\operatorname{Train}_i(\alpha_i,D_{\rm train},\zeta_i)\),
where \(D_{\rm train}\) is the training set and \(\zeta_i\) collects the
random choices. The result also depends on how long we train. During
search, we use a short training schedule for each feasible stack proposed
by Optuna and compare the resulting trajectories on the search circuit.
An architecture that learns quickly can have an advantage at this stage.
After selection, we retrain the chosen networks under the full schedule
and evaluate the resulting stack on separate circuits
(Section~\ref{sec:eval}). The next section develops the link between
perception and motion that motivates the initial allocation.

\section{How Prediction Errors Become Tracking Errors}\label{sec:propagation}

Suppose two perception stacks have nearly identical prediction errors on a set of recorded scans. Which one will keep the car closer to the centerline? The calculation in Section~\ref{sec:integrator} showed that the effect of a single error can grow even after the next reading is exact. Over a lap, the effects of successive errors may reinforce or cancel one another. For this reason the search evaluates how the car moves over a sequence of updates.

We first need a way to score a simulated trajectory. The controller aims to follow a path, so the natural comparison at each instant is between the car's position and the closest point on that path.

Let $\mathcal P\subset\mathbb R^2$ be the track centerline. For a point $p$ on the vehicle define
\[
 d_{\mathcal P}(p)=\inf_{r\in\mathcal P}\|p-r\|_2 .
\]
The infimum is the greatest lower bound on the distances to points of the path. For a closed race circuit, the closest point attains this bound. Where the closest point is unique and the path smooth, use the direction of travel to give the distance a positive sign on the left and a negative sign on the right. Write $e(t)$ for the resulting signed cross-track error, so $|e(t)|=d_{\mathcal P}(p(t))$. A car following the centerline slowly can have zero cross-track error and still be late for every scheduled waypoint. A progress requirement would need its own test.

We can relate this geometric error to the effect of perception in Section~\ref{sec:feedback}. Let $\bar p(t)$ be the position of a second car following the same control law with perfect measurements from the same initial state, and let $\bar e(t)$ be its cross-track error. For any $r\in\mathcal P$, the triangle inequality gives $\|p-r\|_2\le\|p-\bar p\|_2+\|\bar p-r\|_2$. Taking the infimum over $r$ and then repeating the argument with $p$ and $\bar p$ exchanged proves
\begin{equation}
 |d_{\mathcal P}(p)-d_{\mathcal P}(\bar p)|\le\|p-\bar p\|_2,\qquad
 |e(t)|\le|\bar e(t)|+\|p(t)-\bar p(t)\|_2 .
 \label{eq:path-distance}
\end{equation}
Both terms on the right are distances in meters. A Euclidean norm over the full vehicle state would mix heading, speed and steering angle into this distance. On a straight, two vehicles moving abreast one meter apart have signed cross-track errors that differ by one meter. Two vehicles far apart \emph{along} the same centerline can have equal cross-track errors, so the bound in~\eqref{eq:path-distance} can be loose.

A geometric safety condition asks that $|e(t)|\le d$ throughout an operating horizon. The value of $d$ must account for the vehicle footprint. On a straight of width $w$, a rectangular car centered at the measured point with length $l_b$, width $w_b$ and relative heading $\theta$ extends laterally on each side by
\[
             b(\theta)=\tfrac12(w_b|\cos\theta|+l_b|\sin\theta|).
\]
This follows by projecting the two half-edges on the road normal and adding their largest absolute contributions. A clearance of $m>0$ requires $|e|+b(\theta)+m\le w/2$. For a reference point at the rear axle the two ends may reach different lateral distances. Curved or varying boundaries call for the corresponding geometric check. A constant $d$ is appropriate only if it has been chosen conservatively for the poses and road sections under consideration.

\subsection{Average tracking error and peak deviation}

A single excursion can violate the clearance requirement. For ranking architectures, however, we would also like to distinguish two cars with the same worst excursion when one follows the centerline more closely over the rest of the lap. Suppose the simulator records $H\ge1$ values $e_0,\ldots,e_{H-1}$, equally spaced in time. The search objective for this run and its sampled peak are
\begin{equation}
 R=\left(\frac1H\sum_{j=0}^{H-1} e_j^2\right)^{1/2},
 \qquad D_\infty=\max_{0\le j<H}|e_j|.
 \label{eq:rmse}
\end{equation}
Squaring treats both sides of the track equally and gives larger deviations more weight. The square root returns the result to meters. A time average emphasizes stretches where the car spends more time. Equal-distance sampling would generally produce a different objective. For either sampling convention we can ask how large a peak is consistent with a given RMSE.

\begin{proposition}[Sharp bounds at the observation times]\label{prop:peak}
For any sequence of $H$ samples, $R\le D_\infty\le\sqrt H\,R$. For any $d>0$, the fraction of samples with $|e_j|\ge d$ is at most $\min\{1,R^2/d^2\}$.
\end{proposition}
\begin{proof}
The sum of squares contains its largest term and is at most $H$ times that term. Dividing these inequalities by $H$ and taking square roots proves the first claim. A constant absolute error attains the lower bound. A single nonzero sample attains the upper bound. If $m$ samples reach magnitude $d$ or more, then $md^2\le\sum_j e_j^2=HR^2$, which gives the fraction bound.\hfill$\square$
\end{proof}

A sufficient sampled test is $R\le d/\sqrt H$. For $H=100$ and $d=0.20$\,m it requires $R\le0.02$\,m. A run that stays at $0.08$\,m is within the envelope despite failing this sufficient test. A run with a single error of $0.30$\,m and 99 zeros has $R=0.03$\,m and violates the envelope. Searching by RMSE favors the second run. When a peak constraint is mandatory, one can first test that constraint and then rank the surviving runs by $R$. Assurance over untested initial states or disturbances requires more than this screening step.

Even a sampled peak can miss an excursion between samples. Suppose the first and last samples include the endpoints of the horizon, the maximum gap is $\Delta$, and the speed of the tracked point is bounded by $v_{\max}$. Every instant lies within $\Delta/2$ of some sample. From~\eqref{eq:path-distance} we obtain
\begin{equation}
 \sup_t |e(t)|\le D_\infty+v_{\max}\Delta/2.
 \label{eq:intersample}
\end{equation}
A bound on the normal component of velocity can tighten this estimate in a smooth track neighborhood. Without a final endpoint sample the last interval can require a full gap. These distinctions matter when a computational deadline changes how often the car is observed.

\subsection{A finite-horizon map from predictions to positions}\label{sec:lift}

We can compute $R$ from a completed simulation. To reason about the effect of improving just one estimator before running the simulation, we need to trace its errors through the controller. Consider~\eqref{eq:sampled} and let $r_j$ denote the difference between the states with imperfect and perfect measurements at sample $j$. Starting both trajectories from the same state and subtracting their updates gives $r_0=0$ and $r_{j+1}=Mr_j+G\delta_j$. Suppose a row $c^\top$ selects the lateral output so that $e_j-\bar e_j=c^\top r_j$. Iterating the recursion gives
\begin{equation}
 e_j-\bar e_j=\sum_{i=0}^{j-1}c^\top M^{j-1-i}G\delta_i .
 \label{eq:impulse}
\end{equation}
The term with $i=j-1$ is the effect of the most recent command. An earlier error first acts through $G$ and then undergoes one multiplication by $M$ for every intervening update. The effect of a unit error in just one component at one time is called its impulse response.

For clarity, stack the next $H$ outputs, indexed $1,\dots,H$, and the corresponding $H$ input errors, indexed $0,\dots,H-1$. Use bold letters for the stacked columns. For this window write $R=\|\mathbf e\|_2/\sqrt H$ and $\bar R=\|\bar{\mathbf e}\|_2/\sqrt H$. The first three block rows of the resulting matrix are
\begin{equation}
 \mathbf e=\bar{\mathbf e}+\mathcal T\boldsymbol\delta,\qquad
 \mathcal T=\begin{bmatrix}
   c^\top G & 0 & 0 & \cdots\\
   c^\top MG & c^\top G & 0 & \cdots\\
   c^\top M^2G & c^\top MG & c^\top G & \cdots\\
   \vdots&\vdots&\vdots&\ddots
 \end{bmatrix}\in\mathbb R^{H\times Hk}.
 \label{eq:lift}
\end{equation}
A zero above the block diagonal means a later observation cannot change an earlier position. Return to~\eqref{eq:integrator-numbers} with $c^\top=[1\ 0]$. The response to a new prediction error is $c^\top G=[-0.01\ -0.015]$. One step later the same error contributes through $c^\top MG=[-0.0269\ -0.04035]$. With exact velocity measurements and a first position overestimate of $0.10$\,m, the second position error in meters is
\[
  e_2-\bar e_2=-0.0269(0.10)-0.01\,\delta_{\mathrm{pos},1}.
\]
Repeating the overestimate gives $-3.69$\,mm. Underestimating the position by the same amount gives $-1.69$\,mm. Both sequences have prediction RMSE $0.10$\,m. The time ordering and signs of the errors explain why that single number cannot predict tracking performance.

Even when only the size of each estimator's errors is known, we can bound how much those errors change the tracking RMSE. This gives a physical interpretation to the idea of assigning different weights to the estimators. Group the columns of $\mathcal T$ by estimator to write $\mathcal T\boldsymbol\delta=\sum_i\mathcal T_i\boldsymbol\delta_i$, where $\boldsymbol\delta_i$ contains all $H$ errors of estimator $i$. Define its prediction RMSE on this run by $\rho_i^{\rm run}=\|\boldsymbol\delta_i\|_2/\sqrt H$. The induced norm $\|\mathcal T_i\|_2=\max_{\|u\|_2=1}\|\mathcal T_i u\|_2$ is the largest amplification of a unit-length error sequence. Applying the reverse triangle inequality to the two trajectories and the triangle inequality to the contributions of the estimators gives
\begin{equation}
 \big|R-\bar R\big|\le
  \frac{\|\mathbf e-\bar{\mathbf e}\|_2}{\sqrt H}
 \le \sum_i \|\mathcal T_i\|_2\,\rho_i^{\rm run}.
 \label{eq:weighted-bound}
\end{equation}
The weights $\|\mathcal T_i\|_2$ depend on the output, the actuator, the horizon and the sampling interval. Each has units of output per unit of the corresponding measurement. A large weight makes a reduction in prediction error especially valuable \emph{if} a larger network can deliver that reduction on the scans encountered during the run. A parameter count alone cannot establish this. The spectral score in Section~\ref{sec:spectral} uses a different matrix, so substituting that score for $\|\mathcal T_i\|_2$ would require a separate argument to preserve the bound.

When checking clearance, the largest deviation at a particular instant may matter more than the average over the run. If the error of each estimator is bounded at every sample, we can use~\eqref{eq:impulse} to calculate that peak directly. Suppose $|\delta_{i,j}|\le b_i$ at each step, and let $G_i$ be column $i$ of $G$. If every combination of values in these intervals is allowed, the largest possible absolute output at a given step $j$ is
\begin{equation}
 |\bar e_j|+\sum_{i=1}^{k} b_i\sum_{l=0}^{j-1}|c^\top M^lG_i|.
 \label{eq:component-bound}
\end{equation}
The triangle inequality gives an upper bound. It is attained by choosing the sign of every error to align its effect with the nominal output at that step, with either common sign allowed at zero. Different steps may have different maximizing sequences. Temporal or spatial dependencies can restrict the admissible signs and make the expression conservative. Geometrically each component adds a line segment to the set of possible states. A sum of such segments translated by a center is a zonotope~\cite{girard2005reachability,girard2006compute}. A bound on its diameter measures spread. Testing the translated set against the track boundary also accounts for where the center lies.

Thus a measured RMSE, an energy gain and a peak uncertainty bound each answer a different design question. We next derive the vehicle equations that determine the error channels in any of these calculations.

\section{How Perception Enters Pure Pursuit}\label{sec:vehicle}

Suppose that a car is exactly on the centerline of a straight road. Its
perception system reports that it is pointing slightly to the left. The
controller steers to the right. A second car in the same position knows its heading exactly,
but overestimates the width of the road. It infers that the centerline is
farther from the left wall than it really is, and also steers to the
right. How large a width error would produce the same steering command
as a heading error of \(0.01\) rad?

We can answer this question by following each estimate from the geometry
of the road to the steering command. A simple kinematic model then lets
us calculate how a steering error changes the vehicle's path and what
the spectral scores used in SP-NAS can tell us about this change.

Consider a straight segment of width \(w\). Choose the forward direction
along the centerline as the horizontal axis and take left to be positive.
Let \(P=(X,y)\) be the midpoint of the rear axle. In this model the signed
cross-track error of \(P\) is \(e=y\). Let \(\theta\) be the heading
measured counterclockwise from the road direction. If \(d_L\) is the
perpendicular distance from \(P\) to the left wall, then
\begin{equation}
  z=(d_L,w,\theta)^\top,\qquad d_L=w/2-y,\qquad
  \hat y=\hat w/2-\hat d_L .
  \label{eq:pp-measure}
\end{equation}
All distances refer to the same point on the vehicle. A range along an
oblique LiDAR ray would first have to be converted to the appropriate
perpendicular distance. We assume a locally constant width and estimates
of both distances at the same cross section.

\begin{figure}[htbp]
\centering
\begin{tikzpicture}[x=1cm,y=1cm,>=Stealth,font=\small,
  line cap=round,line join=round,text=inkblue,
  measure/.style={draw=inkblue!85,<->,thin},
  guide/.style={draw=inkblue!58,thin,densely dotted}]
  \pgfmathsetmacro{\ppRadius}{(49+1.44)/(2*(7*sin(14)+1.2*cos(14)))}
  \pgfmathsetmacro{\ppEnd}{90-14-2*atan(1.2/7)}
  \coordinate (P) at (0,1.2);
  \coordinate (G) at (7,0);
  \fill[inkblue!3] (-3.2,-2.78) rectangle (10.6,2.78);
  \foreach \yh in {-2.78,2.78}{
     \draw[inkblue,line width=1.05pt] (-3.2,\yh)--(10.6,\yh);
  }
  \node[anchor=south west,inner sep=3pt] at (-3.2,2.78) {Left wall};
  \node[anchor=north west,inner sep=3pt] at (-3.2,-2.78) {Right wall};
  \draw[inkblue!85,dashed,->] (-3.2,0) -- (10.5,0);
  \node[anchor=south east] at (10.5,0) {Centerline};
  \draw[measure] (-2.64,-2.78) -- (-2.64,2.78)
    node[pos=.65,left] {\(w\)};
  \draw[guide] (-1.94,1.2) -- (P) -- (0,-1.05);
  \draw[measure] (-1.55,1.2) -- (-1.55,2.78) node[midway,left]{\(d_L\)};
  \draw[measure] (-1.55,0) -- (-1.55,1.2) node[midway,left]{\(y\)};
  \draw[guide] (G)-- (7,-1.05);
  \draw[measure] (0,-.81) -- (7,-.81) node[midway,below]{\(r\)};
  \draw[inkblue!60,thin] (.17,0) -- (.17,.17) -- (0,.17);
  \draw[guide] (P) -- (5.15,1.2);
  \draw[inkblue,->,line width=.9pt] (P)--++(14:5.5)
    node[pos=.54,above,sloped]{Heading};
  \draw[inkblue,->] (4.78,1.2) arc[start angle=0,end angle=14,radius=4.78];
  \node at (5.18,1.78) {\(\theta\)};
  \draw[tealmark,line width=1.0pt] (P)--(G)
    node[pos=.48,below,text=tealmark]{\(\ell\)};
  \draw[warmmark,line width=1.25pt] (P)
    arc[start angle=104,end angle=\ppEnd,radius=\ppRadius];
  \draw[warmmark,thin] (5.60,.754) -- (6.30,2.08) -- (6.5,2.08);
  \node[anchor=west,text=warmmark] at (6.5,2.08) {Commanded arc};
  \fill[inkblue] (P) circle (2.3pt) node[above left]{\(P\)};
  \fill[inkblue] (G) circle (2.3pt) node[below right]{\(G\)};
\end{tikzpicture}
\caption{Pure pursuit in a top view of a straight road. The chord \(PG\)
has length \(\ell\) and forward projection \(r\). The circular arc is
tangent to the car's heading at \(P\). At the next update the controller
constructs a new arc from the new position.}
\label{fig:pp-geometry}
\end{figure}
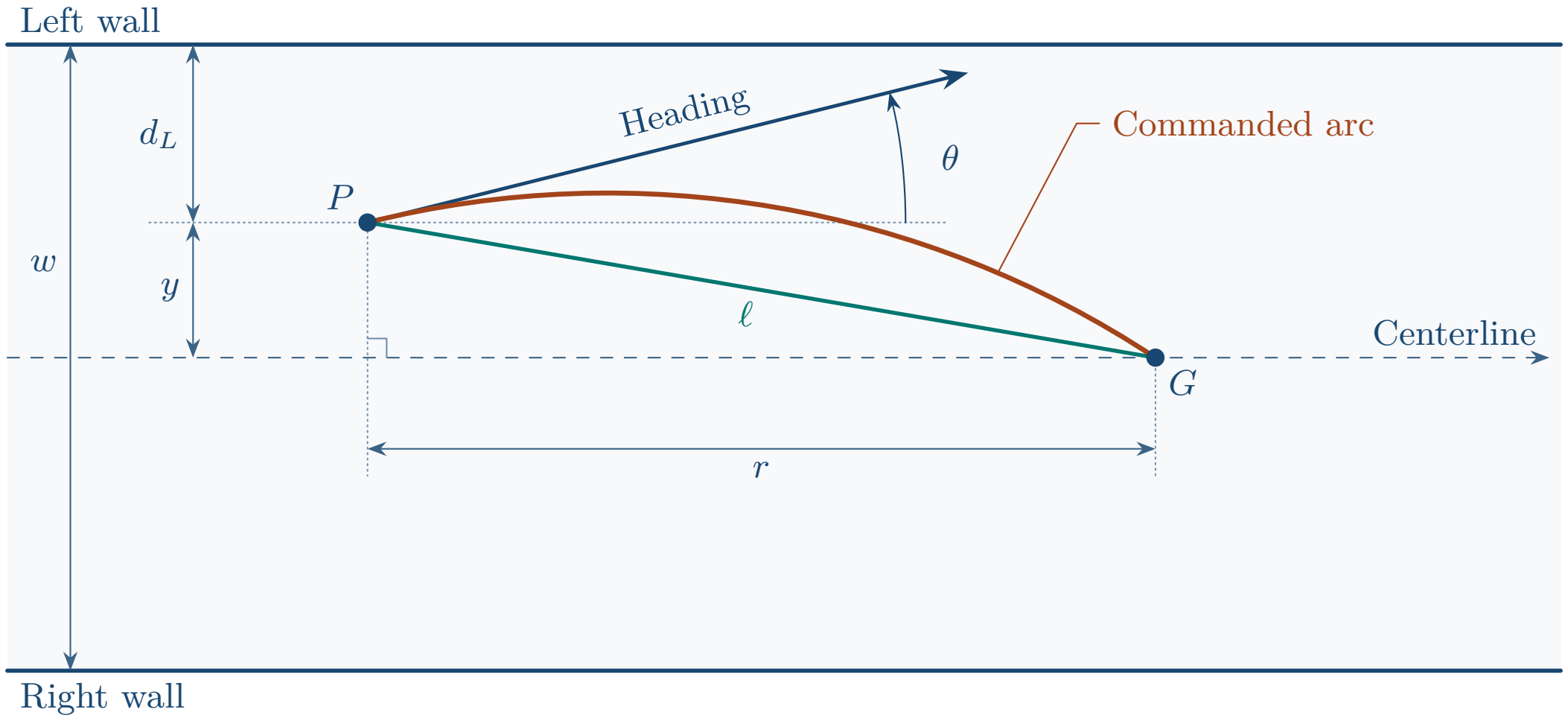

Pure pursuit~\cite{coulter1992implementation} selects a goal \(G\)
on the path at a prescribed straight-line distance \(\ell>0\) from
\(P\), called the \emph{lookahead distance}. In
Fig.~\ref{fig:pp-geometry} the vector from \(P\) to \(G\) is \((r,-y)\),
where \(r=r(y)=\sqrt{\ell^2-y^2}\). The positive square root chooses
the forward intersection. This construction requires \(|y|<\ell\)
and a goal ahead of the car. In the car's frame the forward and left
components of this vector are its projections onto the unit vectors
\((\cos\theta,\sin\theta)\) and \((-\sin\theta,\cos\theta)\). Thus
\[
  X_b=r\cos\theta-y\sin\theta,\qquad
  Y_b=-r\sin\theta-y\cos\theta .
\]
The arc through \(P\) tangent to the car's heading has its center on the
lateral axis. Write the center as \((0,R_c)\) in the car's frame,
using a signed radius \(R_c\) that is positive for a left turn. Since
\(G\) lies on this circle,
\[
  X_b^2+(Y_b-R_c)^2=R_c^2
  \quad\Longrightarrow\quad
  2R_cY_b=X_b^2+Y_b^2=\ell^2 .
\]
The commanded curvature is therefore \(\kappa_c=2Y_b/\ell^2\).
When \(Y_b=0\), the same expression gives straight motion.

To convert curvature into steering, replace each axle by a single
wheel and let \(L\) denote the \emph{wheelbase}. Suppose that the rear
wheel rolls forward at constant speed \(v>0\) and that neither wheel
slips sideways. In the car's frame the front wheel center, located
\(L\) ahead of \(P\), has velocity \((v,L\dot\theta)\) due to translation
and rotation. Its steering angle \(\delta_{\rm s}\) must align the wheel with
that velocity. Consequently
\[
   \tan\delta_{\rm s}=L\dot\theta/v,\qquad
   \delta_{\rm s}=\arctan(L\kappa_c),\qquad \dot\theta=v\kappa_c .
\]
The controller can choose \(\ell\) to change its response. The
mechanical dimension \(L\) determines the steering angle needed to
realize that response. It cancels from the ideal yaw rate if steering is
instantaneous and unsaturated.

\subsection{Linearizing the closed loop along a straight road}

To study small disturbances, it helps to choose coordinates in which
perfect tracking at the nominal speed is an equilibrium.
Write \(a=X-X_{\rm ref}(0)-vt\) for the longitudinal deviation from a
reference point moving along the centerline at speed \(v\). The rear
wheel's velocity in road coordinates is \((v\cos\theta,v\sin\theta)\).
The controller constructs its arc with \(\hat y,\hat\theta\), while
the direction of the physical velocity depends on \(\theta\). With
\(x=(a,y,\theta)^\top\) and \(K=2v/\ell^2\), the equations become
\begin{equation}
 \begin{aligned}
  \dot a &= v(\cos\theta-1),\\
  \dot y &= v\sin\theta,\\
  \dot\theta &= -K\,H(\hat y,\hat\theta),\qquad
  H(y,\theta)=y\cos\theta+r(y)\sin\theta .
 \end{aligned}
 \label{eq:pp-ode}
\end{equation}
We consider the smooth branch of the controller with \(|\hat y|<\ell\)
and a forward goal. A positive \(y\) with \(\theta=0\) commands a
right turn, as does a small positive \(\theta\) with \(y=0\). These
sign checks help detect a reversed wall-distance convention.

With exact estimates, \(r'(y)=-y/r(y)\) gives
\[
 H_y=\cos\theta-\frac{y}{r(y)}\sin\theta,\qquad
 H_\theta=r(y)\cos\theta-y\sin\theta .
\]
The state Jacobian and its value at \(a=y=\theta=0\) are
\begin{equation}
 D_xF(x,0)=
 \begin{bmatrix}
 0&0&-v\sin\theta\\
 0&0&v\cos\theta\\
 0&-KH_y&-KH_\theta
 \end{bmatrix},
 \qquad
 A_{\rm pp}=
 \begin{bmatrix}
  0&0&0\\
  0&0&v\\
  0&-2v/\ell^2&-2v/\ell
 \end{bmatrix}.
 \label{eq:pp-jac}
\end{equation}
A small heading error changes the lateral velocity to first order.
It changes the longitudinal velocity only to second order, because
\(\cos\theta-1=-\theta^2/2+O(\theta^4)\). Translations along the road
leave the steering unchanged, so the first column vanishes. The
remaining two states obey
\[
  \ddot y+2(v/\ell)\dot y+2(v/\ell)^2y=0
\]
to first order. Substitution of \(y=\exp(\lambda t)\) gives the two
roots \((-1\pm\mathrm{i})v/\ell\). Small lateral and heading deviations
decay in this linear model, even though the longitudinal displacement
has a neutral mode.

The choice of coordinates matters when using a matrix to rank the
perception tasks. At \(v=2\,\mathrm{m/s}\) and \(\ell=2\,\mathrm{m}\),
the matrix \(A_0\) used to compute the SP-NAS scores in
Section~\ref{sec:spectral} agrees with \(A_{\rm pp}\) in every entry
except \((1,3)\). There \(A_0\) has \(-2\), whereas
\(\partial\dot a/\partial\theta=-v\sin\theta\) vanishes at zero heading.

One can see the effect of this difference by expressing the same linear
motion in a second set of coordinates. As an illustration, choose
\(\xi=(a-y,y,\theta)^\top=P_{\rm s}x\). At the nominal point,
\[
 P_{\rm s}=\begin{bmatrix}1&-1&0\\0&1&0\\0&0&1\end{bmatrix},
 \qquad P_{\rm s} A_{\rm pp} P_{\rm s}^{-1}
   =\begin{bmatrix}0&0&-2\\0&0&2\\0&-1&-2\end{bmatrix}=A_0 .
\]
The first coordinate now combines two displacements. Its rate
\(\dot a-\dot y=v(\cos\theta-1-\sin\theta)\) has derivative \(-v\)
at zero heading. This identity gives a possible interpretation of
the numerical scoring matrix at this point. We use the physical
coordinates \((a,y,\theta)\) in the tracking calculations below.
Both descriptions give the same \(y\) and \(\theta\), but \(P_{\rm s}\)
changes Euclidean lengths and hence can change the singular values.

\subsection{How measurement errors enter the steering command}

The vehicle can receive an incorrect steering command even on a
perfectly straight road. To trace that command back to the networks,
let \(\varepsilon_L,\varepsilon_w,\varepsilon_\theta\) be the estimate
minus the true value for left-wall distance, width and heading,
respectively. For errors independent of the state,
\begin{equation}
  \hat y=y+\eta,\qquad \eta=\varepsilon_w/2-\varepsilon_L,\qquad
  \hat\theta=\theta+\varepsilon_\theta .
  \label{eq:pp-eta}
\end{equation}
At the origin the gradient of \(H\) is \((1,\ell)\). With
\(e_3=(0,0,1)^\top\), the derivatives \(d_i=\partial_{\varepsilon_i}F\)
at zero state and zero error follow directly from the chain rule,
\begin{equation}
  d_L^{\rm err}=K e_3,\qquad
  d_w^{\rm err}=-\tfrac12 K e_3,\qquad
  d_\theta^{\rm err}=-K\ell e_3 .
  \label{eq:pp-add}
\end{equation}
The superscript distinguishes a derivative from a distance. For
example, increasing the estimated width by two centimeters shifts the
estimated lateral position by one centimeter. Increasing the estimated
left-wall distance by one centimeter at the same time cancels this
change exactly. This dependence on paired errors is invisible in a
table of separate prediction errors.

The Jacobian perturbations \(B_i=\partial_{\varepsilon_i}D_xF\)
tell a different part of the story. Differentiating \(H_y,H_\theta\)
once more gives
\[
  H_{yy}=r''(y)\sin\theta,\quad
  H_{y\theta}=-\sin\theta+r'(y)\cos\theta,\quad
  H_{\theta\theta}=-H(y,\theta).
\]
All three vanish at the origin. The first two rows of
\eqref{eq:pp-ode} are independent of the estimates, so
\(B_L=B_w=B_\theta=0\) for these additive errors at this operating
point. A constant bias can therefore steer a centered vehicle away
from the reference even when the Jacobian has no first-order change.

The spectral calculation measures a change in the coefficients of the
linearized dynamics. To see how a measurement error could produce such
a change, suppose that each estimate has a small gain error, so
\(\hat y=(1+g_y)y\) and \(\hat\theta=(1+g_\theta)\theta\).
The errors vanish on the reference, so the corresponding forcing
vectors are zero. If \(E_{ij}\) denotes a matrix with one in entry
\((i,j)\) and zeros elsewhere, the Jacobian derivatives are now
\[
  B_{g_y}=-K E_{32},\qquad B_{g_\theta}=-K\ell E_{33}.
\]
Even the point at which a gain is applied matters. A fractional error
\(g_L\) in the raw distance, \(\hat d_L=(1+g_L)d_L\), gives
\(\hat y=y+g_L(y-w/2)\) when width is exact. Its derivatives are
\(d_{g_L}=Kw e_3/2\) and \(B_{g_L}=-K E_{32}\). This one error
produces both a constant steering bias and a change in gain. Such
examples explain why a chosen entry of a Jacobian needs an error
model before it can be interpreted in centimeters or radians.

We can now follow an additive measurement error all the way to the
quantity used to evaluate a candidate in simulation. Combining the
three contributions in~\eqref{eq:pp-add} gives the effective displacement
\(q=\varepsilon_w/2-\varepsilon_L+\ell\varepsilon_\theta\).
In the linearized loop \(\dot y=v\theta\) and
\(\dot\theta=-K(y+\ell\theta+q)\). Eliminating \(\theta\) gives,
with \(\beta=v/\ell\),
\begin{equation}
  \ddot y+2\beta\dot y+2\beta^2 y=-2\beta^2 q(t).
  \label{eq:pp-forced}
\end{equation}
The units of \(q\) are length. A rotation through a small angle
\(\varepsilon_\theta\) shifts the apparent lateral position of a target
at distance \(\ell\) by approximately \(\ell\varepsilon_\theta\) in magnitude. We can now answer
the initial question. At \(\ell=2\,\mathrm m\), a \(0.01\)-rad heading
bias and a \(0.04\,\mathrm m\) width overestimate each give
\(q=0.02\,\mathrm m\) when acting alone. Their first-order steering
commands agree. The exact width error giving the same initial command
is \(2\ell\sin(0.01)\), obtained by evaluating \(H\) at the centerline.

For a constant \(q=q_0\) switched on at \(t=0\), take
\(y(0)=\dot y(0)=0\). Since \(y+q_0\) satisfies the unforced equation,
the two roots found above and the initial conditions yield
\begin{equation}
  y(t)=-q_0\left[1-e^{-\beta t}
    \bigl(\cos(\beta t)+\sin(\beta t)\bigr)\right].
  \label{eq:pp-step}
\end{equation}
The steady displacement is \(-q_0\), with the first extremum at
\(t=\pi/\beta\) for \(q_0\ne0\). Its magnitude is
\(|q_0|(1+e^{-\pi})\). A direct check on the nonlinear model is
possible. At steady straight motion \(\theta=0\), so
\(H(y+\eta,\varepsilon_\theta)=0\). On the branch near the origin,
\(y+\eta=-\ell\sin\varepsilon_\theta\), which agrees with the linear
answer to first order.

What if the error changes sign rapidly? For \(q(t)=q_0\cos(\omega t)\),
insert the real part of \(Y\exp(\mathrm{i}\omega t)\) in
\eqref{eq:pp-forced}. After the transient decays, the ratio of output
amplitude to input amplitude is
\[
  \frac{|Y|}{|q_0|}
   =\frac{2\beta^2}
    {\sqrt{(2\beta^2-\omega^2)^2+4\beta^2\omega^2}}
   =\frac{2\beta^2}{\sqrt{4\beta^4+\omega^4}} .
\]
Two sinusoids of the same amplitude have the same root mean square
over whole periods. One varying slowly relative to \(\beta\) passes
almost unchanged in amplitude. At \(\omega=4\beta\) the output
amplitude is only \(1/\sqrt{65}\) of the input. The time pattern of
the prediction errors thus influences the search objective even in a
linear loop.

\subsection{What changes in a bend?}

A circular centerline supplies a second operating point for which the
derivatives can be checked by hand. Let \(s_c\) denote arc length,
\(p(s_c)\) the centerline, \(T\) its unit tangent, \(N\) its left
normal and \(\kappa\) its constant signed curvature. The tangent turns
by \(\kappa\,ds_c\) as we move a distance \(ds_c\), giving
\(T'=\kappa N\) and \(N'=-\kappa T\). Expressing the rear axle as
\(P=p(s_c)+yN(s_c)\) and differentiating gives
\(\dot P=(1-\kappa y)\dot s_c T+\dot y N\). Projecting the velocity
onto these directions and measuring heading relative to the turning
tangent yields
\begin{equation}
  \dot s_c=\frac{v\cos\theta}{1-\kappa y},\qquad
  \dot y=v\sin\theta,\qquad
  \dot\theta=v\kappa_c-\kappa\dot s_c .
  \label{eq:pp-bend}
\end{equation}
Assume \(1-\kappa y>0\), \(|\kappa|\ell<2\) and errors small enough
to preserve a unique local projection and the forward choice of goal.

Let \((u,b)\) denote the displacement from \(P\) to \(G\) in the
\((T,N)\) frame. The chord condition gives \(u^2+b^2=\ell^2\).
Relative to the projection \(p(s_c)\), the goal has coordinates
\((u,b+y)\). For \(\kappa\ne0\) it lies on the circle centered at
\((0,1/\kappa)\) with radius \(1/|\kappa|\). Expanding this second
circle equation gives \(\kappa[u^2+(b+y)^2]=2(b+y)\).
Elimination of \(u^2\) yields
\[
 b(y)=\frac{\kappa(\ell^2+y^2)-2y}{2(1-\kappa y)},\qquad
 u(y)=\sqrt{\ell^2-b(y)^2}.
\]
For \(\kappa=0\) these expressions recover \((-y,r(y))\) for
\((b,u)\). With known road curvature, the controller commands
\[
  \kappa_c=\frac{2}{\ell^2}
  \left[b(\hat y)\cos\hat\theta-u(\hat y)\sin\hat\theta\right].
\]
When centered and aligned, \(b(0)=\kappa\ell^2/2\), so the commanded
curvature equals the road curvature. The two terms in \(\dot\theta\)
then cancel, as required.

Since \(b'(0)=-1+\kappa^2\ell^2/2\), the coefficients of the
additive lateral error \(\eta\) and heading error
\(\varepsilon_\theta\) in \(\dot\theta\) are now
\[
   Kb'(0)=-2v/\ell^2+v\kappa^2,\qquad
   -Ku(0)=-\frac{2v}{\ell}\sqrt{1-(\kappa\ell/2)^2}.
\]
For a change in \emph{true} \(y\), the term \(-\kappa\dot s_c\) in
\eqref{eq:pp-bend} contributes another \(-v\kappa^2\) to the derivative,
restoring the coefficient \(-2v/\ell^2\). This cancellation occurs
only for a physical displacement. The example gives a concrete reason
to specify which variable is perturbed and to evaluate perception
errors at several curvatures when designing a controller for an entire
circuit.

\section{Spectral Sensitivity and the Allocation Score}
\label{sec:spectral}

Suppose we can afford to improve one estimator. How much would its
improvement change the feedback loop? A direct experiment would inject
errors, drive the car, and measure its departure from the centerline.
An inexpensive calculation available before training asks a narrower
question. If an error changes a coefficient of the feedback law, how
does that change the way the linearized dynamics map state deviations
to their time derivatives? SP-NAS uses this calculation to rank the
estimation tasks before choosing network sizes. We first explain how
singular values measure the effect of a matrix on a displacement. We
then derive how those values change when we perturb the matrix and
apply the result to the steering law.

Write $\zeta$ for a small state displacement in chosen coordinates. In the
homogeneous linearized system $\dot{\zeta}=A\zeta$, two displacements with the
same length can give very different values of $\|\dot{\zeta}\|_2$. To find
the direction that gives the largest one, consider
\[
  \max_{\|\zeta\|_2=1}\|A\zeta\|_2^2
    =\max_{\zeta^\top \zeta=1}\zeta^\top A^\top A \zeta.
\]
Here $A$ is a real $n\times n$ matrix and $\|\zeta\|_2=(\zeta^\top \zeta )^{1/2}$.
The maximum exists because the unit sphere is compact. At a maximizer
$v_1$, the derivative along any direction orthogonal to $v_1$ vanishes.
Consequently $A^\top A v_1=\lambda_1 v_1$, where multiplication on the
left by $v_1^\top$ gives $\lambda_1=\|Av_1\|_2^2$. Symmetry ensures
that the orthogonal complement of $v_1$ is invariant under $A^\top A$.
Repeating the maximization there yields an orthonormal basis
$v_1,\ldots,v_n$ with $\lambda_1\ge\cdots\ge\lambda_n\ge0$.

The \emph{singular values} are $\sigma_j=\sqrt{\lambda_j}$. For each
positive one, put $u_j=Av_j/\sigma_j$. These vectors are orthonormal
since $(Av_j)^\top Av_l=\lambda_l v_j^\top v_l$. They span the range
of $A$. Complete them to an orthonormal basis with vectors in its
orthogonal complement, the nullspace of $A^\top$. Collecting the two
bases as columns of $U$ and $V$ gives the singular value decomposition
(SVD)
\begin{equation}
  A=U\,\operatorname{diag}(\sigma_1,\ldots,\sigma_n)V^\top,
  \qquad Av_j=\sigma_j u_j,\quad A^\top u_j=\sigma_j v_j.
  \label{eq:sp-svd}
\end{equation}
For $\zeta=\sum_j a_jv_j$ the squared length of $A\zeta$ is
$\sum_j\sigma_j^2a_j^2$. Geometrically, the unit ball maps to an
ellipsoid whose principal axes point along the $u_j$ and whose
semiaxes have lengths $\sigma_j$. A zero length indicates a direction
lost by the map. The largest stretch, the induced matrix norm
$\|A\|_2$, equals $\sigma_1$.

In continuous time this stretch concerns the \emph{velocity} of a
displaced state. Growth of the displacement itself obeys
\begin{equation}
  \frac{1}{2}\frac{\mathrm d}{\mathrm dt}\|\zeta\|_2^2
     =\zeta^\top A \zeta 
     =\zeta^\top\frac{A+A^\top}{2}\zeta.
  \label{eq:sp-growth}
\end{equation}
The scalar systems $\dot{\zeta}=-4\zeta$ and $\dot{\zeta}=4\zeta$ have the same singular
value, $4$, yet their solutions decay and grow, respectively. Over a
time interval of length $t$, the largest ratio of final to initial
displacement lengths is $\|e^{At}\|_2$. This distinction will matter when
we interpret a change in $\sigma_1(A)$ as a reason to devote more
parameters to a network.

\subsection{From an error direction to a derivative}
\label{sec:sp-direction}

Vary just one error parameter $\varepsilon_i$, write its value as $h$,
and abbreviate $B_i$ to $B$. At a fixed operating point assume
\[
  A(h)=A+hB+O(h^2).
\]
The remainder has norm bounded by a constant times $h^2$ for sufficiently
small $|h|$. This holds, for example, if the matrix is twice continuously
differentiable in $h$. We seek the right-hand rates
\begin{equation}
  \gamma_j(A,B)=\lim_{h\downarrow0}
    \frac{\sigma_j(A(h))-\sigma_j(A)}{h},
  \qquad \sigma_1(A(h))\ge\cdots\ge\sigma_n(A(h)).
  \label{eq:sp-rate}
\end{equation}
Ordering matters when values coincide. We derive the three
singular-value perturbation formulas~\cite{soderstrom1999perturbation}
using one symmetric matrix. The argument also explains why a perturbation
in a nullspace calls for special care.

\paragraph{A simple positive singular value.}
For an isolated positive value $\sigma$, let $u,v$ be its paired unit
vectors. Imagine following them as $h$ varies, and denote differentiation
at zero by a prime. Differentiating $A(h)v(h)=\sigma(h)u(h)$ and
multiplying by $u^\top$ gives
\[
  u^\top Bv+\sigma v^\top v'=\sigma'+\sigma u^\top u'.
\]
Both inner products with the derivatives vanish by unit normalization.
Thus the candidate rate is
\begin{equation}
  \gamma=u^\top Bv .
  \label{eq:sp-simple}
\end{equation}
Only the part of $Bv$ parallel to $u$ contributes at first order.
Changing the signs of $u$ and $v$ together leaves the rate unchanged.
When several singular values coincide there are many possible pairs of
vectors, and substituting an arbitrary pair can give a wrong answer.
The following argument proves \eqref{eq:sp-simple} without assuming
differentiable vectors and resolves the ambiguity for repeated values.

To deal with all these cases at once, we can embed the matrix and its
transpose in a larger symmetric matrix. For any real square matrix $M$,
define its symmetric dilation
\[
  \mathcal H(M)=
  \begin{bmatrix}0&M\\ M^\top&0\end{bmatrix}.
\]
By \eqref{eq:sp-svd} the vectors $(u_j^\top,\pm v_j^\top)^\top/\sqrt{2}$
are eigenvectors of $\mathcal H(A)$ with eigenvalues $\pm\sigma_j$.
The dilation keeps the singular values to the first power. This
is useful at zero, where squaring a singular value proportional to
$|h|$ would hide it from a first-derivative calculation.

To see how a symmetric matrix $H+hK+O(h^2)$ behaves at an eigenvalue
$\lambda$ of multiplicity $m$, choose orthonormal columns $Q$ spanning
its eigenspace. Complete them by eigenvectors in a matrix $P$. In this
basis the perturbed matrix is
\begin{equation}
 \begin{bmatrix}\lambda I_m&0\\0&\Lambda\end{bmatrix}
 +h\begin{bmatrix}G&J\\J^\top&N\end{bmatrix}
 +O(h^2),\qquad G=Q^\top KQ,\quad J=Q^\top KP,
 \label{eq:sp-cluster}
\end{equation}
where $\Lambda$ is diagonal and excludes $\lambda$. The rates of the
$m$ eigenvalues are precisely the eigenvalues of the smaller matrix
$G$. The reason is that coupling to the other eigenspaces can be
eliminated to first order by a small rotation.

For details, let $X=J(\Lambda-\lambda I)^{-1}$ and
$W=\bigl[\begin{smallmatrix}0&X\\-X^\top&0\end{smallmatrix}\bigr]$.
The matrix $R_h=e^{hW}$ is orthogonal because $W^\top=-W$. Multiplying
\eqref{eq:sp-cluster} on the left by $R_h^\top$ and on the right by $R_h$,
using $R_h=I+hW+O(h^2)$, changes the upper off-diagonal coefficient to
$J+\lambda X-X\Lambda=0$. The diagonal blocks remain
$\lambda I_m+hG$ and $\Lambda+hN$ up to $O(h^2)$. If $m$ is the full
dimension the first block already suffices.

Why can we discard a matrix remainder of size $O(h^2)$ when computing
rates? For a real symmetric matrix $M$ its $j$th largest eigenvalue is
\[
 \lambda_j(M)=
 \max_{\dim\mathcal V=j}\ 
 \min_{\substack{q\in\mathcal V\\ \|q\|_2=1}}q^\top Mq .
\]
Indeed, the span of the first $j$ eigenvectors attains this value and
every $j$-dimensional subspace contains a unit vector orthogonal to the
first $j-1$ eigenvectors. Adding a symmetric remainder $E$ changes
each quadratic form by at most $\|E\|_2$, hence each ordered eigenvalue
by at most that amount. Since the other block stays separated from
$\lambda$ for small $h$, the claimed rates follow, including their
multiplicities.

\paragraph{A repeated positive singular value.}
Take $H=\mathcal H(A)$ and $K=\mathcal H(B)$. For $m$ copies of
$\sigma>0$, gather paired singular vectors in $U_\sigma,V_\sigma$.
Substitution of $Q=\bigl[\begin{smallmatrix}U_\sigma\\V_\sigma
\end{smallmatrix}\bigr]/\sqrt{2}$ into \eqref{eq:sp-cluster} gives
\begin{equation}
 G_\sigma=\tfrac12
 \bigl(U_\sigma^\top B V_\sigma+ V_\sigma^\top B^\top U_\sigma\bigr).
 \label{eq:sp-repeated}
\end{equation}
For $h>0$ the ordered values in this group are
$\sigma+h\lambda_j(G_\sigma)+O(h^2)$, $1\le j\le m$.
Under a common orthogonal change of basis $R$ in the two subspaces,
$G_\sigma$ becomes $R^\top G_\sigma R$, leaving the rates unchanged.
For $m=1$ we recover \eqref{eq:sp-simple}. For negative $h$ the order
of the linear terms reverses.

\paragraph{A zero singular value.}
Let $U_0$ and $V_0$ have orthonormal columns spanning the nullspaces
of $A^\top$ and $A$, respectively. For a square $A$ with nullity $r$,
the zero eigenspace of $\mathcal H(A)$ has dimension $2r$. Taking
$Q=\operatorname{diag}(U_0,V_0)$ gives $G_0=\mathcal H(U_0^\top B V_0)$.
Its eigenvalues occur in opposite pairs. The $r$ singular values
emerging from zero are therefore
\begin{equation}
 \sigma_{n-r+j}(A(h))=
    |h|\,\sigma_j(U_0^\top B V_0)+O(h^2),\qquad 1\le j\le r .
 \label{eq:sp-zero}
\end{equation}
A vanishing projection implies zero \emph{first-order} motion. For
example, $\bigl[\begin{smallmatrix}1&h\\h&0\end{smallmatrix}\bigr]$
has a zero projected perturbation, but its smaller singular value is
$(\sqrt{1+4h^2}-1)/2=h^2+O(h^4)$. A stronger condition, $BV_0=0$
with an exactly affine perturbation $A+hB$, preserves every vector of
the original right nullspace for all $h$.

\begin{figure}[htbp]
\centering
\begin{tikzpicture}[x=3.9cm,y=1.03cm,font=\small]
 \draw[gray!45,thin] (-1,1)--(1,1) (-1,2)--(1,2) (-1,3)--(1,3);
 \draw[gray!55,dashed] (0,0)--(0,3.15);
 \draw[->] (-1.04,0)--(1.14,0) node[right] {$h$};
 \draw[->] (-1,-.05)--(-1,3.35) node[above] {Singular value};
 \foreach \x in {-1,0,1} {
   \draw (\x,0)--(\x,-.07) node[below] {$\x$};
 }
 \foreach \y in {1,2,3} {
   \draw (-1,\y)--(-1.02,\y) node[left] {$\y$};
 }
 \draw[very thick,inkblue] (-1,3)--(0,2)--(1,3) node[right] {$2+|h|$};
 \draw[very thick,dashed,warmmark] (-1,1)--(0,2)--(1,1) node[right] {$2-|h|$};
 \draw[very thick,tealmark] (-1,.5)--(0,0)--(1,.5) node[right] {$|h|/2$};
 \fill (0,2) circle (1.4pt) (0,0) circle (1.4pt);
\end{tikzpicture}
\caption{Two mechanisms produce a corner at $h=0$. The eigenvalues $2+h$
and $2-h$ exchange order as $h$ changes sign. The lower branch takes the absolute
value of an eigenvalue passing through zero.}
\label{fig:sp-branches}
\end{figure}
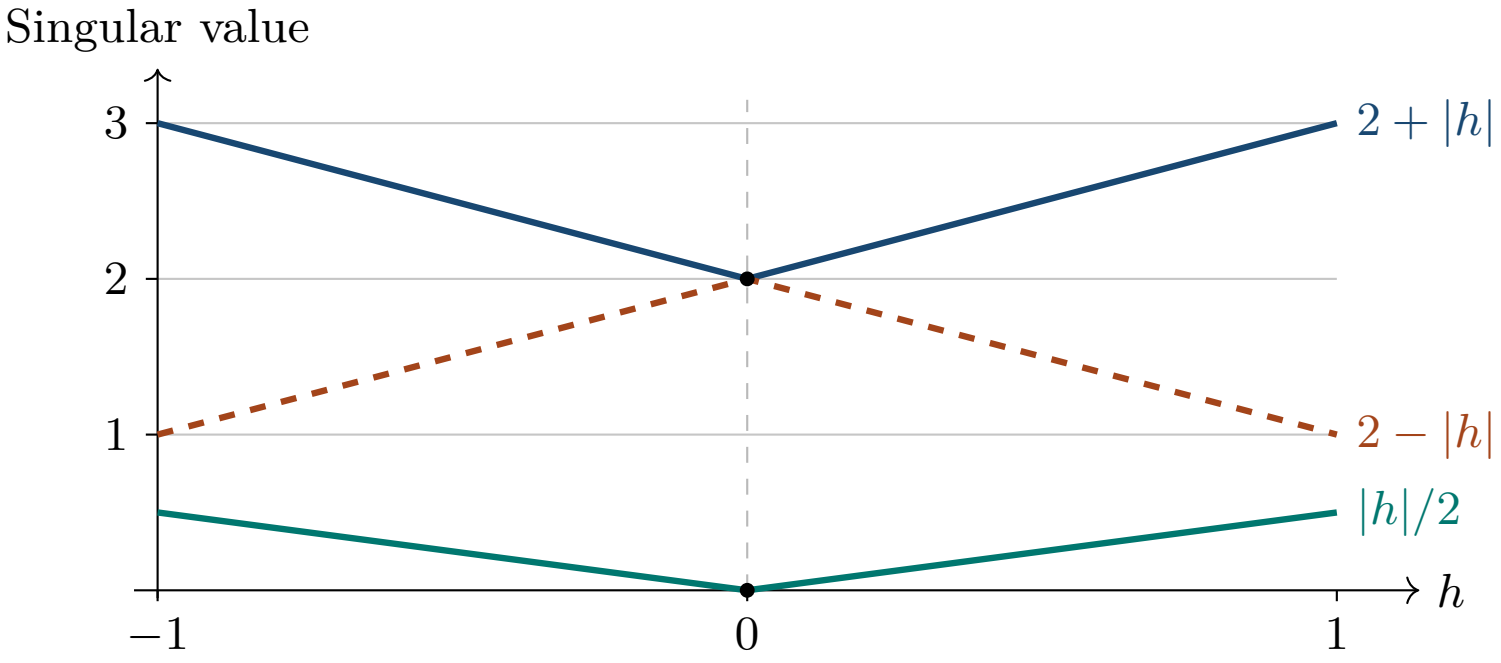

The steering model has a zero singular value, and in other models
several directions may also have the same positive stretch. A small
example illustrates both effects in a single calculation. Consider
\[
 M(h)=\begin{bmatrix}2&h&0\\ h&2&0\\0&0&h/2\end{bmatrix}.
\]
At $h=0$ the first two coordinate vectors are valid left and right
singular vectors for the repeated value $2$. Using the two diagonal
entries of the perturbation would predict two zero slopes. Instead
\eqref{eq:sp-repeated} gives
$G_2=\bigl[\begin{smallmatrix}0&1\\1&0\end{smallmatrix}\bigr]$,
whose eigenvectors point along the sum and difference of the two
coordinate directions, with eigenvalues $1$ and $-1$. The remaining
nullspaces are both spanned by the third coordinate vector. Its
projected perturbation equals $1/2$. Indeed, for $|h|\le1$ the ordered
singular values are exactly $2+|h|$, $2-|h|$, and $|h|/2$
(Fig.~\ref{fig:sp-branches}). The largest value has different left
and right derivatives even though every entry of $M(h)$ is affine.

\subsection{Computing the SP-NAS scores for the vehicle}
\label{sec:sp-weights}

The derivative calculation ends with the rates
$\gamma_{i,j}=\gamma_j(A,B_i)$. Turning these numbers into one weight
per estimator is a design decision. The rule used in the case study is
\begin{equation}
  S_i=1+\max_{1\le j\le n}\bigl(\sigma_j(A)+\gamma_{i,j}\bigr).
  \label{eq:score}
\end{equation}
This rule extrapolates each right-hand tangent to $h=1$ and adds a common
offset of one. The offset comes from the $h^2$ term included in the
scoring rule at unit perturbation. An $O(h^2)$ remainder in an expansion
alone specifies neither this coefficient nor its sign. Also,
$\gamma_{i,j}$ is signed. A large negative slope can \emph{reduce}
the score. Even a zero perturbation matrix would receive weight
$1+\sigma_1(A)$.

To apply this rule, we must specify how each estimation task enters
the calculation. For the straight-road operating point of
Section~\ref{sec:vehicle}, the SP-NAS score uses the matrix and
perturbation directions
\begin{equation}
 A_0=\begin{bmatrix}0&0&-2\\0&0&2\\0&-1&-2\end{bmatrix},
 \qquad B_y=E_{32},\qquad B_\theta=-E_{33},
 \label{eq:sp-proxy}
\end{equation}
where $E_{ij}$ contains a single one at $(i,j)$ and zeros elsewhere.
The coordinate example following~\eqref{eq:pp-jac} relates $A_0$ to
the physical Jacobian $A_{\rm pp}$. The last row of $A_0$ represents
changes in heading rate. A positive step in $B_y$ weakens the coefficient
of lateral deviation, while the same step in $B_\theta$ increases the
magnitude of the coefficient of heading deviation. Both left-wall distance and track width
inform the lateral position, so we assign them the same direction
$B_y$. These two directions are heuristic choices. A unit step in
$h$ changes one coefficient by one in the chosen coordinates. An
additive measurement bias in meters or radians enters through the
forcing terms in~\eqref{eq:pp-add}.

At $h=0$, the vectors $V_0=(1,0,0)^\top$ and
$U_0=(1,1,0)^\top/\sqrt{2}$ span the right and left nullspaces,
respectively. Both $B_i$ annihilate $V_0$, so the third singular value
stays zero. The remaining two can be computed without a numerical SVD. Replace the last row by $(0,-p,-q)$,
so $(p,q)=(1-h,2)$ for the lateral channel and $(1,2+h)$ for heading.
The Gram matrix of the last two columns and its characteristic equation
are
\[
  \begin{bmatrix}p^2&pq\\pq&8+q^2\end{bmatrix},
  \qquad \lambda^2-T\lambda+D=0,\quad
  T=8+p^2+q^2,\quad D=8p^2 .
\]
At $h=0$ the trace is $13$ and the determinant is $8$. Hence
\[
 \sigma_{1,2}=\sqrt{\frac{13\pm\sqrt{137}}{2}}
        \simeq 3.51459,\ 0.80477 .
\]
Differentiating the characteristic equation and using
$\lambda_j=\sigma_j^2$ gives a second expression for
the rates in \eqref{eq:sp-simple},
\begin{equation}
  \gamma_{i,j}=\frac{T'\lambda_j-D'}
                   {2\sigma_j(2\lambda_j-T)},\qquad j=1,2 .
  \label{eq:sp-check}
\end{equation}
The pair $(T',D')$ equals $(-2,-16)$ for $B_y$ and $(4,0)$ for
$B_\theta$. Table~\ref{tab:sp-slopes} gives the results. To see where
the different signs come from, choose the top right singular vector
proportional to $(0,2,\lambda_1-1)^\top$ by solving the first row of
the Gram eigenvalue equation. On normalizing, we find
$v_1\simeq(0,0.17350,0.98483)^\top$ and the third component of
$u_1=A_0v_1/\sigma_1$ is about $-0.60979$. Thus
\[
 u_1^\top B_yv_1\simeq(-0.60979)(0.17350),\qquad
 u_1^\top B_\theta v_1\simeq-(-0.60979)(0.98483).
\]
The first branch determines both maxima, giving a heading-to-lateral
weight ratio of $5.11513/4.40879\simeq1.160$. Rounded to two decimal
places, the scores are $4.41$ for left-wall distance and track width
and $5.12$ for heading. This ranking gives heading priority in sizing.
The ratio itself says little about how many additional parameters a
heading network can use effectively.

\begin{table}[htbp]
\centering
\caption{From perturbation rates to allocation weights. The projected
nullspace terms vanish in both rows.}
\label{tab:sp-slopes}
\small
\setlength{\tabcolsep}{7pt}
\renewcommand{\arraystretch}{1.12}
\begin{tabular}{@{}lrrrr@{}}
\toprule
Direction & $\gamma_{i,1}$ & $\gamma_{i,2}$ &
 $\sigma_1+\gamma_{i,1}$ & $S_i$ \\
\midrule
$B_y$ (wall or width) & $-0.10580$ & $-0.78054$ & $3.40879$ & $4.40879$ \\
$B_\theta$ (heading)  & $ 0.60054$ & $-0.13751$ & $4.11513$ & $5.11513$ \\
\bottomrule
\end{tabular}
\end{table}

The derivative describes an infinitesimal step, whereas
\eqref{eq:score} uses a full unit step. We can judge the accuracy
of this extrapolation because the same quadratic gives the exact
largest singular value at any $h$,
\[
  \sigma_1(A_0+hB_i)=\sqrt{\frac{T+\sqrt{T^2-4D}}{2}} .
\]
Table~\ref{tab:sp-steps} compares it with the tangent. For small steps, reducing $h$ tenfold reduces the
absolute discrepancy by about a factor of $100$, as a second-order
remainder suggests. At $h=1$, $A_0+B_y$ has lost its entire second
column. It has rank one and second singular value zero, whereas the
tangent predicts $0.02423$. Even a reasonable approximation of the
largest singular value can miss a change in rank.

\begin{table}[htbp]
\centering
\caption{Finite perturbations of $A_0$. Each tangent
is $\sigma_1+h\gamma_{i,1}$, before the common offset in the score.
Absolute errors are computed before rounding.}
\label{tab:sp-steps}
\small
\setlength{\tabcolsep}{7pt}
\renewcommand{\arraystretch}{1.12}
\begin{tabular}{@{}rrrrrrr@{}}
\toprule
&\multicolumn{3}{c}{Wall or width, $B_y$}
&\multicolumn{3}{c}{Heading, $B_\theta$}\\
\cmidrule(lr){2-4}\cmidrule(l){5-7}
$h$ & Tangent & Exact & Abs. error & Tangent & Exact & Abs. error\\
\midrule
$0.01$ &3.513533&3.513539&0.000006&3.520596&3.520605&0.000009\\
$0.10$ &3.504011&3.504628&0.000617&3.574645&3.575504&0.000859\\
$1.00$ &3.408790&3.464102&0.055311&4.115135&4.188556&0.073422\\
\bottomrule
\end{tabular}
\end{table}

A change of sign makes the underlying convention especially clear.
Replacing both $B_i$ by $-B_i$ reverses the two simple slopes in each
row. Equation~\eqref{eq:score} would then give approximately $4.620$
for the lateral channel and $3.914$ for heading, reversing the ranking.
A root mean squared
error carries no information about the direction of a perturbation.
The original weights encode the chosen coefficient directions as
well as the dynamics.

\subsection{Units, normalization, and the meaning of a weight}
\label{sec:sp-units}

Changing the units of a coordinate changes its influence on an
unweighted Euclidean length. To isolate this effect, consider
$\zeta'=P\zeta$ with a positive diagonal conversion matrix $P$.
The numerical dynamics become
$A'=PAP^{-1}$. An eigenvector $v$ of $A$ simply maps to $Pv$ with the
same eigenvalue. Singular values compare lengths, and $P$ can stretch
the input and output directions by different amounts.

For example, let $P=\operatorname{diag}(1,1,180/\pi)$ convert the
heading from radians to degrees in \eqref{eq:sp-proxy}. Two distinct
experiments are possible. Applying the unit-entry convention again
to $PA_0P^{-1}$ gives $S_\theta/S_y\simeq1.018$. Alternatively,
transporting the original coefficient perturbations to the new
coordinates gives $PB_yP^{-1}=(180/\pi)E_{32}$ and
$PB_\theta P^{-1}=-E_{33}$. With these directions the same scoring
rule yields $S_y\simeq1.070$ and $S_\theta\simeq58.366$. The
latter calculation extrapolates a very large lateral coefficient
change in the new Euclidean metric. Both experiments illustrate why a
score must be accompanied by its coordinate and perturbation conventions.

A designer comparing sensors in different units can avoid this
dependence by expressing errors as fractions of chosen tolerances.
Choose a diagonal matrix $L_x$ of positive physical scales for state
deviations, a time scale $t_0>0$, and a positive characteristic error
$e_i^0$ for each measured quantity. For instance, lateral and angular
scales could be a chosen clearance and a heading tolerance, respectively.
Form $\tilde{\zeta}=L_x^{-1}\zeta$, $\tilde t=t/t_0$ and
$\tilde\varepsilon_i=\varepsilon_i/e_i^0$. For a model differentiated
with respect to the physical measurement errors, the chain rule gives
\begin{equation}
 \widetilde A=t_0L_x^{-1}AL_x,\qquad
 \widetilde B_i=t_0e_i^0L_x^{-1}B_iL_x,\qquad
 \widetilde d_i=t_0e_i^0L_x^{-1}d_i.
 \label{eq:sp-dimensionless}
\end{equation}
One can check unit invariance directly. A state conversion $P$ changes
$L_x$ to $PL_x$. If measurement error $i$ is also expressed in new
units by multiplication by $c_i>0$, then $e_i^0$ becomes $c_i e_i^0$,
$B_i$ becomes $PB_iP^{-1}/c_i$, and $d_i$ becomes $Pd_i/c_i$.
All conversion factors cancel in \eqref{eq:sp-dimensionless}.
In a numerical comparison of prediction errors across tasks, using
$\rho_{i,l}/e_i^0$ likewise preserves the comparison across units.

This construction makes the chosen physical scales explicit. It still
requires a model linking measurement error to coefficient change.
If $B_i=0$ while $d_i\ne0$, varying the singular values of $A$ misses
the entire first-order effect of that error on a trajectory from the
operating point. Such a channel calls for a calculation of the forced
response. For the vehicle study we retain the scoring convention
of~\eqref{eq:sp-proxy}. To translate the resulting ranking into a
preference for larger networks on more sensitive tasks, we need an
additional assumption about learning. We use parameter count as a
proxy for the accuracy a network can achieve with sufficient training.
Section~\ref{sec:allocation} examines this assumption and shows why
individual prediction errors can depart from the expected trend.

\section{Dividing the Parameter Budget}\label{sec:allocation}

Suppose we have enough memory for two medium-sized networks and one large one. We have to assign them to the estimates of wall distance, track width and heading. The heading estimate has the highest sensitivity score in Table~\ref{tab:sp-slopes}. We would like to make it especially accurate. At this point, however, we know neither the architecture that the search will select for the heading estimator nor the error it will achieve after training. How can we use the sensitivity ordering to make a decision now?

In our experiments we observed that larger networks generally gave more accurate estimates when we allowed enough training for the loss to level off. This observation motivates the sizing heuristic. We use \emph{parameter count as a proxy for the accuracy attainable after sufficient training}. Given a collection of sizes, we assign the largest to the most sensitive component, the next largest to the next most sensitive component, and so on. Equal scores leave a choice of assignments. A size is a target for the subsequent search, so two networks with the same target can ultimately have different parameter counts.

There are two reasons for treating this rule as a heuristic. A training loss that has stopped decreasing tells us little by itself about the prediction error on new scans. Moreover, an extra thousand parameters can make a large difference for one task and almost none for another. We first explain how prediction errors enter the mathematical formulation, then derive the assumption under which the sensitivity ordering alone suffices to assign a given set of sizes.

\subsection{What can we learn from a reference network?}

For each task $i$ we train examples of $m$ reference architectures, indexed by $l$ in increasing order of parameter count $c_l$. If the evaluation scans for task $i$ are indexed by $j=1,\ldots,N_i$, the prediction RMSE of reference network $l$ is
\[
 \rho_{i,l}=\left(\frac{1}{N_i}\sum_{j=1}^{N_i}
             (\hat z_{i,l,j}-z_{i,j})^2\right)^{1/2}.
\]
Here $\hat z_{i,l,j}$ is the prediction on scan $j$ and $z_{i,j}$ is the corresponding label. A reference network gives us a concrete scale for a small or large model. Its measured error also indicates how much an improvement in accuracy might cost. Later we will search over other networks at similar sizes, with different filters, pooling operations and dense layers.

\begin{table}[htbp]
\centering
\caption{Reference architectures and measured prediction RMSE in the calibration units of the case study~\cite{zhu2027spnas}. Convolutional entries give successive output channel counts. Dense widths include the final scalar output. Bold entries are the smallest errors in each column.}
\label{tab:calibration}
\small
\setlength{\tabcolsep}{6pt}
\begin{tabular}{@{}crccrrr@{}}
\toprule
& & \multicolumn{2}{c}{Layer widths} & \multicolumn{3}{c}{Prediction RMSE}\\
\cmidrule(lr){3-4}\cmidrule(l){5-7}
Model & Parameters & Convolution & Dense & Left wall & Track width & Heading\\
\midrule
A & 21,997  & 1--1--1 & 448--16--1 & 0.03528 & 0.06961 & 0.04067\\
B & 34,405  & 1--8    & 32--1      & 0.01816 & 0.02976 & 0.03903\\
C & 69,105  & 8--16   & 32--1      & 0.01831 & 0.03011 & \textbf{0.03660}\\
D & 120,235 & 7--14--14 & 64--1    & \textbf{0.01708} & \textbf{0.02865} & 0.03684\\
\bottomrule
\end{tabular}
\end{table}

Table~\ref{tab:calibration} illustrates both the usefulness and the limits of these measurements. Increasing the size from A to B reduces the error in wall distance by about $49\%$, in width by $57\%$ and in heading by $4\%$. Increasing the size from B to C decreases the heading error but raises the two distance errors slightly. From C to D, both distance predictions improve, while the heading RMSE changes from $0.03660$ to $0.03684$. We retain these measured values. The small reversal is quite compatible with a general trend toward better accuracy in larger models. The table has only one entry for each combination of task and size and gives no estimate of how often the ordering would change on retraining.

\subsection{From an error objective to a sizing heuristic}

To see how to make a decision with incomplete information, let $d_{i,l}$ denote the cost assigned to the prediction error we expect for task $i$ at level $l$. The values must be available \emph{before} evaluating a new architecture. They may be derived from calibration data or may simply express a preference among sizes. We reserve $\rho_{i,l}$ for the actual measured RMSE in Table~\ref{tab:calibration}. Keeping these symbols separate makes the modeling choice explicit.

Write $a_{i,l}=1$ if task $i$ receives reference level $l$ and zero otherwise. The total reference size $B(a)$ and the sensitivity-weighted objective $J(a;d)$ are
\begin{equation}
 B(a)=\sum_{i=1}^{k}\sum_{l=1}^{m} c_l a_{i,l},\qquad
 J(a;d)=\sum_{i=1}^{k}\sum_{l=1}^{m} S_i d_{i,l}a_{i,l}.
 \label{eq:ref-cost}
\end{equation}
Setting $d_{i,l}=\rho_{i,l}$ recovers the objective in Eq.~(2) of our earlier work~\cite{zhu2027spnas}. It minimizes a weighted sum of the \emph{measured reference errors}. To describe how we use size as a proxy for the accuracy of architectures yet to be designed, we allow $d_{i,l}$ to decrease with model size. In either case a unit reduction in the assumed cost of task $i$ improves the objective by $S_i$. The two choices of cost can lead to different allocations even with identical weights.

The budget constraint gives a multiple-choice knapsack problem. Each estimator is a group from which exactly one item must be chosen. We also require \emph{maximality}. If a larger reference network can be substituted for just one of the selected networks while staying within $C$, the assignment is excluded. This is a policy about the use of capacity. It can force a change even when the larger network has a worse prediction error.

For strictly increasing integer counts put $\Delta_l=c_{l+1}-c_l$ for $l<m$. For integer $C$, the choices can be expressed as a 0--1 integer linear program (ILP).
\begin{equation}
\begin{aligned}
 \underset{a}{\operatorname{minimize}}\quad &J(a;d)\\
 \text{subject to}\quad
 &\sum_{l=1}^{m}a_{i,l}=1 \quad (1\le i\le k),\qquad a_{i,l}\in\{0,1\},\\
 &B(a)\le C,\\
 &B(a)+\Delta_l\ge (C+1)a_{i,l}
                \quad (1\le i\le k,\ 1\le l<m).
\end{aligned}
\label{eq:ilp}
\end{equation}
To verify the last row, first take $a_{i,l}=0$. The inequality holds because sizes and increments are nonnegative. When $a_{i,l}=1$, upgrading to the next level must cost at least $C+1$ in total. All further levels cost more, so checking the next level suffices. The largest level has no upgrade. Thus the row expresses the conditional strict inequality using only ordinary linear constraints.

Feasibility is easy to check. If $C<kc_1$ even the smallest assignment fails. Otherwise start from all first levels and repeatedly perform any affordable upgrade. Each step increases the sum of the level indices by at least one and that sum is bounded by $km$. The procedure terminates with a maximal assignment. This argument proves existence, while finding the best maximal assignment still requires comparing objective values. At $C\ge kc_m$, the only maximal choice is the largest network for every task.

If $l_i^\star$ denotes the selected level, write $b_i^\star=c_{l_i^\star}$, $B^\star=\sum_i b_i^\star$. Transfer the proportions to the full budget by
\begin{equation}
 r_i=\frac{b_i^\star}{B^\star},\qquad t_i=C r_i,\qquad
 \sum_i r_i=1,\quad\sum_i t_i=C.
 \label{eq:targets}
\end{equation}
Only these proportions pass to the search. In particular a target may exceed the size of the largest reference model. The network search has its own set of allowed layers. A real-valued target need never be rounded to an integer to check a proposed architecture.

Consider first the assignment of a fixed set of feasible sizes. To express the same expected advantage for a given increase in size on every task, let $d_{i,l}=d_l$ with $d_1>\cdots>d_m$. These are relative costs on a common scale. Suppose $S_i>S_j$, yet task $i$ has the smaller level $l$ and task $j$ the larger level $h$. Exchanging the networks preserves the budget and maximality. The reduction in the objective is
\begin{equation}
  (S_i d_l+S_j d_h)-(S_i d_h+S_j d_l)
        =(S_i-S_j)(d_l-d_h)>0.
  \label{eq:rank-swap}
\end{equation}
Repeating this argument eliminates every inverted pair. This proves that the sensitivity ordering assigns the largest available network to the most sensitive estimate. Only the order of the costs matters for this exchange argument. Choosing among \emph{different collections} of sizes can depend on the actual costs and on gaps in the available sizes.

For task-specific costs, the same exchange is beneficial precisely when
\[
   S_i(d_{i,l}-d_{i,h})>S_j(d_{j,l}-d_{j,h}).
\]
The gain from an upgrade now enters on each side. Even if every task improves with size, its rate of improvement can differ. This explains why an assumption that larger models usually help motivates the simple assignment rule, while proving that rule optimal for a weighted objective requires a stronger assumption.

\subsection{A worked allocation for three perception networks}\label{sec:allocation-example}

We list triples in the order \emph{left-wall distance, track width, heading}. Consider the 270,000-parameter budget, abbreviated as 270k. Two copies of C and one D use $2(69{,}105)+120{,}235=258{,}445$ parameters. Replacing either C by D would cost an additional $51{,}130$, exceeding the remaining $11{,}555$. Of the three estimates, heading has score $5.12$ and the two distances have score $4.41$. The sizing rule therefore gives D to heading and C to both distances, which we write as CCD.

For illustration, give levels A through D the unitless costs $(3,2,1,0)$. Zero denotes the most preferred size. It says nothing about the prediction error of D. Now CCD costs $4.41+4.41=8.82$, while CDC and DCC each cost $4.41+5.12=9.53$. The only other maximal collection at 270k consists of one A and two D networks. Even its best assignment costs $3(4.41)=13.23$. Thus CCD minimizes this illustrative objective over all six maximal triples.

At 350k the feasible collection C, D, D admits two equally ranked choices, CDD and DCD. Both put D on heading. The equal sensitivity scores for wall and width leave their relative assignment open. The study used CDD.

Returning to 270k, we obtain the targets for CCD from~\eqref{eq:targets}.
\[
 \mathbf b^\star=(69{,}105,69{,}105,120{,}235),\qquad
 \mathbf t=\frac{270{,}000}{258{,}445}\mathbf b^\star
       \simeq(72{,}194.66,72{,}194.66,125{,}610.67).
\]
The search is free to replace the reference heading model by an entirely different topology. In particular, we need not commit to the number of layers in model D. Section~\ref{sec:search} specifies how far the three parameter counts can move from their targets.

It is instructive to repeat the calculation with the \emph{measured} errors as coefficients. In this case the objective at the same two assignments is
\begin{align*}
 J(\mathrm{CCD};\rho)&=4.41(0.01831+0.03011)+5.12(0.03684)=0.4021530,\\
 J(\mathrm{CDC};\rho)&=4.41(0.01831+0.02865)+5.12(0.03660)=0.3944856 .
\end{align*}
Here CDC wins because C has the smaller measured heading error and D the smaller measured width error. At 350k, DDC costs $0.3890613$ and CDD costs $0.3957144$. Here D improves wall distance and C again gives the smaller heading error. Thus directly optimizing the entries of Table~\ref{tab:calibration} would make different choices from the size-based assignments at both budgets. We use this comparison to illustrate the effect of the proxy. The final criterion for a new architecture is how well the vehicle tracks the centerline.

\begin{table}[htbp]
\centering
\caption{Reference sizes and rescaled targets in parameters. The 270k and 350k rows use the assignments specified for the study. A dagger marks targets inferred by checking the selected architectures against all maximal triples (Section~\ref{sec:check}). The last three columns are rounded for display.}
\label{tab:targets}
\small
\begin{tabular*}{.94\linewidth}{@{\extracolsep{\fill}}rrrrrrrr@{}}
\toprule
$C$ & Fit & Maximal & Triple & $B^\star$ & Wall & Width & Heading\\
\midrule
100k & 7 & 3 & BBA$^\dagger$ & 90,807 & 37,888 & 37,888 & 24,224\\
150k & 20 & 3 & BBC$^\dagger$ & 137,915 & 37,420 & 37,420 & 75,160\\
270k & 57 & 6 & CCD & 258,445 & 72,195 & 72,195 & 125,611\\
350k & 63 & 3 & CDD & 309,575 & 78,129 & 135,936 & 135,936\\
450k & 64 & 1 & DDD$^\dagger$ & 360,705 & 150,000 & 150,000 & 150,000\\
\bottomrule
\end{tabular*}
\end{table}

Table~\ref{tab:targets} counts how many of the $4^3=64$ triples fit each budget and how many of those are maximal. At 450k even three copies of D fit. At 100k, BBB costs $103{,}215$ and CAA costs $113{,}099$, leaving just the three permutations of A, B, B as maximal choices.

Only BBA passes the size test in Section~\ref{sec:search} for the 100k stack. This assigns heading the smallest network. A common decreasing cost would favor ABB or BAB, while a task-specific cost could favor BBA because both distance errors fall much more than heading error from A to B. We can infer which targets fit the final counts, but the counts alone cannot identify how those targets were chosen. We therefore treat BBA as a reconstruction and the sensitivity ordering as a sizing heuristic.

\subsection{When do sensitivity weights change an allocation?}\label{sec:interval}

For the common size proxy, the ordering argument in~\eqref{eq:rank-swap} needs only the sign of a difference between weights. For the alternative calculation with $d_{i,l}=\rho_{i,l}$ we can say exactly how much the weights may change without altering the optimum. Exhaustive enumeration of the measured-error objective gives BBA, BBC, CDC, DDC and DDD in ascending order of budget. The next calculation refers only to these five mathematical optima.

To separate the effect of the weights from that of the menu, divide the objective by the positive common wall and width score. Write the new weights as $(1,1,r)$ with $r=S_\theta/S_y$. Each triple $q$ now has a cost $a_q+b_qr$, where $a_q$ is the sum of its two distance errors and $b_q$ is its heading error. For a winning triple $q^\star$ to remain uniquely optimal, every other maximal triple must satisfy
\begin{equation}
 (a_q-a_{q^\star})+r(b_q-b_{q^\star})>0.
 \label{eq:envelope-lines}
\end{equation}
Each inequality restricts the possible values of $r$. At 100k BBA beats ABB if $0.01712>0.00164r$. At 270k CDC beats DDA if $0.00407r>0.00123$. Intersecting all comparisons over the five budgets gives
\begin{equation}
 \frac{123}{407}<r<\frac{428}{41},\qquad
 \text{approximately}\quad 0.3022<r<10.4390.
 \label{eq:interval}
\end{equation}
At each endpoint the corresponding pair ties. To see why the other comparisons impose no tighter bounds, observe that BAB costs more than ABB at 100k. At 150k and 350k the winner minimizes each of the differing coordinates relative to its competitors. At 270k DCC has the same heading error as CDC with a larger distance sum. CCD has both a larger sum and a larger heading error. ADD and DAD also lose on both counts. The only active lower bound therefore comes from DDA.

The ratio $5.12/4.41$, equal weights and the reversed ratio $4.41/5.12$ all lie inside~\eqref{eq:interval}. The measured-error objective therefore yields the same five optima under all three weightings. For a fixed collection of sizes, reversing the sensitivity ranking can still change which task receives the largest network under the common size proxy. An experiment designed to isolate the value of sensitivity information should first check whether the alternative rules actually lead to different search regions.

\section{Searching for Architectures Near an Allocation}\label{sec:search}

The 270k example assigned roughly $126{,}000$ parameters to the heading estimator. We still have to decide whether to spend that share on many short filters or a wide dense layer, and how much to pool along the scan. These decisions determine which functions a network can represent. To evaluate a design we have to train its weights and find out how the car drives with the resulting estimates. This section develops the inexpensive tests that precede that experiment and explains how an experiment guides the next proposal.

\subsection{The geometry of the size constraints}

Let $\Omega_i$ be the set of architectures allowed for task $i$. A proposal $\alpha\in\prod_i\Omega_i$ has counts $p_i=p_i(\alpha_i)$. Measure its signed deviation from each target in units of the \emph{total} capacity,
\begin{equation}
 \nu_i=\frac{p_i-t_i}{C},\qquad
 \Phi=\sum_i\nu_i=\frac{\sum_i p_i}{C}-1,\qquad
 \Psi=\sum_i|\nu_i|.
 \label{eq:indicators}
\end{equation}
A positive $\nu_i$ means this estimator uses more than its target. Another estimator can compensate for the extra use. The full proposal must satisfy
\begin{equation}
                   \Phi\le0,\qquad \Psi\le\lambda,\qquad \lambda=0.20 .
 \label{eq:region}
\end{equation}
Thus $\Phi$ enforces the overall cap, while $\Psi$ measures how far the entire allocation has moved. At $C=100{,}000$, a network 10,000 parameters above or below its target contributes $0.10$ to $\Psi$, regardless of the target size.

\begin{figure}[htbp]
\centering
\begin{tikzpicture}[x=6.3cm,y=5.55cm,font=\small,>=Stealth]
 \fill[inkblue!7] (0,0)--(0,1)--(1,0)--cycle;
 \draw[tealmark!65,thin,dashed] (.55,.65)--(.75,.45)--(.55,.25)--(.35,.45)--cycle;
 \filldraw[draw=tealmark,fill=tealmark!22,thick] (.35,.45)--(.45,.55)--(.65,.35)--(.55,.25)--cycle;
 \draw[inkblue,thick] (0,1)--(1,0);
 \draw[inkblue,dashed] (0,.8)--(.8,0);
 \draw[->] (0,0)-- (1.08,0) node[right] {$p_1/C$};
 \draw[->] (0,0)-- (0,1.08) node[above] {$p_2/C$};
 \foreach \k in {0.2,0.4,0.6,0.8,1}{
  \draw (\k,0)--(\k,-.018) node[below] {$\k$};
  \draw (0,\k)--(-.016,\k) node[left] {$\k$};}
 \node[below left] at (0,0) {$0$};
 \draw[very thin,gray,densely dotted] (.55,0)--(.55,.45)--(0,.45);
 \fill[black] (.55,.45) circle (2pt);
 \draw[->,thin] (.86,.78) node[above,align=center]{Target\\$(0.55,0.45)$} --(.56,.47);
 \fill[tealmark] (.63,.37) circle (2pt) node[above right] {A};
 \fill[warmmark] (.8,.2) circle (2pt) node[above right]{B};
 \fill[warmmark] (.43,.32) circle (2pt) node[below left]{D};
 \begin{scope}[shift={(1.29,.9)},x=1cm,y=1cm]
 \draw[inkblue,thick] (0,0)--(.82,0) node[right,black] {Total equals $C$};
 \draw[inkblue,dashed] (0,-.58)--(.82,-.58) node[right,black] {Total equals $0.8C$};
 \filldraw[draw=tealmark,fill=tealmark!22] (0,-1.31) rectangle (.82,-1.02);
 \node[right] at (.82,-1.165) {Both constraints hold};
 \node[anchor=west,align=left] at (-.1,-2.65) {$\begin{array}{@{}lccc@{}}
 & (p_1/C,p_2/C)&\Phi&\Psi\\[3pt]
 \mathrm{A}&(0.63,0.37)&0&0.16\\[3pt]
 \mathrm{B}&(0.80,0.20)&0&0.50\\[3pt]
 \mathrm{D}&(0.43,0.32)&-0.25&0.25
 \end{array}$};
 \end{scope}
\end{tikzpicture}
\caption{A two-estimator example with targets $(0.55C,0.45C)$. The blue triangle admits all counts under the cap. The green region also satisfies the absolute deviation limit. Point A uses the whole budget and fits both tests. B uses the same total but redistributes too much. Point D leaves a quarter of the budget unused.}
\label{fig:region}
\end{figure}

The triangle inequality gives $|\Phi|\le\Psi$. Hence every accepted tuple uses at least $(1-\lambda)C=0.8C$ parameters. There is a more informative decomposition. Write $U=\sum_i\max(\nu_i,0)$ for the total excess above individual targets and $V=\sum_i\max(-\nu_i,0)$ for the total shortfall. If the cap holds, the unused fraction is $s=-\Phi=V-U\ge0$. Consequently
\begin{equation}
                     \Psi=V+U=s+2U .
 \label{eq:transfer}
\end{equation}
Every parameter left unused counts once. Every parameter shifted from one estimator to another counts twice, once at each end. A tuple that uses the full budget can move at most $0.10C$ between estimators. A tuple using $0.90C$ can move at most $0.05C$. Figure~\ref{fig:region} illustrates these restrictions.

Consider the 270k allocation from Section~\ref{sec:allocation-example}. A proposal with counts $(46{,}213,69{,}057,146{,}193)$ uses only $261{,}463$ parameters. The heading estimator exceeds its target by about $20{,}582$, while both distance networks fall below theirs. Inserting these quantities in~\eqref{eq:transfer} gives
\[
 \Psi \simeq \frac{8{,}537+2(20{,}582.33)}{270{,}000}\simeq 0.18408 < 0.20 .
\]
The search can therefore accept a heading network larger than its target. The two other networks release enough capacity to pay for it, and the transfer stays within the tolerance.

For comparison, the 100k tuple counted in Table~\ref{tab:learning-cost} has sizes $(34{,}545,34{,}693,17{,}961)$. Each lies below the corresponding reconstructed target in Table~\ref{tab:targets}. The differences in parameters are about $-3{,}343$, $-3{,}195$ and $-6{,}263$. Here $U=0$, $\Phi=-0.12801$ and $\Psi=0.12801$. The tuple is feasible. Moving 8,000 parameters from the width network to the heading network would leave $\Phi$ unchanged. Heading would now exceed its target by about 1,737 parameters, giving $\Psi\simeq0.12801+2(0.01737)=0.16275$. This hypothetical transfer still satisfies the size tests.

\subsection{What can the search propose?}

In the racing study the three estimates use one-dimensional convolutional neural networks (CNNs). The search varies the number of convolutional blocks from one to three. Each block uses a convolution of kernel length three without padding, an activation and max pooling. The first block has $1,4,8$ or $16$ output channels. Later channel counts are nondecreasing and drawn from $\{4,8,16,24,32,48\}$. Pooling strides are drawn from $\{2,3,4\}$. One or two hidden dense layers of width up to 128 precede the scalar prediction. The activations are rectified linear units (ReLUs) or ELUs. Candidates with fewer than 256 values after flattening are removed. This is a design choice to limit compression of the scan. The threshold alone gives no prediction guarantee.

Some choices are conditional. A two-block network has no channel count for a third block. Given a first block with 16 filters, a subsequent four-filter block is excluded. These conditions make a tree of choices convenient. The table of reference networks is separate from this tree. For example, the dense width 448 in reference A is outside the stated search family.

Once the sampler proposes a topology, its layer dimensions determine the parameter count exactly. We can also implement the allocation test without rounding the targets. Multiplying $\Psi\le\lambda$ by $CB^\star$ gives the equivalent test
\[
         \sum_i |B^\star p_i-Cb_i^\star|\le \lambda CB^\star.
\]
At $\lambda=1/5$, multiplication by five permits an integer comparison all the way to the boundary. In an implementation this avoids losing a candidate to the rounding of a target. A budget alone cannot ensure the existence of a feasible tuple. If $P_i$ is the finite set of attainable sizes for task $i$, a preliminary check can compute the smallest achievable $\Psi$ under the cap by enumerating size combinations or by dynamic programming.

For example, let $D_j(b)$ be the smallest total absolute deviation in parameter units for the first $j$ tasks at \emph{exactly} $b$ parameters. Set $D_0(0)=0$, $D_0(b)=+\infty$ for $b>0$. For $0\le b\le C$,
\begin{equation}
 D_j(b)=\min_{p\in P_j,\,p\le b}\{D_{j-1}(b-p)+|p-t_j|\}.
 \label{eq:dp}
\end{equation}
The minimum over an empty set is infinite. Fixing the last size $p$ leaves $b-p$ parameters and the same problem on $j-1$ tasks, proving the recursion by induction. Feasibility is equivalent to $\min_{b\le C}D_k(b)\le\lambda C$. The table takes $O(C\sum_j|P_j|)$ elementary comparisons and additions and $O(C)$ storage if only two consecutive rows are kept. This optional calculation screens an architecture family before one spends time training. Recovering an actual tuple requires storing choices or tracing them by recomputation.

How much work might this screening save? A small example allows us to count exactly how many combinations the allocation test removes. For each task retain the five selected topologies in Table~\ref{tab:architectures}, one per experimental budget. Recombine them freely \emph{within} these task assignments. This gives $5^3=125$ hypothetical tuples at each cap. Count them using only their sizes, with the targets of Table~\ref{tab:targets}. This retrospective calculation is deliberately small enough to reproduce by hand or with a few lines of code.

\begin{table}[htbp]
\centering
\caption{A counting example on 125 recombinations of the listed topologies. The last two columns use different target proportions with the same tolerance. These counts describe the example library only.}
\label{tab:recombinations}
\small
\begin{tabular}{@{}rrrrr@{}}
\toprule
$C$ & Under cap & $0.8C$ to $C$ & Targets in Table~\ref{tab:targets} & Equal thirds\\
\midrule
100k & 6 & 4 & 3 & 2\\
150k & 16 & 9 & 5 & 0\\
270k & 76 & 29 & 6 & 0\\
350k & 112 & 32 & 22 & 0\\
450k & 125 & 6 & 6 & 6\\
\bottomrule
\end{tabular}
\end{table}

At 270k the lower utilization threshold eliminates 47 of the 76 tuples under the cap. The allocation test eliminates another 23, leaving six. At 350k the same test retains 22 of the 32 tuples that satisfy the utilization bounds. In this small library, splitting the 350k budget equally would leave no feasible tuple. A different architecture family could supply many candidates near equal thirds. Thus the saving depends jointly on the target proportions and on the topology choices. These counts illustrate a restriction of the design space. Measuring a reduction in wall-clock search time would also require the training and simulation costs of the proposals that survive.

\subsection{Learning which candidate to evaluate next}

The size test has no way to distinguish two feasible topologies that use the same number of parameters. To make that distinction we give each feasible proposal a short training run and let the resulting estimators guide the car. For a fixed proposal, this training produces weights $\omega(\alpha,\zeta)$, with $\zeta$ collecting random choices. A rollout applies these networks to the scans that arise during closed-loop motion. If $N$ rollouts are used, write their sample counts as $H_n$ and define
\begin{equation}
 \widehat{\mathcal L}(\alpha)=\frac{1}{N}\sum_{n=1}^N
   \left(\frac{1}{H_n}\sum_{j=0}^{H_n-1}
        e_{n,j}(\alpha,\omega(\alpha,\zeta))^2\right)^{1/2}.
 \label{eq:search-loss}
\end{equation}
The expression includes the single-rollout case. Averaging after the square root gives each rollout one vote even if their lengths differ. The mathematical goal is to minimize the resulting tracking loss over feasible tuples. Under a finite trial limit the output is the best observed feasible proposal, with no guarantee that it minimizes the loss over the full space.

SP-NAS uses the tree-structured Parzen estimator (TPE)~\cite{bergstra2011tpe} in Optuna~\cite{akiba2019optuna}. Its basic idea can be derived in a few lines. Let $Y$ denote the numerical value returned by a trial, with smaller values preferred. Choose a threshold $y^\star$ separating a fraction $\gamma$ of promising observations from the rest. Model the probabilities or densities of architectures in the two groups as
\[
 \ell(\alpha)=p(\alpha\mid Y<y^\star),\qquad
 g(\alpha)=p(\alpha\mid Y\ge y^\star).
\]
For a continuous choice such as a learning rate (fixed in this study), a Parzen estimate can average smooth kernels centered on previously observed choices. For a categorical choice such as an activation, one can use smoothed frequencies so that an unseen option still has positive probability. Conditional branches allow a layer width to be modeled only for trials that used the layer.

In the idealized TPE model, $p(\alpha\mid Y=y)$ equals the same $\ell$ throughout the better group and the same $g$ throughout the other group. Bayes' rule then gives the expected improvement below $y^\star$,
\begin{align}
 \mathrm{EI}(\alpha)
 &=\int_{-\infty}^{y^\star}(y^\star-y)p(y\mid\alpha)\,dy \nonumber\\
 &=\frac{\ell(\alpha)\int_{-\infty}^{y^\star}(y^\star-y)p(y)\,dy}
 {\gamma\ell(\alpha)+(1-\gamma)g(\alpha)}
 \ \propto\
 \left[\gamma+(1-\gamma)\frac{g(\alpha)}{\ell(\alpha)}\right]^{-1}.
 \label{eq:tpe}
\end{align}
The integral in the numerator is independent of the proposed architecture. For $\ell(\alpha)>0$, candidates with a high ratio $\ell/g$ are attractive. For example, if $\gamma=0.2$, a ratio $\ell/g=4$ gives a proportional score $1/(0.2+0.8/4)=2.5$, while a ratio of one gives a score of one. This example explains the ranking criterion without prescribing a particular software setting. Proposals are guided by the results so far, so the trials are neither independent nor exhaustive.

A trial can influence later choices even when it produces no trajectory. A proposal violating~\eqref{eq:region} returns $100+10\max(\Phi,\Psi)$ without training or simulation. This is an artificial search penalty. The number has no interpretation as a distance traveled. A feasible proposal uses up to 60 training epochs with learning rate $5\times10^{-5}$ and returns its simulated tracking loss. Both types of proposal count toward the 300 trials per budget. A large reject fraction can therefore consume search opportunities even if rejection takes little time.

\begin{table}[htbp]
\centering
\caption{One complete search at a given budget. Track data used for the final comparison enter only after architecture selection.}
\label{tab:algorithm}
\small
\begin{tabularx}{.97\linewidth}{@{}r>{\raggedright\arraybackslash}X@{}}
\toprule
Step & Operation\\
\midrule
1 & Rank the estimates by sensitivity. Assign reference sizes under the budget using the size proxy of Section~\ref{sec:allocation}. Rescale the assigned sizes with~\eqref{eq:targets}.\\[3pt]
2 & Initialize the Optuna study and its TPE sampler. Keep a record of feasible evaluations.\\[3pt]
3 & For each of the 300 trials, propose one architecture per task. Compute layer lengths and counts, followed by $\Phi$ and $\Psi$.\\[3pt]
4 & If a size constraint fails, return the penalty to the sampler. Otherwise train the estimators for up to 60 epochs, simulate on Melbourne, and return the cross-track RMSE to the sampler.\\[3pt]
5 & Update the proposal history with the returned value. Repeat from step 3 while trials remain.\\[3pt]
6 & Retrain the best feasible tuple for up to 150 epochs under the full protocol, then evaluate it on the six held-out circuits. If no feasible tuple was found, revisit the search space or the tolerance.\\
\bottomrule
\end{tabularx}
\end{table}

Table~\ref{tab:algorithm} describes the design loop. There are two different notions of cost here. The deployed networks must satisfy a storage cap. The offline designer also has a limited number of opportunities to train and simulate proposed stacks. If $n_f$ of the 300 proposals are feasible, the latter phase trains $3n_f$ networks in the three-task case, excluding calibration and final retraining. Equal numbers of proposals across methods need not entail equal numbers of training runs, equal accelerator time or equal effort per simulation.

\section{The F1TENTH Racing Study}\label{sec:eval}

A candidate can look promising on the circuit that guided the search and still steer poorly through an unfamiliar bend. To test how well the chosen architectures transfer, we use different circuits for search and evaluation. We present the vehicle results from our earlier work~\cite{zhu2027spnas} together with paired comparisons across circuits and calculations that connect the selected networks to their target sizes.

\subsection{Experimental design and training}

The F1TENTH Gym simulator~\cite{okelly2019f1tenth} provides a $270^\circ$ LiDAR scan of 1,080 ranges. The three estimators predict distance to the left wall, track width and heading relative to the track. The study describes a vehicle state comprising two position coordinates, steering angle, speed and heading. The local three-coordinate analysis in Sections~\ref{sec:vehicle} and~\ref{sec:spectral} abstracts from steering and speed dynamics. During a rollout the controller uses estimates from the trained networks and the simulator advances the car to its next pose.

Architecture search uses the Melbourne circuit, which combines straights with turns of varying severity. The selected architectures are evaluated on six different circuits, namely Mexico City, Monza, N\"urburgring, Silverstone, Sochi and Spa. The separation tests whether a choice made on Melbourne transfers to other track geometries. It does not establish transfer to a physical car, a different sensor or a different controller. The five budgets are 100k, 150k, 270k, 350k and 450k trainable parameters.

The two training schedules answer different questions. During search we want to know which candidates are worth pursuing. Optuna uses the tracking loss after at most 60 epochs of training at a learning rate of $5\times10^{-5}$. Once the architectures are fixed, we want to know how well they perform when given the full training budget. We therefore retrain the selected architectures from all three methods using Adam~\cite{kingma2015adam} with initial learning rate $10^{-3}$, weight decay $10^{-5}$, minibatches of 128 and at most 150 epochs. The validation fraction is $10\%$. The learning rate is halved on a plateau with patience 10. Early stopping uses patience 15 and the gradient clipping threshold is 1.0. These settings distinguish the cost of evaluating a proposal from the cost of fitting a finalist. A ranking obtained after 60 epochs could change after retraining.

To interpret the effect of sizing, it is useful to distinguish which decisions each method can make. HAND chooses a stack of fixed reference architectures, with no search over topologies. In ascending budget order its assignments are BBA, BBC, CCD, CDD and DDD. We can read these off from the exact sizes in Table~\ref{tab:resources}. HAND deploys those particular networks. SP-NAS uses reference sizes to guide its search and can replace every reference topology. NAS-FLAT adapts trajectory-driven NAS~\cite{cortright2026nas} to the shared budget. It searches over architectures and allocations together using the upper bound~\eqref{eq:cap}. SP-NAS introduces the allocation targets and the additional deviation test~\eqref{eq:region}. Both searches use the same family of operators, a closed-loop score, and 300 proposals at each budget.

The HAND comparison asks how the selected stacks compare with a family of unsearched designs. NAS-FLAT provides the comparison with search using the cap alone. Earlier experiments compare prediction error and trajectory error as search objectives~\cite{cortright2026nas}. Here both searches use the same trajectory objective, which lets us examine the effect of restricting the size allocation.

\subsection{What the trajectories show}

\begin{table}[htbp]
\centering
\caption{Cross-track RMSE in meters for the held-out circuits~\cite{zhu2027spnas}. Mexico, N\"urb.\ and Silv.\ denote Mexico City, N\"urburgring and Silverstone. The mean is the reported arithmetic mean over the six circuits, with equal weight for each circuit.}
\label{tab:tracks}
\small
\renewcommand{\arraystretch}{1.08}
\begin{tabular*}{\linewidth}{@{\extracolsep{\fill}}rlrrrrrrr@{}}
\toprule
$C$ & Method & Mexico & Monza & N\"urb. & Silv. & Sochi & Spa & Mean\\
\midrule
\multirow{3}{*}{100k} & \textsc{Hand} & 0.1725 & 0.1033 & 0.1728 & 0.1327 & 0.1425 & 0.1247 & 0.1414\\
 & \textsc{Nas-Flat} & 0.1699 & 0.0993 & 0.1871 & 0.1374 & 0.1341 & 0.1261 & 0.1423\\
 & \textsc{Sp-Nas} & 0.1303 & 0.0990 & 0.1596 & 0.1255 & 0.1107 & 0.1122 & \textbf{0.1229}\\
\midrule
\multirow{3}{*}{150k} & \textsc{Hand} & 0.1500 & 0.1055 & 0.1601 & 0.1377 & 0.1255 & 0.1253 & 0.1340\\
 & \textsc{Nas-Flat} & 0.1734 & 0.1018 & 0.1590 & 0.1419 & 0.1435 & 0.1347 & 0.1424\\
 & \textsc{Sp-Nas} & 0.1237 & 0.0927 & 0.1227 & 0.1186 & 0.1156 & 0.1053 & \textbf{0.1131}\\
\midrule
\multirow{3}{*}{270k} & \textsc{Hand} & 0.1671 & 0.1073 & 0.1680 & 0.1405 & 0.1353 & 0.1289 & 0.1412\\
 & \textsc{Nas-Flat} & 0.1781 & 0.0981 & 0.1771 & 0.1371 & 0.1395 & 0.1294 & 0.1432\\
 & \textsc{Sp-Nas} & 0.1245 & 0.0958 & 0.1195 & 0.1222 & 0.1069 & 0.1101 & \textbf{0.1132}\\
\midrule
\multirow{3}{*}{350k} & \textsc{Hand} & 0.1814 & 0.1106 & 0.1900 & 0.1450 & 0.1418 & 0.1357 & 0.1508\\
 & \textsc{Nas-Flat} & 0.1695 & 0.1072 & 0.2083 & 0.1446 & 0.1340 & 0.1300 & 0.1489\\
 & \textsc{Sp-Nas} & 0.1233 & 0.0961 & 0.1164 & 0.1230 & 0.1024 & 0.1079 & \textbf{0.1115}\\
\midrule
\multirow{3}{*}{450k} & \textsc{Hand} & 0.1717 & 0.1069 & 0.1777 & 0.1428 & 0.1381 & 0.1315 & 0.1448\\
 & \textsc{Nas-Flat} & 0.1589 & 0.1047 & 0.1411 & 0.1498 & 0.1319 & 0.1311 & 0.1363\\
 & \textsc{Sp-Nas} & 0.1077 & 0.0856 & 0.1156 & 0.1077 & 0.0983 & 0.0979 & \textbf{0.1021}\\
\bottomrule
\end{tabular*}
\end{table}

For each circuit we compute $R$ in~\eqref{eq:rmse}. Let $R_{b,j}$ be the RMSE for method $b$ on circuit $j$ at a fixed budget. Table~\ref{tab:tracks} gives the six values and the mean $\bar R_b=\tfrac16\sum_j R_{b,j}$. This convention treats a shorter circuit and a longer circuit equally. Concatenating the time series before computing one RMSE would instead weight the squared errors by the number of samples from each circuit.

At every budget, the reported SP-NAS stack has smaller RMSE than either comparator on each of the six circuits. For the 100k cap, for example, the reported means are $0.1414$\,m for HAND, $0.1423$\,m for NAS-FLAT and $0.1229$\,m for SP-NAS. The relative reduction against HAND is
\[
 100\frac{0.1414-0.1229}{0.1414}\%=13.08\%\quad\text{(approximately)}.
\]
The reported reductions in mean cross-track RMSE over the five budgets span $13.1\%$--$29.5\%$ against HAND and $13.6\%$--$25.1\%$ against NAS-FLAT. A percentage computed from the displayed means and one computed from the six rounded circuit cells can round to values a tenth of a percentage point apart. For example, at 270k the NAS-FLAT comparison gives $20.9497\%$ from the displayed means and $20.9822\%$ from the six cells. We retain the published ranges and use the individual cells for the paired calculations below.

\begin{figure}[htbp]
\centering
\includegraphics[width=\linewidth]{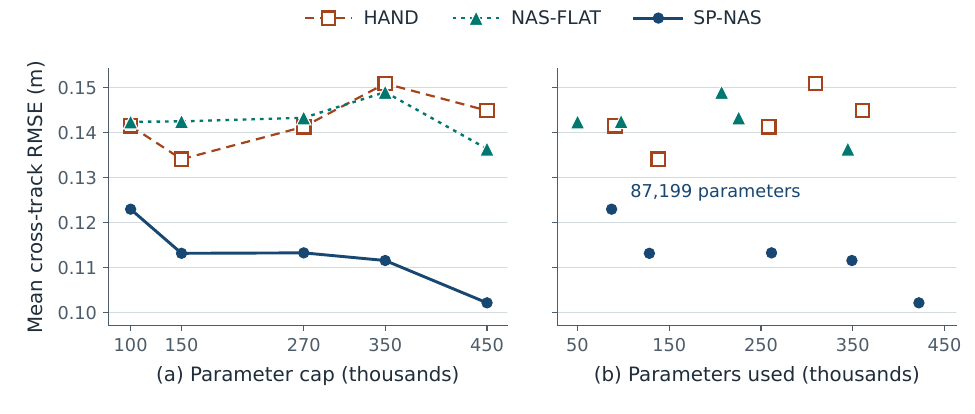}
\caption{The same 15 designs plotted against the allowed budget and the number of parameters actually used. The connecting lines in the left panel join separate searches or choices from the reference menu. The right panel allows comparisons between stacks from different budgets.}
\label{fig:tracking}
\end{figure}

The two horizontal axes in Fig.~\ref{fig:tracking} answer different questions. At a fixed cap, the largest mean reduction from HAND occurs at 450k, where the difference of displayed means is $0.0427$\,m. Comparing actual sizes, the 87,199-parameter SP-NAS stack has a mean of $0.1229$\,m. The best HAND mean is $0.1340$\,m at 137,915 parameters. Thus the smaller stack has about $8.3\%$ lower mean RMSE with about $36.8\%$ fewer parameters. Even the 360,705-parameter HAND stack has a higher mean, $0.1448$\,m. This is a comparison across budgets, with different topologies and allocations.

The HAND results also offer a direct counterexample to a tempting design rule. At 150k HAND uses BBC. At 350k it uses CDD. From Table~\ref{tab:calibration}, the recorded wall and heading errors increase slightly, whereas width error falls. All three relative changes have magnitude below $4\%$. Yet the displayed mean tracking error increases from $0.1340$ to $0.1508$\,m, about $12.5\%$. The prediction table supplies neither the joint signs of the new errors nor their timing along the track. Those missing quantities enter~\eqref{eq:learn-joint} and~\eqref{eq:impulse}.

A comparison of means can obscure where the gain occurred. We can see whether a single challenging track accounts for most of the difference by pairing the observations on each circuit. For baseline $b$ and SP-NAS denoted by $s$, define a positive gain in millimeters by
\[
 g_j=1000(R_{b,j}-R_{s,j}),\qquad
 \bar g=\frac{1}{6}\sum_{j=1}^6g_j,\qquad
 s_g=\sqrt{\frac{1}{5}\sum_{j=1}^6(g_j-\bar g)^2}.
\]
The factor $1/5$ is the sample variance convention for six observations after estimating one mean. Table~\ref{tab:paired} gives the means, sample standard deviations and ranges. Using the difference within a circuit makes it easier to distinguish a large improvement on one challenging track from a similar improvement across all six.

\begin{table}[htbp]
\centering
\caption{Reduction in cross-track RMSE on the same circuit, in millimeters. Each group summarizes six paired differences. SD measures variation across circuits, with no estimate of variation across independent training or search runs.}
\label{tab:paired}
\small
\setlength{\tabcolsep}{6pt}
\begin{tabular}{@{}rrrrrrrrr@{}}
\toprule
 &\multicolumn{4}{c}{HAND minus SP-NAS}&\multicolumn{4}{c}{NAS-FLAT minus SP-NAS}\\
 \cmidrule(lr){2-5}\cmidrule(l){6-9}
 $C$& Mean & SD & Min & Max & Mean & SD & Min & Max\\
 \midrule
100k &18.53&15.05& 4.3&42.2 &19.43&13.72& 0.3&39.6\\
150k &20.92& 9.92& 9.9&37.4 &29.28&13.50& 9.1&49.7\\
270k &28.02&14.73&11.5&48.5 &30.05&22.07& 2.3&57.6\\
350k &39.23&22.70&14.5&73.6 &37.42&29.18&11.1&91.9\\
450k &42.65&16.95&21.3&64.0 &34.12&11.46&19.1&51.2\\
\bottomrule
\end{tabular}
\end{table}

At 100k the reduction against NAS-FLAT is just $0.3$\,mm on Monza and $39.6$\,mm on Mexico City. At 350k the largest paired reduction is $91.9$\,mm on the N\"urburgring. These are differences between trajectory RMSEs. They are distinct from a change in the closest approach to a wall. Furthermore, the six circuits share the same selected architecture at a given budget, and the same circuits recur at every budget. The 30 favorable entries against each baseline cannot be treated as 30 independent repetitions of the search. The available data do not identify the variance from retraining, different search seeds or changes in initial conditions.

\subsection{How the selected networks use the budget}

\begin{table}[htbp]
\centering
\caption{Total and per-estimator trainable parameter counts for the evaluated stacks. Utilization is the total as a percentage of the allowed budget.}
\label{tab:resources}
\small
\renewcommand{\arraystretch}{1.06}
\begin{tabular*}{\linewidth}{@{\extracolsep{\fill}}rlrrrrr@{}}
\toprule
$C$ & Method & Left wall & Track width & Heading & Total & Utilization\\
\midrule
\multirow{3}{*}{100k} & \textsc{Hand} & 34,405 & 34,405 & 21,997 & 90,807 & 90.8\%\\
 & \textsc{Nas-Flat} & 11,557 & 5,781 & 32,717 & 50,055 & 50.1\%\\
 & \textsc{Sp-Nas} & 34,545 & 34,693 & 17,961 & 87,199 & 87.2\%\\
\midrule
\multirow{3}{*}{150k} & \textsc{Hand} & 34,405 & 34,405 & 69,105 & 137,915 & 91.9\%\\
 & \textsc{Nas-Flat} & 17,349 & 45,929 & 34,309 & 97,587 & 65.1\%\\
 & \textsc{Sp-Nas} & 34,513 & 23,025 & 70,805 & 128,343 & 85.6\%\\
\midrule
\multirow{3}{*}{270k} & \textsc{Hand} & 69,105 & 69,105 & 120,235 & 258,445 & 95.7\%\\
 & \textsc{Nas-Flat} & 68,961 & 34,513 & 122,233 & 225,707 & 83.6\%\\
 & \textsc{Sp-Nas} & 46,213 & 69,057 & 146,193 & 261,463 & 96.8\%\\
\midrule
\multirow{3}{*}{350k} & \textsc{Hand} & 69,105 & 120,235 & 120,235 & 309,575 & 88.5\%\\
 & \textsc{Nas-Flat} & 137,889 & 23,109 & 46,057 & 207,055 & 59.2\%\\
 & \textsc{Sp-Nas} & 69,253 & 139,617 & 140,177 & 349,047 & 99.7\%\\
\midrule
\multirow{3}{*}{450k} & \textsc{Hand} & 120,235 & 120,235 & 120,235 & 360,705 & 80.2\%\\
 & \textsc{Nas-Flat} & 92,001 & 8,585 & 244,037 & 344,623 & 76.6\%\\
 & \textsc{Sp-Nas} & 144,049 & 139,937 & 138,081 & 422,067 & 93.8\%\\
\bottomrule
\end{tabular*}
\end{table}

Table~\ref{tab:resources} distinguishes an allowance from actual storage. At 100k and 150k, SP-NAS uses fewer parameters than HAND. At the three larger caps it uses more. At 100k, NAS-FLAT uses only 50,055 parameters and at 350k it uses 207,055. A search limited only by the upper bound can choose any of these totals. Requiring at least $0.8C$ excludes four of the five reported NAS-FLAT stacks, independently of the target proportions. This is a concrete reason to evaluate a matched utilization constraint when investigating the role of the spectral weights.

\begin{figure}[htbp]
\centering
\includegraphics[width=\linewidth]{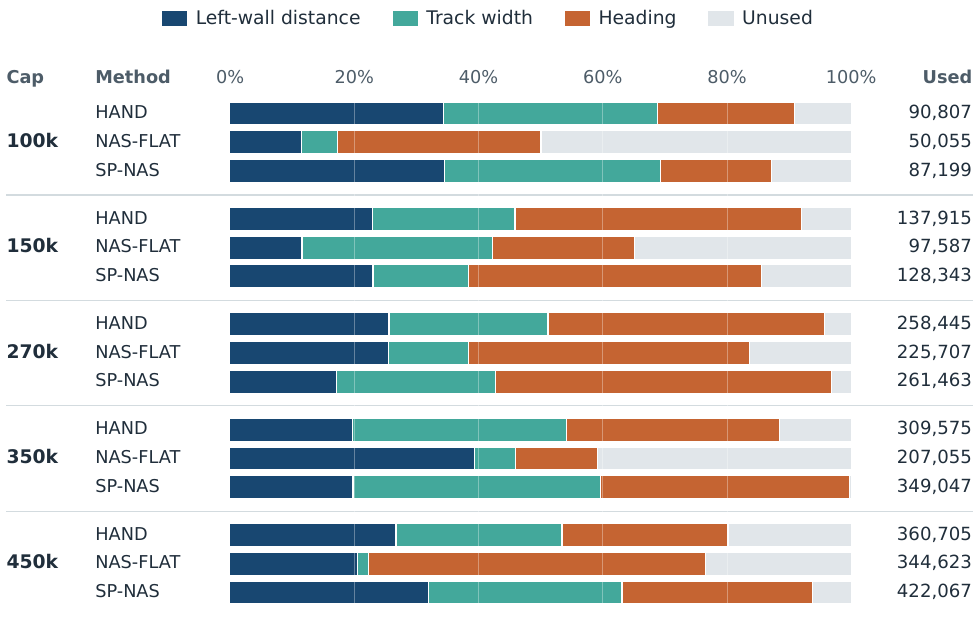}
\caption{Allocation of the allowed budget to the three networks and the fraction left unused. Counts at the right are totals in parameters. At 150k, heading takes about $47\%$ of the SP-NAS budget and width about $15\%$. The split changes substantially again at 350k.}
\label{fig:allocations}
\end{figure}

The largest network in the 100k SP-NAS stack by parameter count is the width estimator, although the heading network is the most expensive in direct arithmetic. At 150k the relative order of these two sizes reverses. At 450k the three counts are similar (Fig.~\ref{fig:allocations}). Yet the topologies still differ. The wall network has two convolutional blocks, the width network uses two hidden dense layers after a single block, and heading uses one block and a single hidden dense layer.

\begin{table}[htbp]
\centering
\caption{Network topologies selected in the SP-NAS study. A pair $(c,s)$ denotes $c$ output channels followed by pooling of width and stride $s$. The dense widths exclude the final scalar output. The last column is reconstructed directly from these layers.}
\label{tab:architectures}
\small
\renewcommand{\arraystretch}{1.08}
\begin{tabular*}{\linewidth}{@{\extracolsep{\fill}}rllrlr@{}}
\toprule
$C$ & Estimate & Convolution and pooling & Dense & Activation & Parameters\\
\midrule
\multirow{3}{*}{100k} & Left wall & (4,2) & 16 & ELU & 34,545\\
 & Track width & (1,4) & 128 & ReLU & 34,693\\
 & Heading & (8,2)--(8,4)--(32,4) & 16 & ReLU & 17,961\\
\midrule
\multirow{3}{*}{150k} & Left wall & (4,4) & 32 & ReLU & 34,513\\
 & Track width & (4,3) & 16 & ReLU & 23,025\\
 & Heading & (1,2)--(4,2) & 64--32 & ELU & 70,805\\
\midrule
\multirow{3}{*}{270k} & Left wall & (1,3) & 128 & ReLU & 46,213\\
 & Track width & (8,2) & 16 & ReLU & 69,057\\
 & Heading & (4,4) & 128--64 & ELU & 146,193\\
\midrule
\multirow{3}{*}{350k} & Left wall & (1,2) & 128 & ELU & 69,253\\
 & Track width & (4,2)--(16,4) & 64--32 & ELU & 139,617\\
 & Heading & (4,2) & 64--32 & ReLU & 140,177\\
\midrule
\multirow{3}{*}{450k} & Left wall & (8,4)--(16,4) & 128--64 & ReLU & 144,049\\
 & Track width & (8,4) & 64--32 & ReLU & 139,937\\
 & Heading & (8,2) & 32 & ReLU & 138,081\\
\bottomrule
\end{tabular*}
\end{table}

For each row in Table~\ref{tab:architectures}, one can repeat the calculation of Section~\ref{sec:learning-cost}. All 15 resulting counts match the corresponding entries in Table~\ref{tab:resources}. At 350k, for example, width applies four filters and pooling by two, leaving 539 positions. The next 16 filters and pooling by four leave 134 positions per channel, hence 2,144 flattened features. The count is
\[
  4(3+1)+16(3\cdot4+1)+(2{,}144+1)64+(64+1)32+(32+1)
      =139{,}617 .
\]
At the same budget the heading network uses only one convolutional block. The dense layers make their parameter counts similar. The results illustrate why a count does not determine a topology. Determining why a specific topology performed well would require evaluating alternatives with matched sizes.

\FloatBarrier
\subsection{From target sizes to trained architectures}\label{sec:check}

Why can a heading network with $146{,}193$ parameters fit a target of roughly $125{,}611$? The search constrains the total budget and the sum of absolute deviations over all three tasks. We can check the selected networks by separating the unused share $s$ from the share $U$ transferred between tasks, as in~\eqref{eq:transfer}. This also reveals how much freedom the search used to depart from the initial allocation.

\begin{table}[htbp]
\centering
\caption{Checking the five stacks against the targets in Table~\ref{tab:targets}. A dagger marks an inferred assignment. The count is the total for all three networks. The unused share $s$ and the excess $U$ are fractions of $C$. We compute $\Psi$ before rounding.}
\label{tab:consistency}
\small
\begin{tabular*}{.92\linewidth}{@{\extracolsep{\fill}}rcrrrr@{}}
\toprule
$C$ & Reference triple & Count & $s$ & $U$ & $\Psi=s+2U$\\
\midrule
100k & BBA$^\dagger$ & 87,199 & 0.12801 & 0 & 0.12801\\
150k & BBC$^\dagger$ & 128,343 & 0.14438 & 0 & 0.14438\\
270k & CCD & 261,463 & 0.03162 & 0.07623 & 0.18408\\
350k & CDD & 349,047 & 0.00272 & 0.02264 & 0.04800\\
450k & DDD$^\dagger$ & 422,067 & 0.06207 & 0 & 0.06207\\
\bottomrule
\end{tabular*}
\end{table}

At 270k only the heading network exceeds its target. The calculation in Section~\ref{sec:search} shows how its extra parameters and the unused capacity give $\Psi\simeq0.18408$. At 350k, the width and heading networks exceed their respective targets by about $3{,}681$ and $4{,}241$ parameters. The stack leaves just $953$ parameters unused. Thus the actual division of capacity remains close to the CDD proportions, with $\Psi\simeq0.04800$. At the other budgets all three networks lie below the corresponding targets, so $\Psi$ equals the unused fraction.

The daggered assignments are inferences from the final counts. To see what can be inferred, take each maximal reference triple in turn, rescale it by~\eqref{eq:targets} and check~\eqref{eq:region} at the fixed counts in Table~\ref{tab:resources}. At 100k the three possible deviations for ABB, BAB and BBA are $0.33443$, $0.33739$ and $0.12801$, respectively. Only BBA is compatible with the $0.20$ tolerance. The same test leaves only BBC at 150k, and DDD is the sole maximal choice at 450k. This calculation works backward from an outcome to a compatible target. It cannot tell us which rule was used to select that target in the first place.

The gains in Table~\ref{tab:tracks} describe the complete design procedure, including its effect on budget utilization. To isolate what the sensitivity ranking contributes, we would have to vary that ranking while holding the other search conditions fixed. The next section develops alternatives that make particularly clear when changing a control parameter should change a sizing decision.

\section{Designing for the Errors a Controller Actually Sees}\label{sec:extensions}

The spectral calculation treats an error as a change in a coefficient of the linearized dynamics. The straight-road example shows that a persistent bias can instead act as an input to an unchanged linear system. This distinction suggests a useful extension. We can preserve the idea of an inexpensive allocation followed by closed-loop search while changing the evidence used to make the allocation. The calculations in this section are analytical examples and design alternatives. The vehicle results in Section~\ref{sec:eval} come from the networks in Table~\ref{tab:architectures}.

\subsection{An allocation that changes with the lookahead distance}\label{sec:lookahead}

Consider a sequence of long straight runs. Within a run, suppose the three perception errors are constant. Across runs they are zero-mean and mutually uncorrelated. For this illustration interpret the two distance RMSEs in Table~\ref{tab:calibration} as standard deviations in meters and the heading RMSE as a standard deviation in radians. The assumptions about persistence, units and correlation specify a hypothetical experiment. A table of marginal errors alone cannot establish them.

In the linearized model of~\eqref{eq:pp-step}, the limiting cross-track error in a run is
$y_\infty=\varepsilon_L-\varepsilon_w/2-\ell\varepsilon_\theta$.
Squaring and taking expectations gives the following mean square for the reference triple $q=(q_L,q_w,q_\theta)$,
\begin{equation}
 V_q(\ell)=\mathbb E[y_\infty^2]
   =\rho_{L,q_L}^2+\tfrac14\rho_{w,q_w}^2+\ell^2\rho_{\theta,q_\theta}^2 .
 \label{eq:bias-objective}
\end{equation}
Each term is now a squared length. For a fixed lookahead we can use this criterion in~\eqref{eq:ilp} by replacing $S_i d_{i,l}$ with the corresponding coefficient times $\rho_{i,l}^2$. Taking a square root after minimization preserves the optimizer.

\begin{figure}[htbp]
\centering
\begin{tikzpicture}[x=3.23cm,y=.175cm,font=\small,>=Stealth]
 \fill[tealmark!6] (1,-12.5) rectangle (2.64566,10);
 \fill[warmmark!6] (2.64566,-12.5) rectangle (4,10);
 \foreach \v in {-12,-8,-4,0,4,8}{
   \draw[black!14] (1,\v)--(4,\v);
   \node[left] at (1,\v) {$\v$};
 }
 \draw[->] (1,-12.5)--(1,11.5) node[above right] {$V_{\rm ABB}-V_{\rm BBA}$ in $\mathrm{cm}^2$};
 \draw[->] (1,-12.5)--(4.18,-12.5);
 \draw[black!70] (1,0)--(4,0);
 \foreach \h in {1,1.5,2,2.5,3,3.5,4}{
  \draw (\h,-12.5)--(\h,-12.94) node[below] {$\h$};
 }
 \node[below] at (2.5,-15.45) {Lookahead distance $\ell$ in meters};
 \draw[dashed] (2.64566,-12.5)--(2.64566,9.9);
 \draw[inkblue,very thick,domain=1:4,samples=65]
    plot (\x,{9.148928-1.30708*\x*\x});
 \fill[inkblue] (2.64566,0) circle (2pt);
 \node[above right,inkblue] at (2.68,.1) {$\ell_\star\simeq 2.646$};
 \node[tealmark,align=center] at (1.8,-6) {BBA has the smaller\\mean square};
 \node[warmmark,align=center] at (3.3,6.75) {ABB has the smaller\\mean square};
\end{tikzpicture}
\caption{A controller parameter can change the preferred allocation. The curve is the difference between two analytical costs in~\eqref{eq:bias-objective} at the same lookahead. In the shaded region on the left the advantage of a better wall estimate outweighs the benefit of a better heading estimate.}
\label{fig:lookahead}
\end{figure}
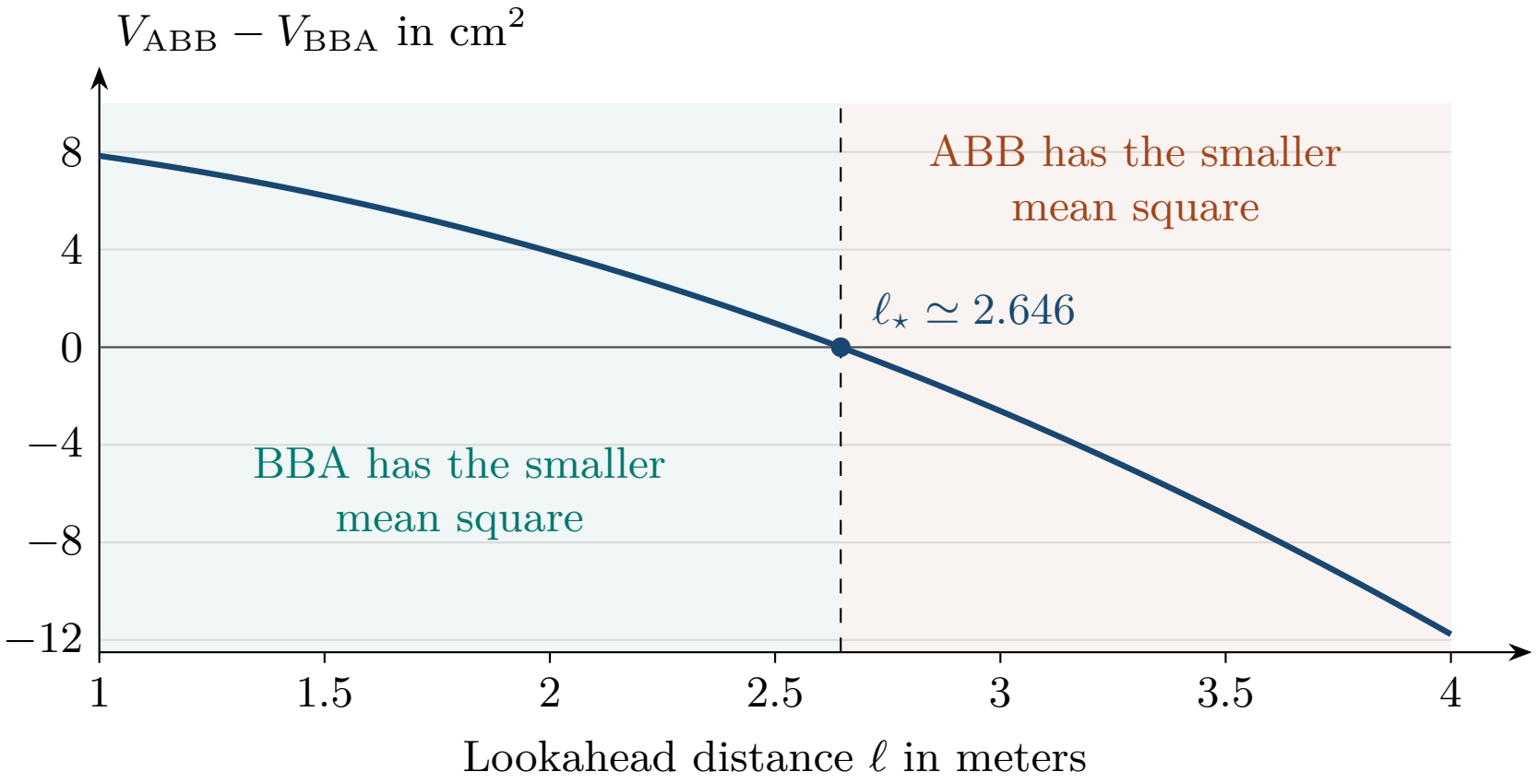

Revisit the three maximal allocations at 100k. With $\ell$ expressed in meters and $V$ in square meters, their values are
\begin{align*}
 V_{\rm BBA} &=0.00055120+0.0016540489\,\ell^2,\\
 V_{\rm ABB} &=0.0014660928+0.0015233409\,\ell^2,\\
 V_{\rm BAB} &=0.001541173625+0.0015233409\,\ell^2.
\end{align*}
The last two choices have the same heading network. ABB has the smaller intercept, so BAB cannot win under these assumptions. BBA has the lowest intercept and the greatest slope as a function of $\ell^2$. Equating BBA and ABB gives the crossover
\begin{equation}
 \ell_\star=\sqrt{\frac{0.03528^2-0.01816^2}{0.04067^2-0.03903^2}}
               \ \mathrm{m}\simeq 2.646\ \mathrm{m}.
 \label{eq:crossover}
\end{equation}
The track-width terms cancel. Below this lookahead it is preferable to upgrade the wall network. Above it, upgrading heading buys a larger reduction in expected squared lateral offset. The best root mean square offset under the hypothetical bias model is about $0.0847$\,m for BBA at $\ell=2$\,m and $0.1607$\,m for ABB at $\ell=4$\,m. These two numbers describe different controllers. The comparison of interest within each controller is shown in Fig.~\ref{fig:lookahead}.

The example changes the choice using only a geometric property of the controller. Its conclusion depends on the error model. A high-frequency error is attenuated in a way that also depends on $v/\ell$, as shown in Section~\ref{sec:vehicle}. The same three marginal variances can give a different answer when the biases are correlated. If $\Sigma$ is their joint covariance matrix and $a=(1,-1/2,-\ell)^\top$, the correct zero-mean expression is $a^\top\Sigma a$. The cross terms can no longer be attributed to one network at a time.

\subsection{Bias, covariance and delay over a finite horizon}

To account for both the persistence of an error and its correlation with other estimates, we can use the finite-horizon map derived earlier. Return to~\eqref{eq:lift} with a deterministic nominal path and a fixed linear map $\mathcal T$. Let $\mu=\mathbb E[\boldsymbol\delta]$ and let
$\Sigma=\mathbb E[(\boldsymbol\delta-\mu)(\boldsymbol\delta-\mu)^\top]$
include correlations across both estimators and time. If the errors have finite second moments,
\begin{equation}
 \mathbb E[R^2]=\frac1H\left(
     \|\bar{\mathbf e}+\mathcal T\mu\|_2^2+
     \operatorname{tr}(\mathcal T\Sigma\mathcal T^\top)\right).
 \label{eq:trace}
\end{equation}
To prove this, write $\boldsymbol\delta=\mu+\eta$. Expanding the squared norm gives a mixed term whose expectation vanishes since $\mathbb E[\eta]=0$. The remaining random term is $\|\mathcal T\eta\|_2^2$. The trace is the sum of diagonal entries, so this scalar equals $\operatorname{tr}(\mathcal T\eta\eta^\top\mathcal T^\top)$. Taking expectations gives~\eqref{eq:trace}. The first term accounts for how a systematic error interacts with the nominal path. The second sums the variances of the lateral output samples. Equation~\eqref{eq:trace} describes the mean of the squared RMSE. In general $\mathbb E[R]\le\sqrt{\mathbb E[R^2]}$ by the nonnegativity of the variance of $R$.

For an instructive special case, assume zero mean, no correlation between tasks or time steps, and constant error variance $\rho_i^2$ for each task. Grouping the columns by estimator gives
\begin{equation}
 \mathbb E[R^2]=\bar R^2+\sum_i w_i\rho_i^2,\qquad
 w_i=\frac{\|\mathcal T_i\|_F^2}{H}
     =\frac1H\sum_{l=0}^{H-1}(H-l)(c^\top M^lG_i)^2.
 \label{eq:variance-weights}
\end{equation}
The squared Frobenius norm $\|D\|_F^2$ is the sum of the squares of all entries. An impulse coefficient at lag $l$ appears $H-l$ times in the triangular matrix, giving the last equality. Equation~\eqref{eq:variance-weights} yields another separable allocation cost, $w_i\rho_{i,l}^2$ for reference level $l$. For the double integrator over two steps, the weight on position is
$[2(0.01)^2+(0.0269)^2]/2=0.000461805$.
The velocity column is numerically 1.5 times the position column in the specified units. Its weight is therefore 2.25 times as large. Changing the units of a measurement multiplies its variance and divides the corresponding squared gain by the same factor.

If cross-task terms matter, one can still evaluate all 64 reference triples using~\eqref{eq:trace} with joint residuals from common scans. With many tasks, a pairwise cost for two chosen levels can be encoded using the product of their binary selection variables. For $a,b\in\{0,1\}$ the constraints $0\le u\le a$, $u\le b$ and $u\ge a+b-1$ force $u=ab$. This allows a table of pairwise costs to enter a linear integer program. The coefficients must be measured under conditions that justify such a table. A policy that changes the distribution of future observations can make the covariance depend on the entire stack.

The same reasoning extends to a vehicle whose operating point changes along a route. We now need to account for two sources of variation, namely the local dynamics and the time at which each new prediction becomes available.

The straight-road linearization is least informative where curvature and speed change rapidly. A nominal rollout can supply a sequence of local models along a path. Let $M_j,G_j$ be the state and input Jacobians of the one-step transition at step $j$, and let $c_j$ be the output gradient at that step. Iterating $r_{j+1}=M_jr_j+G_j\delta_j$ gives the block at output time $j$ and measurement time $i<j$,
\begin{equation}
 \mathcal T_{j,i}=c_j^\top M_{j-1}\cdots M_{i+1}G_i .
 \label{eq:tv}
\end{equation}
An empty product is the identity. The formulas for the output bound and the trace then apply to this new matrix within the linear approximation. A long horizon can magnify linearization errors. One can compare the predicted responses with paired nonlinear simulations in which matching positive and negative biases are injected at the same pose. For a smooth scalar response $y(\varepsilon)$ the central difference
$[y(h)-y(-h)]/(2h)$ cancels even Taylor terms and estimates $y'(0)$ with error $O(h^2)$ when the third derivative is bounded. Repeating with $h/2$ checks local convergence. The test should use signed position or steering when the RMSE has a corner at zero. Saturation and changes in the selected goal can also invalidate a derivative.

The sampling model changes if inference finishes partway through a period. Suppose $u_{j-1}$ acts for $\tau$ seconds and $u_j$ acts for the remaining $\Delta-\tau$, where $0\le\tau\le\Delta$. Splitting the integral in~\eqref{eq:zoh} gives
\begin{align}
 q_{j+1}&=Pq_j+Q_{\rm old}u_{j-1}+Q_{\rm new}u_j,\nonumber\\
 Q_{\rm old}&=\int_{\Delta-\tau}^{\Delta} e^{A_c r}B_c\,dr,\qquad
 Q_{\rm new}=\int_0^{\Delta-\tau}e^{A_c r}B_c\,dr .
 \label{eq:delay}
\end{align}
At $\tau=0$ only the new command acts. At $\tau=\Delta$ the old command acts for the entire period. Augment the state by $u_{j-1}$ and use $u_j=K(H_zq_j+\delta_j)$ to obtain
\[
 \begin{bmatrix}q_{j+1}\\u_j\end{bmatrix}
 =
 \begin{bmatrix}P+Q_{\rm new}KH_z&Q_{\rm old}\\KH_z&0\end{bmatrix}
 \begin{bmatrix}q_j\\u_{j-1}\end{bmatrix}
 +\begin{bmatrix}Q_{\rm new}K\\K\end{bmatrix}\delta_j .
\]
The old command is part of the state because the next physical motion depends on it. If the controller waits for three concurrent estimators, the last completion among them matters. If it reads each estimate as soon as it arrives, their time stamps can differ and the model needs to retain the relevant earlier estimates~\cite{ganguli2025trading,zhu2025controllers}. Simply changing the parameter cap would miss both effects.

\subsection{Which calibration measurements deserve another training run?}

The size heuristic avoids treating small measured differences as reliable estimates of the payoff from an upgrade. If we decide to use a measured error table directly, we can ask which of its entries must be known accurately to keep the same allocation. Suppose the error table has entries $\hat\rho_{i,l}$ and an independent analysis supplies deterministic bounds $|\rho_{i,l}-\hat\rho_{i,l}|\le b_{i,l}$. For a candidate tuple $q$ of levels and a chosen tuple $q^\star$, let $\widehat J$ use $d_{i,l}=\hat\rho_{i,l}$ in~\eqref{eq:ref-cost}. Errors on identical choices cancel in a cost difference. With positive weights, the inequality
\begin{equation}
 \widehat J(q)-\widehat J(q^\star)>
 \sum_{i:q_i\ne q_i^\star} S_i
        \big(b_{i,q_i}+b_{i,q_i^\star}\big)
 \label{eq:robust-rank}
\end{equation}
therefore ensures that $q^\star$ still beats $q$ for every table in the specified intervals. This follows by taking the most favorable change for $q$ and the least favorable for $q^\star$ in every differing entry. Checking all competitors certifies that the optimizer is unchanged within that uncertainty set.

For example, in the measured-error comparison at 270k the gap between DCC and CDC using the rounded scores is $0.3954999-0.3944856=0.0010143$. The competing triples differ in the two distance entries only. With the same bound $b$ on those four measurements, the comparison is robust if $4(4.41)b<0.0010143$, or $b<0.0000575$. Small measurement changes can therefore matter even where moderate changes in the weight ratio do little. This threshold diagnoses a potential sensitivity. Estimating the actual variation would require independent training runs.

\subsection{Experiments that distinguish competing explanations}

A direct test of the allocation idea can proceed in stages. First compare NAS-FLAT with an otherwise identical search enforcing only $0.8C\le\sum_i p_i\le C$. This measures the consequence of eliminating very small stacks. Next hold that utilization range fixed and compare different target proportions at the same $\lambda$. Possibilities include equal shares, randomly chosen feasible target proportions, and targets based on~\eqref{eq:variance-weights}. The tests in Sections~\ref{sec:interval} and~\ref{sec:search} should be applied first. They detect identical targets and empty regions before an expensive training campaign. Regions of very different sizes can be compared using both a fixed number of proposals and a fixed number of feasible evaluations.

For each condition one would rerun the full search with independent seeds, then retrain each selected architecture with several new seeds. For a pair of methods let $D_s$ be the difference of their means over retraining runs and the same six circuits for independent search replicate $s$. For $n$ independent paired replicates the sample standard error of the mean difference is
\[
 \widehat{\mathrm{SE}}(\bar D)=
 \sqrt{\frac{1}{n(n-1)}\sum_{s=1}^n(D_s-\bar D)^2},\qquad n\ge2.
\]
This follows by dividing the sample variance of the independent paired differences by $n$ before taking the square root. The unit of replication is an entire paired search. Repeating a rollout of one trained model answers a different question. A study about generalization to a population of tracks would additionally require a sampling model for tracks.

For hardware evaluation, a candidate should be accompanied by the total bytes occupied by weights at the chosen precision, a peak live-activation measurement, working storage and end-to-end completion times under the intended concurrent load. One can record the number of proposals rejected, the number of distinct stacks trained, wall-clock search time and deployment latency separately. For the vehicle, reporting maximum error, progress, lap completion and collision outcomes alongside RMSE would prevent an early stop from looking attractive merely because it avoids difficult parts of the course. These measurements would also support a fair comparison with a common backbone and three prediction heads.

\section{Related Work}\label{sec:related}

Suppose a vehicle drifts away from the centerline in a bend. We could give the heading estimator more parameters, change its convolutional layers, supply a fresh estimate sooner, or change how the controller uses an uncertain heading. Each intervention could reduce the same tracking error, yet each calls for different evidence. To justify enlarging the estimator we need to know what improvement in prediction a larger network might deliver and how much the controller would benefit. To justify running the estimator more often we need to know when the resulting steering commands would reach the actuator.

These choices link several lines of research. We begin with methods that use physical behavior to guide the design of perception. We then examine the choices that architecture search can explore, the effects of uncertainty in feedback, and the timing of the computations that implement the loop. Finally we consider distributed inference, where changing a layer can alter how much information must travel over a network.

\subsection{How feedback guides the design of perception}

The observations encountered in a feedback experiment depend on how the controller uses the predictions. An image processor for a smart car door must interpret an omnidirectional view~\cite{scharfenberger2012robust}. A system locating vehicles in aerial images must recover position from a very different viewpoint~\cite{kruber2020vehicle}. In either application we can measure prediction error on a recorded sequence. Once a prediction guides motion, we must also ask which observations the system will encounter \emph{because} it used that predictor. Closed-loop approaches to perception~\cite{samal2021closedloop} and research on software-defined vehicles~\cite{bordoloi2023autonomy-driven} place this interaction within the design of autonomous functions. A steering error, for instance, changes the angle at which the next scan meets the wall. A sequence of scans recorded under an expert controller might contain very few examples of the resulting geometry.

Work on cross-layer certification~\cite{chakraborty2019cross-layer} and quantitative safety-driven co-synthesis~\cite{hobbs2024quantitative} asks which implementation choices preserve acceptable physical behavior. For a system with imperfect components~\cite{chakraborty2025designing,xu2026building}, this question can be asked in both directions. The available lateral clearance helps determine how much estimation error and delay a vehicle can tolerate. Conversely, bounds on the errors and delays of a given implementation help determine the conditions under which the vehicle can operate. Perception and computing architecture co-design~\cite{chakraborty2026perception} connects these questions by allowing the implementation itself to change.

One way to exploit this freedom is to choose a network for each estimate from a library of trained models. Sharing a processor couples these choices through the resources each model consumes~\cite{xu2024poster}. For linear feedback systems, reachability analysis relates the allocation to the resulting motion~\cite{xu2024gpu}. A candidate estimator offers a tradeoff between resource cost and an uncertainty bound. For a given combination, propagating the uncertain estimates through the dynamics produces reachable sets. Their diameters quantify the spread of possible states. Repeating this calculation for every combination becomes costly as the number of estimates grows. A sensitivity heuristic proposes a resource allocation, after which a reachability calculation evaluates the selected combination. SP-NAS also uses an inexpensive ranking before a more costly evaluation. Here a reference size guides the search for new networks, and the simulation measures how well a trained combination follows the path. The distinction matters because a collection of trajectories can have a small spread even when every trajectory lies beyond a track boundary.

A vehicle study extends sensitivity-guided sizing to nonlinear feedback by linearizing the dynamics and examining changes in singular values~\cite{zhu2025safety-driven}. The experiment compares predesigned LiDAR networks on F1TENTH~\cite{okelly2019f1tenth}. Five choices for track width and three each for lateral distance and orientation give \(5\times3\times3=45\) combinations. For each of seven initial lateral positions and three initial orientations, the experiment measures how far a trajectory with learned perception departs from one obtained with ideal perception. This comparison helps separate the effect of perception error from a transient that even the ideal controller would exhibit. Cross-track error, the criterion used here, includes that transient. A car recovering from an initial displacement could follow the ideal controller exactly and still have considerable cross-track error during recovery.

\paragraph{Comparing sensitivity rankings.}
The earlier study reports scores of \(5.62\) for width and lateral distance and \(5.28\) for orientation~\cite{zhu2025safety-driven}. Table~\ref{tab:sp-slopes} gives \(4.41\) for width and wall distance and \(5.12\) for heading, reversing the order. To interpret this difference we need to know which matrix was perturbed, the direction of each perturbation, the coordinates and their scales, and the statistic extracted from the spectrum. Even the wall convention matters. The earlier study tabulates distance from the right wall, whereas the present case study uses the left wall. On a straight of fixed width, equal positive errors in the two wall distances, considered separately, produce opposite errors in the inferred lateral displacement.

For a simple positive singular value with unit left and right singular vectors \(u\) and \(v\), the directional slope in a real perturbation direction \(B\) is \(u^\top Bv\)~\cite{soderstrom1999perturbation}. Replacing \(B\) by \(-B\) reverses this slope. A physically consistent change of convention must also transform the error model. In SP-NAS we specify the signs and magnitudes of the perturbations in the steering row explicitly. The sensor names alone do not determine them. The earlier paper describes a change in the largest singular value, while the score in \eqref{eq:score} takes a maximum over signed, first-order branch estimates with a common offset. For the matrix used here, the largest singular value determines both scores. Adding the same offset to both scores preserves their order while changing their ratio. The information available about the earlier perturbations is insufficient to attribute the reversal to any one modeling choice.

Suppose we have one large network and two smaller ones. The two rankings would direct the large network to different tasks. Would a \emph{retrospective} comparison based on measured reference errors respond in the same way? In the weighted RMSE calculation of Section~\ref{sec:allocation}, divide through by the common distance score. The earlier heading-to-distance ratio \(5.28/5.62\simeq0.940\) lies between the reversed ratio \(4.41/5.12\simeq0.861\) and the equal-weight ratio \(1\). For each of the five budgets, enumerating the maximal assignments on the same menu gives the same minimizer of the weighted sum at both endpoints. Its cost difference from each alternative is affine in the ratio, so it also minimizes that sum throughout the interval. The measured errors can therefore make the weighted sum insensitive to a reversal that would change a decision based on rank.

A direct comparison of physical sensitivities would hold the controller, units, operating points and error model fixed. One could inject a physically calibrated bias or noise into each estimate in turn, measure the change in lateral tracking over a fixed horizon, and compare that ordering with both spectral predictions. One would then have to measure how much of each error a larger network actually removes. A component can rank highly in the first test and offer very little improvement in the second. Together the two tests would show when allocating capacity by sensitivity rank is likely to help.

So far, we have considered which of several trained networks to deploy. A designer can also alter the architecture itself. Controller-aware pruning~\cite{chen2026pruning} starts with a network and relates the extent of pruning to system-level behavior. Its fitted relationship between pruning and safety provides an economical way to compare pruning decisions. A search over convolutional and pooling layers can also introduce structures outside the set obtained by removing parts of a particular model. Evaluating trajectories within neural architecture search~\cite{cortright2026nas} allows a candidate to earn a better score by steering the vehicle more accurately, even when its standalone prediction error gives little reason to prefer it.

SP-NAS uses the sensitivity ranking to guide the division of a shared parameter budget before searching over layer configurations. At that point the accuracy of a candidate after full training is unknown. The sizing heuristic uses parameter count as a proxy for the accuracy a network may attain given sufficient training. This leaves room to compare, for example, two networks of similar size with quite different receptive fields. The joint search under a total upper bound alone, called NAS-FLAT here, adapts trajectory-driven search to the same budget. A comparison against NAS-FLAT tests the entire allocation restriction, which also limits unused capacity. To isolate the effect of the ranking, one would vary the order while holding utilization and search effort comparable.

\subsection{Architecture families and the cost of a candidate}

Once a target size is available, a designer must decide how to spend the parameters within a network. The choice of convolution illustrates how much freedom remains. MobileNets~\cite{ghoward2017mobilenets} and Xception~\cite{chollet2017xception} separate spatial filtering from mixing across channels. For a one-dimensional scan, a conventional width-\(q\) convolution with \(a\) input channels and \(b\) output channels has \(qab\) weights. Filtering each input channel separately and then mixing with a pointwise convolution takes \(qa+ab\) weights, ignoring biases and using one filter per input channel. The factorization saves weights when \(q+b<qb\), at the cost of restricting which filters the layer can represent. MobileNetV3~\cite{howard2019searching} illustrates how searching for efficient structures can complement manual design. EfficientNet~\cite{tan_efficientnet_2020} couples changes in depth, width and resolution, and EfficientNetV2~\cite{tan2021efficientnetv2} also considers training efficiency. When several tasks share a budget, we can also ask whether the wall and heading estimators should start from the same family.

Surveys of neural architecture search~\cite{elsken2019nas} and evolutionary methods~\cite{liu2023survey} distinguish the available architectures, the strategy that proposes them, and the procedure used to estimate their performance. In SP-NAS, the allocation targets restrict the set of admissible candidates. The tree-structured Parzen estimator~\cite{bergstra2011tpe} in Optuna~\cite{akiba2019optuna} learns which proposals to try next. Each feasible proposal receives a limited training run before simulation measures its tracking error. The selected architectures then undergo the full training protocol before evaluation on held-out circuits. A short trial may undervalue a network whose error falls slowly during training. The allocation also affects the evidence available to the sampler. Rejecting a proposal before training saves computation, but leaves one fewer trial from which to learn about tracking.

The same architecture can be affordable under a parameter cap and too slow on a particular device. Work on search for resource-constrained platforms~\cite{lu2019nasresource} and surveys of hardware-aware search~\cite{chittyvenkata2023hwnas} examine how the target platform influences which operations are worth exploring. NetAdapt~\cite{yang2018netadapt} uses platform feedback to adapt a network. SpaceEvo~\cite{wang2023spaceevo} designs the search space itself for efficient eight-bit inference. A hardware test of this kind and a controller-guided allocation can exclude different candidates. A fast convolution might reduce tracking error too little to justify enlarging a network. A promising allocation could require an operation that runs poorly on the target device.

When requirements compete, reinforcement learning for portrait parsing~\cite{lyu2023multiobjective} and differentiable multi-objective search~\cite{sukthanker2025modnas} provide examples of trading prediction quality against resource costs. In the vehicle problem, the distinction between a hard bound and a preference is consequential. A model with lower tracking error can still exceed the available storage. Conversely, a model comfortably within the limit may be worth deploying if the remaining capacity is useful to other tasks. A restriction that encourages nearly full use of the budget assumes that such competing uses have already been considered.

\paragraph{Choosing which networks to train.}
ZiCo~\cite{li2023zico} uses variation in gradients to score an untrained network. Probabilistic inductive logic programming can incorporate symbolic rules into resource-aware search~\cite{bellodi2023neurosymbolic}. TinyNS~\cite{saha2024tinyns} integrates platform knowledge into automated design for small devices. Neuro-symbolic program search can also act directly on an autonomous driving decision module~\cite{sun2021neurosymbolic}. These methods apply prior knowledge to different decisions. A gradient score helps rank candidate networks. A memory rule can exclude a layer sequence. Here, spectral analysis guides how much capacity to devote to a particular estimate across many possible layer sequences.

A network that would exceed the budget in its original form can sometimes be made to fit. Pruning and quantization change the number or representation of retained coefficients~\cite{liang2021pruning}. Knowledge distillation changes how a smaller model learns from a larger one~\cite{gou2021knowledge}. Tiny machine learning surveys place these choices within the wider problem of deployment on small devices~\cite{capogrosso2024machine}. Co-design of edge processors and algorithms~\cite{lee2020hardware} and adaptive inference under memory limits~\cite{li2024flexnn} also change which models fit. If, for example, one estimator tolerates lower precision, a budget in bytes could favor that estimator even when a bound on the number of weights treats all three identically. The associated calibration would have to use errors measured at the intended precision.

The link between network size and prediction error also depends on the sensing task. An object detector such as YOLO~\cite{jocher2023ultralytics} can be extended to report distance, as in Dist-YOLO~\cite{vajgl2022dist-yolo}. Evaluating distance on the KITTI benchmark~\cite{noauthor_kitti_nodate} reveals how changing the feature extractor trades inference cost against estimation error~\cite{xu2026building}. The resulting curve concerns an image-based task. A steering controller driven by laser scans needs its own calibration and a test that closes the loop. F1TENTH~\cite{okelly2019f1tenth} supports the latter by allowing each candidate to generate its own sequence of states and observations. Keeping these two types of evaluation separate also clarifies what must be repeated if either the sensors or the controller change.

\subsection{From prediction uncertainty to motion}

To compare the consequences of two prediction errors, we need to know how each enters the control law. The state-space approach to signals and linear systems~\cite{gabel_signals_1991} lets us follow the response to an error over time. Feedback theory~\cite{astrom2008feedback} and worked modeling examples~\cite{tilbury_control_nodate} explain how the loop itself changes this response. In cruise control~\cite{osman2009modelling}, a speed error alters the longitudinal force requested by the controller. In pure pursuit~\cite{coulter1992implementation}, the apparent location of a point ahead of the vehicle determines the curvature requested by the controller. Changing the lookahead distance can change the steering response to the same error in estimated lateral position. A new choice of controller can therefore warrant a fresh comparison of candidate networks.

Optimal control makes the relative prices of state deviations and control effort explicit~\cite{lewis_optimal_2012}. Robust and adaptive designs consider uncertainty in the plant or its parameters~\cite{LWRAC24}. For steering, delay can be consequential even if a pose estimate was exact at acquisition~\cite{murphy1994analysis}. Delay-aware robust control for driving and racing~\cite{kalaria2024delay-aware} and perception-aware controller synthesis~\cite{hobbs2021perception} address the option of redesigning the control law around implementation behavior. Holding the law fixed in an architecture comparison makes the effect of a perception replacement easier to interpret. It also means that the winning architecture is conditional on that law.

In many feedback systems an observer combines the network output with an estimate propagated from earlier samples. When a measurement arrives late, the uncertainty at the time of use depends on the dynamics during the intervening interval~\cite{angioni2019effect}. Predictor-based continuous-discrete observers~\cite{sun2023sampled-data} evolve an estimate between samples. Impulsive observers~\cite{jaramillo2021robust} use discrete corrections to the estimate, while high-gain feedback with Gaussian processes~\cite{ma2023high-gain} incorporates a learned description of uncertain dynamics. If one places an observer between a neural network and the steering law, the effects of bias and rapidly alternating noise can change quite differently. The appropriate perturbation model then includes the observer state. A calibration that records only the error of individual scans cannot describe the temporal structure that such an observer exploits.

\paragraph{Bounding the set of trajectories.}
An uncertainty bound for a perception network~\cite{wang2021bounding} supplies an input to set-based reachability~\cite{althoff2021set}. For example, suppose the state at one instant belongs to a set \(X\) and a fresh additive error belongs to \(E\). Under \(x^+=Fx+Ge\) the next state lies in
\[
 FX\oplus GE=\{Fx+Ge\mid x\in X,\ e\in E\}.
\]
If the error depends on position, this construction can include pairs that never occur together. It remains an enclosure as long as the two input sets are valid. Zonotopes provide efficient representations for these linear maps and sums~\cite{girard2005reachability,girard2006compute}. Tools such as JuliaReach~\cite{bogomolov2019juliareach} help automate propagation. To reuse a measured prediction RMSE here, one would need a separate argument converting it into a set with stated coverage.

An uncertain matrix \(F\) changes which set must be propagated. Studies of robust reachable sets and the robustness of linear-system safety~\cite{ghosh2019robust,ghosh2021robustness} address this dependence on the dynamics. Fast ranking under uncertainty can help choose among many options when a full analysis of each is costly~\cite{ghosh2025fast}. Control barrier functions~\cite{ames2019control} approach the question from the control side by seeking inputs that preserve membership in a safe set. Verification of learning-enabled systems~\cite{tran2022verification} must connect such a guarantee to assumptions about what the controller actually observes. These approaches suggest a further use for a short list of promising architectures. One can check the finalists under a more detailed uncertainty model than was affordable during search.

\subsection{Allocating computation on the vehicle}

Tolerance to estimation error or delay can free resources for another task. Automotive control systems offer many examples of this interaction~\cite{chakraborty2016automotive,goswami2012challenges}. Resource-aware control~\cite{wanli2016resource-aware} can exploit knowledge of physical dynamics~\cite{maldonado2019exploiting}, for example by sampling a slowly varying quantity less often. An operating-system-aware design can deliberately accommodate unequal sampling intervals~\cite{chang2018os-aware}. Multirate design~\cite{goswami2013multirate} can let two computations feeding the same controller run at different rates. Applied to the present task, this suggests asking whether a width estimate could be refreshed less often than heading on stretches of nearly constant width. The answer depends on how quickly width can change and on the error introduced by reusing an old estimate.

Networks with shared access require a further choice of when to communicate. Arbitrated control networks~\cite{annaswamy2013arbitrated} make the allocation of communication opportunities part of feedback design. Control applications can be restructured for hybrid communication protocols~\cite{goswami2011re-engineering}, and switching controllers can respond to the resulting changes in service~\cite{voit2012adaptive1,voit2012adaptive2}. Switched-system theory~\cite{liberzon_switching_2003} supplies a language for analyzing successive modes. A sensor update, for instance, can change the active feedback rule if the controller uses a predictor whenever a measurement is unavailable. This makes the sequence of modes relevant to which estimator is preferable.

\paragraph{Making a resource limit enforceable.}
Hardware partitioning on NVIDIA graphics processing units (GPUs)~\cite{bakita2023hardware} provides a means of dividing compute resources. Fractional GPUs~\cite{jain2019fractional} address reservations for computation and memory bandwidth. A parameter budget is useful much earlier in design, when it can be checked from layer dimensions alone. Deployment adds questions that a count of coefficients leaves unanswered. Can intermediate activations coexist? How long does each estimator wait for memory when all three execute together? Embedded control work on memory-aware design~\cite{chang2017memory-aware} and cache-aware scheduling~\cite{chang2018cache-aware} illustrates why the answers depend on the other tasks and their execution order.

Real-time services based on virtual machines~\cite{masrur2010vm-based} and the schedulers for such machines~\cite{masrur2011designing} provide one way to manage shared execution. GoodSpread~\cite{roy2020goodspread} explicitly relates criticality to resources offering different levels of service. Elastic resources~\cite{balszun2017effectively} allow service to change over time. Extending architecture search to these settings would require an estimate of performance under each promised service level. A latency measured with exclusive access could make a candidate look feasible even though it misses the steering update under its assigned share.

A scheduled implementation also has to respect the assumptions under which the controller was designed. Joint controller and architecture specifications~\cite{roy2016automated} make those assumptions explicit. Semantics-preserving co-synthesis~\cite{roy2018semantics-preserving} asks which transformations retain the behavior specified by the designer. Suppose the controller waits for three estimates from the same scan. If we allow it to use the latest result for each quantity, it can act sooner but may combine observations from different poses. A bound derived for three simultaneous estimates would need to be revisited.

Model-based development and verification for vehicles~\cite{chang2016model-based,goswami2013model-based} and joint iteration across design domains~\cite{roy2018waterfall} provide ways to revisit such dependencies. Engineering a tool chain for electrical and electronic architectures~\cite{waszecki2013how} and integrating controller synthesis tools~\cite{roy2021tool} require explicit descriptions of interfaces. For generated perception code, the interface could record the measurement time, coordinate convention, units and validity of each output. These are also the quantities needed to interpret sensitivity calculations.

The resources available to perception can change even when the interface remains fixed. In electric vehicles~\cite{lukasiewycz2013system}, the control applications sharing a platform can change when functions are integrated~\cite{minaeva2021control}. Evolving software requirements~\cite{ramesh2017specification} and uncertain future demands on the platform~\cite{mundhenk2017dynamic} give spare capacity a value. Multiple schedules can support different vehicle variants~\cite{sagstetter2016multischedule}. Battery and semiconductor aging can also change what the vehicle can afford over its lifetime~\cite{chang2014battery-,chang2015reliable}. If frequency scaling compensates for aging, schedulability must be checked at the resulting speeds~\cite{masrur2012schedulability}. In this setting the design target might be a collection of perception stacks with a common interface, each validated for a particular resource allowance.

\subsection{From acquiring a scan to executing a command}

To determine when a new estimate can affect steering, we follow one scan from the sensor to the actuator. Efficient transfer from a vision sensor to a processor~\cite{geier2016gige} and predictable vision processing~\cite{balszun2020predictable,amert2021timing-predictable} address successive parts of that path. A high rate of completed inferences can coexist with a large delay for each observation if many observations wait in a queue. Models of state dependencies in streaming computations~\cite{bouillard2009lightweight}, analysis of rates under buffer limits~\cite{maxiaguine2004rate} and streaming task models~\cite{chakraborty2005new} help determine whether a backlog can develop. Buffers with refresh semantics~\cite{phan2010modeling} can overwrite a waiting scan with a newer one. That choice reduces the age of the next input by skipping an observation. The simulator needs the same rule if it is to reproduce the inputs seen by the deployed network.

Once the scan reaches the processor, we need an execution-time estimate for the candidate on its assigned hardware. Automotive software poses timing challenges across several levels of abstraction~\cite{zhang2014timing}. For processor code, separating cache and path analyses~\cite{theiling2000fast} helps bound worst-case execution time. Model-checking approaches such as TIC~\cite{metta2016tic} and work on analysis-friendly processors~\cite{becker2018scalable} can help locate the executions responsible for a bound. Timing analysis of multiprocessor Esterel programs~\cite{ju2010timing}, performance debugging at the specification level~\cite{JuHRC08} and debugging of FPGA-accelerated systems~\cite{geier2020debugging} illustrate how the relevant evidence changes with the implementation. These methods motivate recording where the time goes in an inference pipeline. A long delay in sensor preprocessing, for example, would survive a reduction in the number of weights in the final layer.

If the computation sometimes follows a longer path, the conditions selecting that path matter for scheduling~\cite{chakraborty2001complexity}. With several tasks, a designer can change the schedule hierarchically to improve control~\cite{voit2010optimizing}, allocate service according to criticality~\cite{schneider2013multi-layered}, or assign priorities by mathematical programming~\cite{lukasiewycz2013priority}. Voltage scaling on a buffered platform adds a tradeoff between service quality and energy~\cite{maxiaguine2005dvs,MaxiaguineZCW04}. Consider three estimators released at the same instant. If steering waits for all three, speeding up an early finisher helps the update only to the extent that it releases a resource needed by a later finisher. It is their joint completion time that should enter a search with a timing constraint. Such synchronization requirements can be captured by composing functional performance models based on Real-Time Calculus with state-based models using Event Count Automata~\cite{phan2007composing}. This combination allows end-to-end delays and buffer requirements to be analyzed efficiently while retaining an explicit representation of dependencies between different input streams.

Even when all the estimates are ready, the steering command may have to wait for a transmission slot. Mapping functions to a heterogeneous network of electronic control units~\cite{gla2009designing} determines which signals cross a bus. Joint architecture and schedule optimization~\cite{lukasiewycz2012concurrent} can change both the path and the transmission opportunities. Modular time-triggered schedules~\cite{lukasiewycz2012modular} and methods for integrating such schedules~\cite{sagstetter2014schedule} address the interaction with existing traffic. The same issue arises in a time-triggered wireless implementation~\cite{jacob2020time-triggered1}. If a steering command is released only at prescribed instants, a modest reduction in computation time can save a full period when it moves completion across a release boundary.

FlexRay offers a particularly useful example of how communication opportunities constrain control. Performance analysis~\cite{hagiescu2007performance} estimates what a network can support. Constraint-driven design~\cite{schneider2011constraint-driven} and multi-objective optimization~\cite{roy2016multi-objective} use this information to select configurations. Scheduling a switch~\cite{lukasiewycz2011flexray} or the dynamic segment of the bus~\cite{schneider2010optimized} changes when a message can be delivered. Message policies~\cite{mundhenk2014policy-based} and asynchronous time-triggered scheduling~\cite{sagstetter2017generalized} give additional choices for matching the transmission to the sender. A new perception model may also change the size of a message, especially if intermediate features cross the bus. Quantifying schedule extensibility~\cite{schneider2011quantification,schneider2014quantifying} and supporting reconfiguration in middleware~\cite{majumdar2015reconfigurable} address how much of the existing design can survive such a change.

A signal can cross several communication regimes in a hybrid vehicle network~\cite{roy2017hybrid}. Mixed time- and event-triggered analysis accounts for mode changes~\cite{phan2009timing}, protocol timing~\cite{masrur2012timing} and retransmissions~\cite{masrur2011schedulability}. In a Controller Area Network (CAN), a gateway can introduce a further wait governed by message priorities~\cite{xie2020real-time}. Switched Ethernet analysis~\cite{schneider2013compositional}, gateway implementations such as VEGa~\cite{shreejith2017vega}, and timing bounds for shared 10BASE-T1S Ethernet~\cite{xu2026timing} address different parts of an Ethernet path. Service-oriented communication adds requirements at the middleware level~\cite{fraccaroli2023timing}. End-to-end schedulability analysis~\cite{chakraborty2011timing} and timing debugging~\cite{roy2021timing} help determine which of these waits actually prevented an estimate from being used.

\paragraph{When an update arrives too late.}
Controller co-design with flexible delays~\cite{goswami2011co-design} and work on relaxing signal deadlines~\cite{goswami2014relaxing} let the plant dynamics inform a timing requirement. When late results are discarded, the pattern of lost feedback becomes important~\cite{goswami2013characterizing}. Under an \((m,k)\)-firm requirement at least \(m\) deadlines must be met in each window of \(k\) jobs~\cite{hamdaoui1995dynamic}. Weakly-hard models generalize this way of constraining failures~\cite{bernat2001weakly}, and WeaklyHard.jl supports their analysis~\cite{vreman2022weaklyhard}. For example, a bound of two misses in every ten updates still permits two adjacent misses. If the controller holds the previous command through both, it may carry a straight-line command into a turn. The cost of a miss~\cite{pazzaglia2018weakly} and stability under consecutive misses~\cite{maggio2020control-system} address different consequences of that sequence.

For a fixed response to missing updates, one can bound the trajectory deviation over all timing patterns admitted by a specification~\cite{hobbs2022safety}. Time-stamped event-count automata~\cite{kauer2013formal} and checks for scheduling-induced violations~\cite{yeolekar2022checking} provide ways to relate execution behavior to a control requirement. Statistical hypothesis testing of implementations~\cite{ghosh2022statistical} and statistical verification of autonomous controllers~\cite{ghosh2024statistical} instead draw conclusions under assumptions about how executions are sampled. When evaluating a perception candidate, one should therefore distinguish a bound over all admissible update patterns from an estimate of how often poor tracking occurs in a specified workload.

The feedback between scheduling and control also runs in the other direction. Knowledge of which patterns of misses are tolerable can guide schedule synthesis~\cite{xu2023safety-aware1}, while boosting and compression can change the control periods themselves~\cite{xu2023safety-aware2}. Statistical methods can reduce the effort of constructing a deterministic schedule~\cite{xu2023statistical}. When a violation has already been found, scheduler patch synthesis~\cite{yeolekar2025repairing} asks whether changing scheduling decisions can remove it. Reinforcement learning offers another way to develop a scheduling policy~\cite{bo2021developing}. Integrated control and scheduling~\cite{sudvarg2025integrated} and safety-guided learning~\cite{ganguli2026scheduling} relate the policy to its effects on controlled tasks. Industrial scheduling informed by machine dynamics~\cite{turco2026machine} illustrates the role of iterative validation. For architecture search, the implication is that a model judged too slow under one fixed schedule might become a candidate again if the scheduler is also a design variable.

\paragraph{Checking assumptions on the deployed system.}
Virtual prototypes~\cite{oetjens2014safety}, testing across software and hardware layers~\cite{broy2011cross-layer} and experiments that place selected components in the loop~\cite{tibba2016testing} offer successive opportunities to check a simulation. One useful test is to replay measured completion times from the intended accelerator while retaining the simulated vehicle. A second is to execute inference on that accelerator during the simulation, so that changes in motion can in turn affect the workload. A formal digital twin such as SOTERIA~\cite{wilson2025soteria} connects physical behavior and latency in an assurance argument. Physics-aware verification~\cite{wilson2024physics-aware} and scheduling of preemptable ROS~2 executors on F1TENTH~\cite{wilson2025physics-informed} bring related reasoning to workloads of different criticality.

A slow estimate and a faulty estimate warrant different responses. Reliability studies trace faults across device and software boundaries~\cite{georgakos2013reliability}. Control design for unreliable hardware~\cite{goswami2014fault-tolerant}, synthesis and verification of fault-tolerant distributed controllers~\cite{kauer2014fault-tolerant}, and validation of embedded controllers under faults~\cite{ghosh2018design} address continued operation. Decentralized diagnosis~\cite{waszecki2015decentralized} helps identify persistent failures. When all three networks consume one scan, loss of the sensor can invalidate every estimate simultaneously. Dividing inference among separate models provides no redundancy against that event.

Security studies of automotive architectures~\cite{sagstetter2013security} raise a related question about the integrity of a measurement and its timestamp. Lightweight authentication~\cite{mundhenk2015lightweight}, probabilistic analysis of architectural security~\cite{mundhenk2015security}, distributed traffic monitoring~\cite{waszecki2017automotive} and CAN anomaly detection~\cite{zhao2022can} address different parts of this problem. Security-aware design under weakly-hard constraints~\cite{liang2019security-driven} also accounts for competition over timing resources. The broader dependability question for autonomous systems~\cite{ranjbar2026dependability} is whether the assumptions used to evaluate a candidate remain valid when the complete sensing and communication path is operating. Ordinary prediction errors, late messages and invalid inputs require separate models.

\subsection{Dividing inference between the vehicle and remote processors}

Moving part of a network to a faster processor can shorten inference at the cost of a communication delay. Edge-assisted control systems~\cite{cao2021survey} and cloud robotics~\cite{kehoe2015cloud} expand the available resources. A small onboard computer such as a Jetson Nano~\cite{nvidia2019nvidia} and a remote machine equipped with an RTX-class GPU~\cite{nvidia2025nvidia} illustrate different hardware options. Comparing their specifications alone says little about when a result reaches the vehicle. For a message of \(b\) bits on a link delivering \(r\) bits per second, \(b/r\) seconds are needed just to transmit those bits. Discussions of throughput and latency in 5G systems~\cite{ericsson20225g} are relevant because changing a neural representation can change \(b\) considerably even when propagation time is fixed.

A split network computes initial layers locally and sends intermediate features to another device. An early exit instead allows an intermediate layer to supply a prediction~\cite{matsubara2022split}. Neurosurgeon~\cite{kang2017neurosurgeon} explores where to divide inference between a mobile platform and a server. CoEdge~\cite{zeng2021coedge} adapts the division of work among heterogeneous edge devices. For LiDAR, an initial convolution can expand one input channel to many output channels while barely changing the scan length. Sending those features may require more bandwidth than sending the original scan. The number of weights stored before the split says little about this communication cost.

Quantization for collaborative inference~\cite{li2018auto-tuning}, deep feature compression for detection~\cite{choi2018deep} and run-length coding of quantized activations~\cite{carra2023dnn} reduce the cost of transmitting a particular representation. Distilled split networks~\cite{matsubara2019distilled} and BottleFit~\cite{matsubara2022bottlefit} allow the representation itself to change during learning. Cut, Distil and Encode~\cite{sbai2021cut} combines the choice of partition with training and coding. Interpretability can help identify a suitable cut~\cite{cunico2022i-split}, while Split-Et-Impera~\cite{capogrosso2023split-et-impera} supports distributed application design. Each choice can alter the distribution of errors reaching the controller. A compression scheme should therefore be part of the candidate evaluated in the loop.

Predefined sparsity can change the cost of either splitting or exiting early~\cite{capogrosso2024enhancing}. Local-only splitting~\cite{capogrosso2025lo-sc} addresses constraints within an edge device, while splitting a network at several points calls for explicit treatment of congestion~\cite{kim2025congestion-robust}. Multi-task split computing~\cite{capogrosso2024mtl-split} is particularly relevant to a shared scan. A common feature extractor could serve several outputs and transmit one representation. A change to that extractor can simultaneously affect the accuracy of heading, width and wall distance. An extension of SP-NAS would then need a cost for the shared layers and a joint calibration of the task heads. Charging each task for a complete copy would lose the benefit of sharing.

A controller may need only a small part of the signal sent across the split. Task-driven information bottlenecks~\cite{pacelli2019taskdriven} ask what must be retained to make a useful decision. In cloud robotics, a communication system can be designed together with the inference task~\cite{nakanoya2021codesign}. Distributed source coding~\cite{li2023dynamicbandwidth} can exploit dependence across observations as bandwidth varies. In video segmentation, compressive offloading uses the value of spatial regions and redundancy across frames~\cite{xiao2022stac}. For steering, two sensitivities would enter such a design. How much does discarding a group of laser returns change the predicted heading? How much does that heading change alter the next part of the trajectory? Training a representation solely to reproduce the predicted heading may preserve detail that has little effect on steering.

\paragraph{Two estimates of the same quantity.}
A vehicle can run a complete local network and request a second estimate from a remote network. Now the controller can act while the reply is pending. When the remote model is more accurate, edge--cloud controller design~\cite{ganguli2025trading,zhu2025controllers} balances the improvement in accuracy against the delay in receiving the estimate. Suppose an image is taken before a turn and the reply arrives halfway through the maneuver. A controller can use the intervening inputs to predict forward from the old pose. The quality of that prediction depends on the model and elapsed time. In a learned alternative, CloudEdgeVLA~\cite{peng2026cloudedgevla} combines local observations with delayed remote features. Probabilistic verification for networked robots~\cite{narasimhan2024safe} offers a complementary way to restrict available actions in light of delayed information. Choosing the best pair of architectures in any of these cases requires specifying how their outputs are used.

With both a local and a remote model, a vehicle can decide on each update whether the second estimate is worth requesting. Dynamic selection of perception models~\cite{ghosh2022dynamicselection} allows the choice to depend on future control costs and inference time. Offloading policies for robots~\cite{chinchali2019offloading} similarly weigh an expected benefit against a communication cost. Periodic subsampling of cloud queries~\cite{ganguli2025reducing} gives a simple benchmark. Cloud-on-Demand~\cite{baykal2026cloud} adapts requests to physical needs. This is related to event-triggered and self-triggered control~\cite{heemels2012introduction}, with an important qualification. A skipped request can leave the local control update intact. Information-age-aware scheduling~\cite{xu2022aoi-centric} explains why the time of the last useful observation matters even when requests are frequent. A larger local model could justify its cost by reducing the number of remote requests needed on familiar stretches of track.

The benefit of each request also depends on the other vehicles using the same service. Robot inference as a service~\cite{tanwani2020rilaas} brings server load into the placement decision. In a moving swarm, connectivity and competing demand can change together~\cite{wang2021mobility}. Surveys of learning in cloud computing environments~\cite{soni2022machine,chan2023deep} put this problem in the wider context of training and serving models. Energy management in data centers~\cite{katal2022energy} can affect the provisioned resources. Storm-RTS addresses stability of stream processing across sites~\cite{nguyen2023storm-rts}. INVAR considers resource provisioning and workload scheduling at the edge~\cite{wang2024invar}, while learned offloading and service caching~\cite{wang2022a3c-based} address where a requested service is available. For a fleet of vehicles, a controller evaluated at one fixed reply time could behave differently when simultaneous requests form a queue.

Training has its own communication costs. Asynchronous split learning~\cite{chen2021communication} and work on federated learning and model personalization~\cite{zhang2024towards} address how the parameters are obtained and updated. Once an update changes a deployed estimator, the original accuracy--size calibration may be stale even if every layer dimension stays the same. Measurement tools can help locate the change. The kernel-based predictor nn-Meter~\cite{zhang2021nnmeter} estimates inference latency on a target device. ML-EXray~\cite{qiu2022mlexray} helps trace discrepancies between development and deployment. Nazar~\cite{hao2025nazar} monitors and adapts models on mobile devices. PEERNet~\cite{narayanan2024peernet} profiles the path through sensing, inference and communication. Together these measurements can distinguish a change in the prediction from a change in when the controller received it.

For the car entering a bend, the value of a better heading estimate depends on how much it changes the steering command and whether the command arrives in time. The shared parameter budget lets us study the first question by varying the architectures and measuring tracking on a common set of circuits. The studies of timing and distributed inference suggest how to extend this comparison. We would first specify which observation each output describes and when the controller can use it. We could then characterize the networks under those execution conditions and compare trajectories with the same timing and update rules in place.

\section{Concluding Remarks}\label{sec:conclusion}

The car in our opening example inferred its lateral position from two imperfect distance estimates. Their errors could cancel or reinforce each other. An error in heading introduced a third contribution whose effect depended on how far ahead the controller looked. These interactions explain why the performance of a perception stack has to be evaluated in the feedback loop that uses it.

SP-NAS uses two kinds of evidence at different points in the design. Before training, a model of feedback tells us which estimates merit particular attention. We use parameter count as a proxy for the accuracy attainable with sufficient training and give larger reference sizes to more sensitive estimates. We have shown precisely when a weighted objective yields that ordering. The distinction between expected and measured errors matters in practice. At 270k the size heuristic allocates the largest network to heading, whereas minimizing the measured reference errors would allocate it to width.

Once the search proposes actual networks, their behavior in simulation supplies a more direct test. Optuna uses short training runs to compare candidate architectures on one circuit. We then retrain the selected networks under a common, longer protocol. In the F1TENTH study, the resulting stacks achieved lower cross-track RMSE than both baselines on all six held-out circuits at each of five budgets. These comparisons assess the complete procedure. A matched comparison of alternative allocations would help establish how much the sensitivity ranking contributes by itself.

For another application, a useful starting point is to specify which errors reach the controller, in what units and at what times. The lookahead example shows how a change in the controller alone can change which estimator benefits most from an upgrade. The same analysis also helps identify when a storage budget should be supplemented by a limit on delay or a bound on peak deviation. Such a bound matters whenever even a brief excursion beyond the admissible region is unacceptable.

\ \\ \\
\noindent 
{\bf Acknowledgments:} Chakraborty's work is partially supported by a Dieter Schwarz Courageous Research Grant on digitalization and sustainability. Ganguli also acknowledges support from the Dieter Schwarz Courageous Research Grant and a TUM-University of T\"ubingen Joint Research Grant.

\bibliographystyle{ieeetr-etal}
\pdfbookmark[1]{References}{references}
\bibliography{references}
\end{document}